%% file: NASQ_Godeanu-Lucian-Florin_Paper.tex
\documentclass[a4paper,nobind]{ociamthesis}

\usepackage[style=numeric-comp, sorting=none, backend=biber,
            doi=false, isbn=false]{biblatex}
\newcommand*{\bibtitle}{References}

\usepackage{algorithm}
\usepackage{algpseudocode}

\usepackage{listings}
\usepackage{mathtools}

\usepackage{float}

\usepackage{tabularx}
\usepackage[table]{xcolor}
\usepackage{xltabular}
\usepackage{booktabs}
\usepackage{multirow}
\usepackage{indentfirst}
\newcolumntype{C}{>{\centering\arraybackslash}X}

\title{NASQ: Real-Time Noise-Aware Backend Orchestration \\[0.2em]
    for Quantum Cloud Computing \\[0.2em]
    with Automatic Circuit Partitioning \vspace*{0.2em}\par}
\college{Department of Computers and Information Technology}
\degreedate{June 2026}

\newcommand{\IBM}{IBM~Quantum}
\newcommand{\Braket}{AWS~Braket}
\newcommand{\Zexp}{\langle Z \rangle}   
\newcommand{\Fbase}{F_{\text{base}}}
\newcommand{\Fdepth}{F_{\text{depth}}}
\newcommand{\Cfresh}{C_{\text{fresh}}}
\newcommand{\Tpenalty}{T_{\text{penalty}}}

\begin{document}

\setlength{\textbaselineskip}{16.675pt plus2pt}

\setlength{\frontmatterbaselineskip}{16.675pt plus1pt minus1pt}
\setlength{\baselineskip}{\textbaselineskip}

\setcounter{secnumdepth}{2}   
\setcounter{tocdepth}{2}      


\begin{romanpages}

\maketitle


\begin{acknowledgements}
    \input{text/acknowledgements}
\end{acknowledgements}

\begin{abstract}
    \input{text/abstract}
\end{abstract}

\begin{rezumat}
    \input{text/rezumat}
\end{rezumat}


\flushbottom

\tableofcontents

\listoffigures
    \mtcaddchapter

\listoftables
   \mtcaddchapter

\include{text/abbreviations}

\end{romanpages}

\flushbottom
\pagestyle{mainmatter}
\include{text/ch1-introduction}
\include{text/ch2-state-of-the-art}
\include{text/ch3-comparative-analysis}
\include{text/ch4-proposed-solution}
\include{text/ch5-experiments}
\include{text/ch6-discussion}
\include{text/ch7-conclusion}

\startappendices
\include{text/appendix-a}
\include{text/appendix-b}

\begin{savequote}[8cm]
A computer can never be held accountable, therefore a computer must never
make a management decision.
  \qauthor{--- IBM Training Manual, 1979}
\end{savequote}

\setlength{\baselineskip}{0pt} 

{\renewcommand*\MakeUppercase[1]{#1}%
\printbibliography[heading=bibintoc, title={\bibtitle}]}

\end{document}

%% file: text/acknowledgements.tex
Throughout my master's studies, I often wondered whether I had made the right
decision in choosing this program. I was often overwhelmed 
by my peers and had to learn to trust that it was precisely this that was making 
the experience so enlightening. It motivated me to be a better student and a better
person as I learned from these amazing and enthusiastic individuals. Collaborating 
on this dissertation gave me not only a better understanding of quantum computation, 
but it also served to increase my excitement about this wonderful area. I would like 
to thank my supervisors Mihai Udrescu and Sebastian Ardelean for the guidance, 
encouragement and trust they gave to me in doing this work and thus helping me to be 
confident in my skills and abilities. Last but not least, I am proud and grateful that 
I am part of the first generation of the students of Quantum Computing at our university. 
I have had the honor of being able to help in my own way with the start of this incredible 
academic experience.

%% file: text/abstract.tex

With the multitude of cloud-accessible quantum hardware that is now available 
from a variety of different providers, there is a scheduling problem that 
existing tools do not address: How can it be decided which backend to send 
a quantum circuit to, and what if the circuit isn't small enough for any 
one of the backends?

This thesis introduces an experimental research framework, \textsc{nasq}, that solves this 
problem by integrating three contributions: the \textit{Quantum Reliability Score} (\textsc{qrs}), 
which scores each circuit for each backend based on gate fidelity, depth penalty, 
calibration freshness and topology mismatch; \textit{automatic circuit partitioning} via 
wire cutting, which transparently partitions circuits that are too large for the 
backend and predicts infeasibility without committing resources; and 
\textit{provider-specific noise simulation} using thermal relaxation and depolarising 
models built from live calibration data that accurately represents the error 
environment of the hardware.

\textsc{nasq} is validated through 89 executions distributed across five days
on ten benchmark circuits (5--200 qubits) across \IBM{} and \Braket{} backends,
under three systematic scenarios. The \textsc{qrs} correctly differentiates
backend quality in 12 of 15 primary circuit-scenario pairs. Wire cutting
successfully enables execution of circuits exceeding backend capacity for
sparse-entanglement families (QAOA, quantum adder), while correctly predicting
infeasibility for all-to-all entanglement circuits (QFT). Matrix Product State
simulation reduces memory from terabytes to megabytes for 40-qubit circuits.

Three distinct failure modes, sampling overhead saturation, depth-induced
decoherence collapse, and MPS bond dimension explosion, are documented,
transforming scalability limits into measurable findings. The results
demonstrate that noise-aware, calibration-driven backend orchestration is
technically feasible and practically beneficial for QCaaS environments, and
that the intelligence layer connecting live telemetry to execution strategy is
a necessary component of the quantum software stack.

%% file: text/rezumat.tex

Având în vedere multitudinea de echipamente cuantice accesibile prin cloud, disponibile în prezent de la o
varietate de furnizori diferiți, există o problemă de programare pe care instrumentele existente nu o abordează:
Cum se poate decide către ce backend să fie trimis un circuit cuantic și ce se întâmplă dacă circuitul
nu este suficient de mic pentru niciunul dintre backend-uri?

Această teză prezintă un cadru de cercetare experimentală, \textsc{nasq}, care rezolvă această
problemă prin integrarea a trei contribuții: \textit{Quantum Reliability Score} (\textsc{qrs}), care evaluează
fiecare circuit pentru fiecare backend pe baza fidelității porților, penalizării de adâncime, actualității calibrării și
nepotrivirii topologice; \textit{automatic circuit partitioning} prin „wire cutting”, care partiționează în mod transparent
circuitele prea mari pentru backend și prezice imposibilitatea execuției fără a aloca resurse;
și \textit{provider-specific noise simulation}, folosind modele de relaxare termică și depolarizare construite
pe baza datelor de calibrare în timp real, care reprezintă cu precizie mediul de eroare al hardware-ului.

\textsc{nasq} este validat prin 89 de execuții distribuite pe parcursul a cinci zile pe zece circuite de referință
(5--200 de qubiți) pe backend-urile \IBM{} și \Braket{}, în cadrul a trei scenarii sistematice.
\textsc{qrs} diferențiază corect calitatea backend-ului în 12 din 15 perechi de circuite-scenarii
primare. Tehnica „wire cutting” permite cu succes executarea circuitelor care depășesc capacitatea backend-ului pentru
familiile de entanglement rar (QAOA, adunător cuantic), prevăzând în același timp corect imposibilitatea
executării circuitelor cu entanglement „all-to-all” (QFT). Simularea Matrix Product State reduce memoria
de la terabytes la megabytes pentru circuitele de 40 de qubit.

Sunt documentate trei moduri distincte de eșec, saturarea suprasarcinii de eșantionare, colapsul decoerenței indus de adâncime
și explozia dimensiunii legăturilor MPS, transformând limitele de scalabilitate
în constatări măsurabile. Rezultatele demonstrează că orchestrarea backend-ului, sensibilă la zgomot și bazată pe calibrare,
este fezabilă din punct de vedere tehnic și benefică din punct de vedere practic pentru mediile QCaaS, și că
stratul de inteligență care conectează telemetria în timp real la strategia de execuție este o componentă necesară
a stivei de software cuantic.

%% file: text/abbreviations.tex
\begin{mclistof}{List of Abbreviations}{3.5cm}

\item[API]    Application Programming Interface
\item[AQT]    Alpine Quantum Technologies (trapped-ion hardware provider)
\item[AWS]    Amazon Web Services
\item[BV]     Bernstein--Vazirani (quantum algorithm)
\item[DNN]    Deep Neural Network
\item[GHZ]    Greenberger--Horne--Zeilinger (entangled quantum state)
\item[IQM]    IQM Quantum Computers (superconducting hardware provider)
\item[JSON]   JavaScript Object Notation
\item[MPS]    Matrix Product State
\item[NASQ]   \textit{System name} — Real-Time Noise-Aware Backend Orchestration Framework
\item[NISQ]   Noisy Intermediate-Scale Quantum (era)
\item[QAOA]   Quantum Approximate Optimisation Algorithm
\item[QCaaS]  Quantum Computing as a Service
\item[QFT]    Quantum Fourier Transform
\item[QPD]    Quasi-Probability Decomposition
\item[QPU]    Quantum Processing Unit
\item[QRS]    Quantum Reliability Score
\item[REST]   Representational State Transfer
\item[SDK]    Software Development Kit
\item[SMT]    Satisfiability Modulo Theories
\item[SWAP]   A specific two-qubit gate that exchanges qubit states
\item[VQE]    Variational Quantum Eigensolver

\end{mclistof}

%% file: text/ch1-introduction.tex

\begin{savequote}[8cm]
If you think you understand quantum mechanics, you don't
understand quantum mechanics.
  \qauthor{--- Richard P.\ Feynman}
\end{savequote}

\chapter{\label{ch:introduction}Introduction}


\section{The Quantum Computing Landscape}
\label{sec:intro:landscape}

Quantum computing has transitioned from a theoretical curiosity to a
practical engineering discipline at a pace that has surprised even its
proponents. Since Shor demonstrated that quantum algorithms could
factorize integers exponentially faster than any known classical
method~\cite{shor1994algorithms}, and since Preskill's canonical characterisation
of the current era as the Noisy Intermediate-Scale Quantum
(\textsc{nisq}) period~\cite{preskill2018nisq}, a global race has begun to
build, access, and effectively utilise quantum processing units
(\textsc{qpu}s). As of 2026, this race has produced a diverse ecosystem of
cloud-accessible quantum hardware spanning multiple physical implementation
paradigms: superconducting transmon qubits manufactured by IBM, IQM, and
Rigetti; trapped-ion systems operated by IonQ and Alpine Quantum Technologies
(\textsc{aqt}); and photonic and neutral-atom platforms at various stages of
commercial availability.

What unites all \textsc{nisq}-era devices is a fundamental characteristic:
they are noisy.
The most common culprits are gate operations which are the main source for errors, 
and qubit coherence which decays over time. We can also take into consideration 
the inaccurate measurements that will for sure introduce inaccuracies into the 
final readout processes.
If we were to compare the classical vs. quantum reality, we are 99\% assured that 
the transistors will not fail thanks to their robust engineering which can hide 
the noise. But in quantum computing, the noise cannot be hidden that easily 
because it actively requires management from the programmer, compiler and scheduler.
Another fatal cause for noise shows up in the cross-platform execution failure 
due to the backend's different topologies. A two-qubit gate error rate can even 
double from one device to another. Or the reality of limited physical qubit
connectivity which will visibly amplify the total error accumulation.

So we have a highly variable noise sensitivity at hardware-level and a jammed 
cloud market with different vendors that provide access to QPUs, which are findings 
that illustrate the fundamental challenge addressed by this thesis. 

\section{Quantum Computing as a Service}
\label{sec:intro:qcaas}

Quantum resources can be accessed in two main ways: directly on physical 
hardware or via cloud. And since we cannot yet own quantum machines like 
personal laptops, the most common way to access and deliver this kind of 
operations is via cloud computing, making it the dominant access model.
Major market players such as IBM, Amazon, Azure and Google have already signed 
up for this 'quantum competition'.
As expected, to expose access to this type of computation, they provide 
\textsc{api}-driven interfaces. This way, the workflow for the end-users (researchers 
and developers) becomes painless, because they must only submit the quantum 
circuits remotely and the provider will take care of the rest, eliminating the need 
for physical access to the actual hardware or QPUs.
This model, collectively termed Quantum
Computing as a Service (QCaaS), democratises access but simultaneously
introduces new complexity: a user wishing to execute a circuit must now
decide \textit{which} cloud provider and \textit{which} specific backend
device to target.

This decision is non-trivial. Hardware characteristics vary substantially
across providers and even across devices within the same provider's fleet.
IBM's Heron-generation processors feature heavy-hex connectivity with median
two-qubit gate error rates in the range of $10^{-3}$ to $10^{-2}$, but their
limited qubit coupling maps require \textsc{swap} gate insertions for
circuits with non-local interactions. IonQ's trapped-ion systems provide
all-to-all qubit connectivity and consistently low gate error rates, but
operate with different gate sets and longer gate execution times. Rigetti's
superconducting devices occupy a middle ground. Each platform's calibration
state fluctuates daily as hardware drifts and periodic recalibration cycles
introduce both improvements and regressions. Murali et al.\ demonstrated
that this variation causes up to $18\times$ differences in circuit success
rates when the same workload is executed on different days on the same
backend~\cite{murali2019noise}. A finding that fundamentally motivates the
need for real-time, calibration-aware scheduling.

Beyond hardware quality, circuits impose capacity constraints. Current
\textsc{nisq} devices are limited to tens or low hundreds of qubits. A
40-qubit quantum approximate optimisation algorithm (\textsc{qaoa}) circuit
cannot execute on a 36-qubit backend without modification. As the scientific
community moves towards applications requiring larger circuits, the gap
between circuit size and device capacity becomes an increasingly limiting
factor.

The cumulative effect of these considerations is that na\"{\i}ve backend
selection submitting every circuit to the same provider regardless of
hardware state systematically underperforms informed selection. Yet the
majority of existing tools and workflows do precisely this. They are designed
for single-provider use, rely on static hardware specifications rather than
live calibration data, and provide no mechanism for automatically adapting to
the real-time state of a multi-cloud quantum fleet.

\section{The Problem: Why Orchestration Matters}
\label{sec:intro:problem}

The absence of intelligent multi-cloud orchestration for quantum workloads
creates three concrete problems that are directly experienced by any
practitioner working with QCaaS platforms.

\paragraph{The 1st problem is that backend selection is manual and uninformed.}
The underlying users behavior can be explained by the fact that they pick 
backends based on personal arbitrary aspects such as familiarity with the 
provider, immediate availability of the machine or simply overall general 
convenience. Considering this, they ignore the actual hardware quality metrics 
that matter for their unique circuit design, resulting in a direct loss of 
circuit fidelity that could have been prevented.
Application-oriented benchmarking studies provide hard evidence for this 
unscientific selection process. So choosing the right backend is actually one 
of the most significant variables that decides if a quantum workload will 
succeed or completely degenarete into pure noise~\cite{lubinski2023benchmarks}.

\paragraph{Dynamic calibration data and static programming establish the 2nd problem.}
In reality, the hardware recalibration occurs regularly on a timescale of every 
few hours to days, establishing cycles which constantly alter critical 
performance metrics namely gate error rates, coherence times, and readout 
fidelities. If a scheduling decision is performed at 9:00 AM using an old 
calibration report, it could become useless by 11:AM if the system happens 
to be freshly recalibrated in the meantime.
This is a critical limitation that current public frameworks fail to handle, 
considering that there is no existing open framework that offers an automatic and 
continuous re-evaluation of backend quality using live telemetry data in the exact 
moment a user submits their circuit. 

\paragraph{The 3rd problem is raised by the circuit's size constraints handled by rejection, not by adaptation.}
Currently, when a quantum circuit requires more qubits than the targeted backend 
possesses, it simply crashes forcing the user to resize the circuit or the 
workload manually to make it fit.
The theoretical blueprints to solve this critical constraint are already 
published~\cite{brandhofer2023optimal}. The proposed techniques are wire cutting 
and circuit knitting, which are meant to partition oversized circuits into smaller, 
executable subcircuits. These mathematical methods do in fact exist in early-stage 
standalone software libraries, but nobody has actually put these pieces together 
to work inside a live orchestration backend system. The existing setups do not 
partition the circuit automatically, nor do they treat it as a seamless fallback 
strategy when a workload is too big to fit.

The three problems that were previously raised are deeply linked and therefore 
dependent on each other. If we treat them as isolated it will only yield partial, 
incomplete system improvements; thus a complete architecture is required. This 
thesis presents a real solution that is not modular, but it is unified into an 
experimental framework that optimally allocates resources based on real-time 
backend evaluation while seamlessly splitting oversized workloads.

\section{Research Motivation}
\label{sec:intro:motivation}

The core motivation for this research is actually the direct contradiction in 
the current state of the art. In theory, quantum noise characterization is 
greatly advanced, but in practice, the quantum workload scheduling is still 
quite primitive; this entire thesis drives exactly that gap.
A lot of academic work has already been done in order to better analyze and 
measure hardware errors. Researchers have developed advanced methods such as 
randomized benchmarking~\cite{emerson2005scalable}, crosstalk detection~\cite{sarovar2020detecting}, 
error mitigation~\cite{temme2017error} and validation frameworks~\cite{blume2025qcvv}; 
which are meant to act as a set of tools to observe and partially fix physical 
hardware flaws. So breaking down circuits is not a new math problem since 
Brandhofer et al. \cite{brandhofer2023optimal} already created the algorithms 
that NASQ is using to find the best mathematical places to cut wires and also 
calculated the resulting sampling penalty/overhead.

What has not been yet developed is an orchestration layer that works in a 
multi-cloud infrastructure environment where users can execute their oversized 
circuits. IBM Quantum and AWS Braket are indeed leaders in the quantum race 
but none of them provides a fully automated set of tools like: real-time 
queries across multiple QCaaS providers, circuit scoring against current backend 
quality data, automatic fallback partitioning for capacity errors, dynamic noise 
modelling using real-time hardware metrics and finally returning a unified output 
including both execution and noise degradation data. 

\textsc{nasq} exists to fill the multi-cloud orchestration gap previously mentioned. 
It is to be understood that \textsc{nasq} is not a new algorithm, a hardware 
blueprint, or an error correction code (QECC). In fact, it is an engineering 
contribution that operates at the systems level; an experimental research framework 
that enhances existing QCaaS infrastructure.
\textsc{nasq}'s core goals are to make quantum cloud usage more practical, 
more intelligent, and more scientifically honest. And it achieves this with the help of 
its underlying mechanism that directly links live hardware telemetry to runtime 
scheduling choices and execution fallback strategies.

\section{Research Questions}
\label{sec:intro:rqs}

This thesis is organised around three primary research questions:

\begin{description}
    \item[\textbf{RQ1} (Metric validity)] \textit{Can a multi-factor,
    per-circuit scoring metric derived from live hardware calibration data
    reliably differentiate backend quality and produce measurably better
    execution fidelity than uninformed or static backend selection?}

    This question addresses the core scientific contribution of the Quantum
    Reliability Score (\textsc{qrs}). It asks whether the four-factor formula: 
    gate fidelity, depth penalty, calibration freshness, and topology
    mismatch, correctly ranks backends in a way that translates to improved
    expectation values in empirical measurements.

    \item[\textbf{RQ2} (Capacity extension)] \textit{Can automatic circuit
    partitioning using wire cutting, integrated with live backend capacity
    evaluation, enable the execution of quantum circuits that exceed the qubit
    capacity of every individually available backend?}

    This question addresses the partitioning contribution of \textsc{nasq}.
    It asks whether the framework can transparently handle the transition from
    local to distributed execution, predict infeasibility before committing
    computational resources, and deliver meaningful results for circuits that
    would otherwise be unexecutable.

    \item[\textbf{RQ3} (Noise realism)] \textit{Does constructing
    provider-specific noise models from live calibration data produce
    simulated results that meaningfully reflect the noise characteristics of
    the selected hardware, thereby validating the ``noise-aware'' claim in the
    framework's design?}

    This question addresses whether the noise model construction, using
    thermal relaxation parameters for superconducting backends and
    depolarising models for trapped-ion backends, both derived from live
    \textsc{api} data, produces expectation value degradation that is
    consistent with the \textsc{qrs} predictions and with the known noise
    physics of each hardware type.
\end{description}

\section{Contributions}
\label{sec:intro:contributions}

This thesis makes the following original contributions to the field of
quantum computing systems and QCaaS orchestration:

\begin{enumerate}

    \item \textbf{The Quantum Reliability Score (\textsc{QRS}).}
    A novel per-circuit, per-backend scoring metric that integrates four
    live-calibration-derived factors: gate fidelity ($F_{\text{base}}$),
    circuit depth penalty ($F_{\text{depth}}$), calibration freshness
    ($C_{\text{fresh}}$), and topology mismatch ($T_{\text{penalty}}$). The
    \textsc{qrs} is circuit-specific, calibration-dynamic, and bounded in
    $[0,1]$, addressing the limitations of static metrics such as Quantum
    Volume~\cite{cross2019validating} that capture general hardware capability
    without sensitivity to the specific workload.

    \item \textbf{The \textsc{NASQ} Orchestration Framework.}
    A complete, open-source experimental research framework implementing
    real-time multi-cloud telemetry query, \textsc{qrs}-driven backend
    selection, automatic circuit partitioning with feasibility prediction,
    provider-specific noise model construction, Matrix Product State
    (\textsc{mps}) simulation for large circuits, cost estimation, and
    structured result persistence. 
    The framework integrates the \IBM{} and \Braket{} platforms into a centralized 
    scheduling system, which is validated against real calibration data extracted from 
    production hardware.

    \item \textbf{A Circuit Partitionability Taxonomy.}
    Quantum algorithms were empirically grouped into three distinct families: 
    favorable, resistant, and infeasible for wire cutting. The structural 
    properties of the circuit's entanglement graph define the classification 
    metric, which was rigorously tested through systematic experimentation 
    using the QASMBench benchmark suite. This practical value can be considered 
    a decision-making guide for engineers or practitioners, to help them 
    determine if circuit partitioning fits a specific workload. 

    \item \textbf{Automatic \textsc{MPS}/Statevector Simulation Selection.}
    This contribution relies on threshold-based triggering which is fully 
    abstracted from the user. NASQ will automatically activate MPS mode whenever 
    a circuit exceeds 25 qubits. This decision reduces the exponential complexity 
    problem $\mathcal{O}(2^n)$ down to a polynomial $\mathcal{O}(n \cdot D^2)$, where $D$ represents 
    the bond dimension, which enables a 40-qubit circuit simulation to run directly 
    on commodity hardware, removing the need for a HPC infrastructure and overcoming 
    the standard requirement for terabytes of RAM. 

    \item \textbf{Multi-Day Empirical Validation.}
    An experimental evaluation was run over multiple days to provide the empirical 
    validation; its objective was to capture real-world hardware calibration drifts. 
    By simulating under authentic operational conditions, we acquire methodological 
    advantage. Traditional single-session experiments would not have been enough 
    and would not have reflected reality, as a result of performing within short 
    windows that are artificially stable.

\end{enumerate}

\section{Scope and Limitations}
\label{sec:intro:scope}

There are a number of significant boundaries that need to be drawn here.

\textsc{nasq} is a framework for research and experimental testbed, and not a 
production scheduling service. Its aim is to prove the feasibility, validation 
of the \textsc{qrs} metric, and to offer a repeatable platform for quantum 
orchestration research. It is not meant to solve the general quantum resource 
scheduling problem, nor fault-tolerant quantum computing, which has a totally 
different error model.

The results of all of the experiments reported in this thesis are performed on a 
high fidelity simulation with Qiskit Aer using noise models derived from the live 
hardware calibration data, and not using real quantum hardware. There are practical 
reasons for this: to rigorously evaluate on a statistical basis, with the number of 
shots needed ($5 \times 2048$ shots per circuit per scenario) would be very expensive 
to use cloud billing. They are based on published hardware characterisation methods 
and parameterised using real-time calibration data to give scientific meaningful 
approximations of physical hardware behaviour.

All partitions of a distributed circuit are executed by a single backend: execution 
is always passed to a single device. True heterogeneous multi-backend execution 
(multiple subcircuits run on multiple different providers concurrently) is still 
an open research question. Open engineering and research challenge and is discussed 
as an area for further work in Chapter~\ref{ch:conclusion}.

\section{Thesis Structure}
\label{sec:intro:structure}

The rest of this thesis is structured as follows.

The related literature reviewed in \textbf{Chapter~\ref{ch:related}} covers six areas: quantum backend 
scheduling, noise-adaptive compilation; circuit cutting and distributed quantum 
execution; noise characterisation and error mitigation; quantum benchmarking and 
QCaaS evaluation; multi-cloud orchestration; and Matrix Product State simulation 
techniques. The chapter outlines the gap that \textsc{nasq} is filling in each area.

\textbf{Chapter~\ref{ch:comparative}} offers a systematic comparison of \textsc{nasq} with the most relevant existing 
systems and frameworks, which outlines the dimension of novelty and places the 
contribution in the present state of the art.

The \textsc{nasq} framework is detailed in \textbf{Chapter~\ref{ch:nasq}}, including the framework architecture, 
derivation of the \textsc{qrs} metric, the telemetry system, integration of wire cutting, 
selection of the simulator, construction of the noise model, NASQ pipeline execution, 
cost estimation engine, and persistence layer.

The experimental evaluation is given in \textbf{Chapter~\ref{ch:experiments}}. It outlines the benchmark circuit 
fleet, the three experimental scenarios (full fleet, IonQ excluded, IBM only), 
the statistical methodology and the results for primary circuits (BV, GHZ, QAOA, bigadder, adder), 
and secondary circuits included for limitation analysis (QFT, DNN, VQE).

The results of the experiments are interpreted in \textbf{Chapter~\ref{ch:discussion}}, the pros and cons of 
the \textsc{qrs} metric are discussed and the conclusions drawn in the experiments are presented 
with implications for QCaaS orchestration practitioners.

\textbf{Chapter~\ref{ch:conclusion}} concludes the contributions and again restates the three research 
questions along with direct answers that are based on the experimental results 
and suggests directions for future work, such as real hardware validation, 
multi-backend partitioning, and integration of error mitigation.

%% file: text/ch2-state-of-the-art.tex

\begin{savequote}[8cm]
If I have seen further it is by standing on the shoulders of giants.
  \qauthor{--- Isaac Newton, Letter to Robert Hooke (1675)}
\end{savequote}

\chapter{\label{ch:related}State of the Art}


\section{Overview}
\label{sec:related:overview}

The research landscape relevant to \textsc{nasq} spans six interconnected
areas: quantum backend scheduling and noise-adaptive compilation, circuit
cutting and distributed quantum execution, noise characterisation and error
mitigation, multi-cloud quantum orchestration, Matrix Product State simulation
techniques, and QCaaS platform benchmarking. Each area has produced important
advances, yet each also leaves a specific gap that \textsc{nasq} is designed
to fill. This chapter reviews the most significant work in each area,
identifies its limitations, and situates the contributions of this thesis
relative to the existing literature. A summary of the identified gaps and
their corresponding \textsc{nasq} responses is deferred to
Chapter~\ref{ch:comparative}.

\section{Quantum Backend Scheduling and\texorpdfstring{\\}{ }Noise-Adaptive Compilation}
\label{sec:related:scheduling}

The problem of mapping a quantum circuit to a physical device has been
studied extensively, but the majority of early work treated hardware as a
static, uniform medium. Compilation optimised for gate count or circuit depth
without regard to the spatial variation of error rates across a chip, or to
the temporal variation introduced by daily calibration cycles. The shift
towards noise-aware, variation-sensitive compilation represents one of the
most practically important advances in NISQ-era quantum software.

\subsection{Noise-Adaptive Compiler Mappings}

Murali et al.\ introduced a Satisfiability Modulo Theory (\textsc{smt})-based
compiler that treats circuit-to-hardware mapping as an optimisation problem
parameterised by daily calibration
data~\cite{murali2019noise}. Rather than minimising SWAP insertions on a
static connectivity graph, the compiler actively avoids qubits and coupling
pairs exhibiting high gate error rates or short coherence times, and schedules
gates to complete before decoherence limits are reached. The empirical results
are striking: compared to the standard Qiskit compiler operating without
variation awareness, the noise-adaptive approach achieved an average 2.9$\times$
improvement in circuit success rate, with a maximum improvement of
$18\times$ observed across different days on the same hardware. This number directly 
drives the real-time telemetry design of \textsc{nasq}: If scheduling decisions based 
on yesterday's calibration data can reduce success rates by up to $18\times$, then 
stale data isn't an inconvenience, it's a fundamental threat to result reliability.

The key limitation of this work is architectural scope. The
\textsc{smt}-based optimal solver scales poorly beyond 32 qubits, requiring
heuristic fallbacks for larger devices. More importantly, the framework
operates within a single provider's hardware fleet. It does not query multiple
cloud providers, does not compare across hardware platforms, and provides no
mechanism for routing a circuit to a different provider when the current
device's calibration state is poor.

\subsection{Variation-Aware Mapping and Accelerator Design}

Qureshi and Tannu~\cite{qureshi2021quantum} extended the variation-aware
perspective into a broader architectural analysis of quantum computing as a
domain-specific accelerator paradigm. Their central finding, that
variation-aware allocation, which dynamically avoids high-error physical
qubits and coupling resonators, consistently improves success probability
compared to naive SWAP-minimising mapping, reinforces the core premise of
\textsc{nasq}'s \textsc{qrs} metric. The paper also identifies the
orchestration challenge that remains unaddressed: all performance analysis is
confined to single-processor optimisation, and the problem of selecting among
multiple heterogeneous providers is not considered.

\subsection{Gap Addressed by \textsc{NASQ}}

Both foundational scheduling works assume a single hardware platform and rely
on periodic calibration reports rather than live \textsc{api} queries. Neither
provides a unified cross-provider scoring mechanism. \textsc{nasq} addresses
this gap through the \textsc{qrs} metric, which extends the variation-aware
scheduling philosophy of Murali et al.\ to a multi-cloud setting with
real-time telemetry.

\section{Circuit Cutting and Distributed Quantum Execution}
\label{sec:related:cutting}

As quantum circuit sizes grow beyond the qubit capacities of individual
devices, the problem of decomposing a large circuit into executable
subcircuits has attracted significant research attention. The theoretical
foundation, quasi-probability decomposition (\textsc{qpd}), establishes that
any bipartition of a quantum circuit can be implemented by executing a
polynomial number of modified subcircuits and combining their results
classically, at the cost of an exponential sampling overhead
\cite{brandhofer2023optimal}. The practical challenge is minimising this
overhead through intelligent cut placement.

\subsection{Optimal Partitioning via SMT}

Brandhofer, Polian, and Krsulich presented the most rigorous formalisation of
the circuit partitioning problem to date~\cite{brandhofer2023optimal}. Their
approach constructs a cutting graph from the target circuit and formulates
optimal cut placement as an \textsc{smt} problem, jointly considering wire
cuts and gate cuts to minimise the total sampling overhead $\gamma$, defined
as:
\begin{equation}
    \gamma = \prod_{i=1}^{k} \gamma_i, \qquad \gamma_i = \sum_j \lvert w_{i,j} \rvert
    \label{eq:related:overhead}
\end{equation}
where $w_{i,j}$ are the quasi-probability weights at each cut location.
On a benchmark of 56\% of evaluated circuits, the method reduced quantum
computing overhead by 73\% on average and reduced total qubit requirements by
40\% given a one-hour runtime budget. This work establishes the theoretical
upper bound on partitioning quality and provides the algorithmic basis for the
\texttt{qiskit\_addon\_cutting} library that \textsc{nasq} integrates.

The central limitation is that the \textsc{smt} solver does not consider live
hardware state when selecting cuts: it optimises purely for overhead, without
knowledge of which backends are available, what their qubit capacities are at
the time of submission, or whether the resulting subexperiment count would be
feasible on commodity simulation hardware. This is precisely the integration
that \textsc{nasq} provides.

\subsection{Adaptive Circuit Knitting}

In Adaptive Circuit Knitting (\textsc{ack}), the authors Johnson et al.\ showed that they 
could identify low-entanglement boundaries in the quantum state before execution 
by simulating it through Matrix Product State (MPS)~\cite{johnson2026distributed}. \textsc{ack} is able to locate 
cut positions at locations where the von~Neumann entanglement entropy is minimal, 
thus achieving an up to four order of magnitude reduction of the sampling overhead 
over na\"{i}ve partitioning on disordered Ising models. Although this is a significant 
theoretical step forward, it is based on 1D MPS architectures to monitor entanglement, 
and it grows exponentially in bond dimension for circuits with entanglement structures 
of the volume law in 2D.

\subsection{Generalised Circuit Partitioning}

Burt, Chen, and Leung proposed a generalised circuit partitioning
framework~\cite{burt2024generalised} based on an extended interaction graph
that jointly captures spatial qubit dependencies and temporal (layer-by-layer)
gate dependencies. A genetic algorithm optimises node assignments across
distributed \textsc{qpu}s, achieving superior time scaling of
$\mathcal{O}(nqd)$ and lower average e-bit communication costs compared to
benchmark methods on MaxCut \textsc{qaoa} and Quantum Volume circuits. The
framework differs from \textsc{nasq}'s approach in that it operates via
entanglement distribution (e-bits) rather than classical \textsc{qpd}, and it
does not integrate live backend selection.

\subsection{End-to-End Distributed Quantum Simulation}

Zhang et al.\ developed SimDisQ, the first end-to-end circuit-level
distributed quantum computing simulator that integrates heterogeneous
subcircuit transpilation with inter-\textsc{qpu} communication noise
modelling~\cite{zhang2025simdisq}. SimDisQ demonstrated that mapping a
workload across networked \textsc{qpu}s of smaller size but higher fidelity
can outperform execution on a larger monolithic processor with higher base
noise: a result that empirically validates the distributed execution
philosophy underlying \textsc{nasq}. However, SimDisQ is a simulation
environment rather than an orchestration framework; it does not provide live
backend selection, cost estimation, or \textsc{api} integration with
production cloud hardware.

\subsection{Gap Addressed by \textsc{NASQ}}

Three concrete limitations characterise the circuit cutting literature taken
as a whole. First, all existing systems assume a fixed partition target
and optimise cut placement in isolation from the backend selection problem.
Second, none queries live provider \textsc{api}s to determine current device
capacities before deciding whether cutting is necessary. Third, none
implements a feasibility guard that rejects infeasible configurations before
any computational resources are committed. \textsc{nasq} addresses all three:
partitioning is triggered automatically when the highest-\textsc{qrs} online
backend cannot accommodate the circuit, and rejected before execution when
the resulting subexperiment count exceeds the configurable threshold
$N_{\max} = 512$.

\section{Noise Characterisation and Error Mitigation}
\label{sec:related:noise}

Accurately characterising hardware noise is a prerequisite for meaningful
noise-aware scheduling. The literature provides several complementary
approaches, ranging from component-level benchmarking to circuit-level error
mitigation, each addressing different aspects of the noise characterisation
problem.

\subsection{Crosstalk Detection}

Sarovar et al.\ introduced an operational, model-independent protocol for
detecting and localising crosstalk errors in multi-qubit
systems~\cite{sarovar2020detecting}. The method partitions the device into
disjoint regions, executes randomised subcircuits, and applies causal inference
over probabilistic graphical models to identify conditional dependencies
between qubit regions. Critically, the protocol scales at most cubically with
qubit count, polynomially tractable in contrast to full process tomography.
The key limitation is deliberate: the algorithm sacrifices the ability to
detect high-weight ($\geq 4$) crosstalk to maintain polynomial scaling, and
fails when the faithfulness assumption of the graphical model is violated.

For \textsc{nasq}, this work provides the empirical foundation for noise model
construction: the localised noise maps it produces are precisely the
calibration data structures that \textsc{nasq} ingests from provider
\textsc{api}s and transforms into provider-specific noise models.

\subsection{Frequency-Aware Crosstalk Mitigation}

Ding et al.\ demonstrated that superconducting qubit crosstalk can be
mitigated at the compilation level through frequency-aware scheduling, without
hardware modifications~\cite{ding2020crosstalk}. Their approach formulates
crosstalk avoidance as a graph colouring problem and solves it using a
Welsh-Powell greedy approximation followed by an \textsc{smt} solver,
achieving a 13.3$\times$ average improvement in worst-case program success
rates over traditional compilation. The cost is increased circuit depth due to
serialisation, which in turn increases exposure to $T_1$ and $T_2$ decoherence. 
A trade-off that \textsc{nasq}'s depth penalty factor $F_{\text{depth}}$
explicitly models in the \textsc{qrs} calculation.

\subsection{Zero-Noise Extrapolation and Quasiprobability Mitigation}

Temme, Bravyi, and Gambetta established the theoretical foundations for
software-level error mitigation that does not require additional
qubits~\cite{temme2017error}. Zero-noise extrapolation stretches the noise
parameter and applies Richardson extrapolation to estimate the zero-noise
expectation value. Quasiprobability resampling uses negative-weight probability
distributions to simulate ideal operations from noisy executions. Both
techniques are viable for short-depth circuits, but the estimation variance of
quasiprobability resampling grows exponentially with circuit depth, rendering it
impractical for the 40-200 qubit circuits in \textsc{nasq}'s benchmark fleet.

The relevance to \textsc{nasq} is indirect but important: these techniques
represent the next layer of improvement that could be integrated above
\textsc{nasq}'s noise-aware scheduling, further improving fidelity after
optimal backend selection and noise-model-based simulation have been applied.
This integration is identified as future work in Chapter~\ref{ch:conclusion}.

\subsection{Gap Addressed by \textsc{NASQ}}

The noise characterisation literature has produced excellent measurement
tools, yet the connection between those tools and real-time scheduling
decisions has not been made. Consider the path from a characterised noise
map to an actual backend routing decision: Sarovar et al.\ produce a
crosstalk graph; Ding et al.\ use it to serialise gates; Temme et al.\ use
it to extrapolate noise-free estimates. None of these steps selects a backend,
constructs a simulator noise model at runtime, or feeds the characterisation
output back into a routing decision. \textsc{nasq} takes precisely this step:
calibration data that arrives from the provider \textsc{api} is simultaneously
used to compute the \textsc{qrs} score and to parameterise the noise model
for the selected backend, closing the loop between characterisation and
execution in a single pipeline.

\section{Multi-Cloud Quantum Orchestration}
\label{sec:related:orchestration}

The problem of orchestrating quantum workloads across heterogeneous providers
has begun to attract dedicated research attention, though the field remains
nascent. Classical distributed computing has decades of mature scheduling
theory~\cite{kalra2015review}; quantum orchestration is still developing the
equivalent foundations.

\subsection{Classical Scheduling as Baseline Context}

Kalra and Singh surveyed metaheuristic scheduling techniques in classical
cloud computing, establishing the algorithmic vocabulary: genetic
algorithms, simulated annealing, ant colony optimisation that underpins
task scheduling in heterogeneous compute environments~\cite{kalra2015review}.
This work offers \textsc{nasq} methodological background: the multi-provider backend 
selection problem is structurally similar to the resource allocation problem 
in classical cloud scheduling, with the specific constraints of quantum 
hardware (fidelity, coherence, topology).

\subsection{Classical-Quantum Hybrid Workflows}

Miniskar et al.\ extended the classical-async runtime for IRIS to orchestrate 
classical-quantum workflows using the Quantum Intermediate Representation 
Execution Engine (QIR-EE)~\cite{miniskar2026qiris}. The system adds quantum tasks to the IRIS 
ecosystem, allowing quantum circuits to be dispatched asynchronously to the 
various backends and running the classical analysis concurrently on CPU/GPU 
resources. Parallel execution with 64 independent cores was successfully 
implemented on a 4-qubit GHZ state using circuit knitting without the need to 
wait for the simulators in the queue. The authors' limitation is that scaling 
the hybrid runtimes is a challenging task, with classical-quantum interaction 
latency, schedule coordinating, and integration of error mitigation being 
significant challenges.

\textsc{nasq} and Q-IRIS solve different aspects of the same problem from different 
perspectives: Q-IRIS addresses the classical runtime infrastructure of 
asynchronous hybrid workflows, \textsc{nasq} addresses the intelligence layer, which 
decides on the quantum backend to which to route each workload, and dynamically 
manages capacity constraints.

\subsection{Distributed Quantum Computing: A Survey}

Caleffi et al.\ conducted the most detailed architectural overview of the 
Distributed Quantum Computing (\textsc{dqc}) paradigm, breaking up multi-core, 
multi-computer and multi-farm architectures and their communication 
primitives~\cite{caleffi2024distributed}. The survey highlights the direct connection between \textsc{dqc} 
execution management and the parallel job scheduling problem and the need 
for a trade-off between the execution time of the \textsc{qpu} and the efficiency of 
routing entanglements. Critically, the survey highlights what \textsc{nasq} provides, 
which is a unified noise-aware quantum compiler for \textsc{dqc} which actively leverages 
network and hardware statistics for pre-mapping execution splits.

\subsection{Gap Addressed by \textsc{NASQ}}

The need for \textsc{nasq} has been confirmed by orchestration literature. 
The Caleffi et al.\ survey highlights the lack of a single, noise-aware 
multi-provider orchestration framework as one of the key challenges; Q-IRIS shows 
that the hybrid classical-quantum runtime is feasible, but lacks the intelligence 
for backend selection; and the classical scheduling theory gives algorithmic ideas 
but not direct solutions to the quantum world. \textsc{nasq} addresses this need by offering, 
for the first time, a complete orchestration layer, combining live multi-cloud 
telemetry, \textsc{qrs}-driven selection of the back-end, automatic partitioning of circuits 
and noise-aware simulation, all in one package for production QCaaS environments.

\section{Matrix Product State Simulation}
\label{sec:related:mps}

If a circuit has more than 25 qubits, exact statevector simulation would need to 
store $\mathcal{O}(2^n)$ memory, which is not feasible on commodity hardware for more than 
around 30-35 qubits. For circuits with entanglement entropy that satisfies the 1D 
area law, an alternative method that requires polynomial memory is Matrix Product 
State (\textsc{mps}) simulation.

\subsection{DMRG and the MPS Formalism}

Schollw{\"o}ck provides the complete reformulation of the Density-Matrix 
Renormali\-sation Group (\textsc{dmrg}) algorithm in the \textsc{mps} framework laid the groundwork for all 
future developments in this direction~\cite{schollwock2011dmrg}. The key result that is relevant for quantum 
circuit simulation is the equivalence between \textsc{dmrg} and variational optimisation over the 
\textsc{mps} manifold: A quantum state can be represented as a product of tensors with bond 
dimension $D$, and only $\mathcal{O}(n \cdot D^2)$ memory is required, and the accuracy depends on $D$. The basic 
problem is that this representation is only exact for low entanglement states (1D area law); 
for circuits with volume-law entanglement, the cost of this representation becomes exponential 
in the number of qubits, which brings us back to the statevector cost.

\subsection{MPS Theoretical Foundations}

By interpreting local symmetries and entanglement routing, Cirac et al.\ were 
able to relate the \textsc{mps} and Projected Entangled Pair States (\textsc{peps}) formalisms, 
showing that \textsc{mps} and \textsc{peps} are essentially equivalent to each other in terms 
of their basic parameterisation of area law for the entanglement entropy~\cite{cirac2021mps}. 
The practical implication for \textsc{nasq} is straight-forward: For \textsc{qaoa} circuits, on 
a sparse graph, and \textsc{vqe} circuits with local Hamiltonians (which satisfy the 
area law), the simulation with bond dimension $D = 128$ is reliable, while for 
deeply entangled circuits like \textsc{qft} (which do not satisfy the area law), it is 
unreliable. This theoretical framework directly contributes to \textsc{nasq}'s 
partitionability taxonomy, which considers \textsc{qft} an infeasible cut and simulation 
of the \textsc{mps} unreliable.

\subsection{Quantum Circuit Tensor Networks}

Haghshenas et al.\ advanced the state of the art by replacing dense classical
tensors in \textsc{mps}/\textsc{mera} networks with sparsely parameterised
local quantum circuits, demonstrating that these quantum circuit tensor
networks (\texttt{qMPS}) achieve superior ground-state expressivity with fewer
variational parameters~\cite{haghshenas2022variational}. The practical
limitation is that sampling expectation values on physical hardware incurs
$\mathcal{O}(1/\delta E^2)$ measurement costs, but for simulation purposes the
work confirms that \textsc{mps}-based approaches are both theoretically sound
and computationally practical for the circuit families relevant to near-term
quantum applications.

\subsection{Gap Addressed by \textsc{NASQ}}

\textsc{mps} simulation has been thoroughly studied as a standalone technique
but has not been integrated into an orchestration system in two specific ways
that \textsc{nasq} provides. The first is \textit{automatic threshold-based
activation}: no existing quantum cloud framework selects between statevector
and \textsc{mps} simulation based on circuit width without user intervention.
The second is \textit{noise model co-injection}: no framework injects an
\textsc{mps} simulator and a provider-specific noise model into the same
sampling primitive in a single operation. Together these allow \textsc{nasq}
to simulate 40-qubit circuits on 16\,GB commodity hardware with noise
characteristics derived from live calibration data, a capability that
requires neither specialised hardware nor manual simulator configuration.

\section{QCaaS Benchmarking and Platform Evaluation}
\label{sec:related:benchmarking}

The question of how to fairly evaluate quantum hardware across providers has
driven a distinct research strand focused on benchmarking methodology. The
evolution from single-number synthetic metrics to application-oriented,
multi-dimensional evaluation frameworks directly informs how \textsc{nasq}'s
experimental results should be interpreted and presented.

\subsection{Quantum Volume}

Cross et al.\ introduced the concept of Quantum Volume ($V_Q$) which is defined as 
the maximum possible random square circuit that a device can implement, in the 
mathematical sense $V_Q = 2^{\min(d,m)}$ with $d$ and $m$ representing the depth and width 
of the circuit, respectively~\cite{cross2019validating}. One of the things that Quantum Volume is 
useful for is to give a useful single number capability summary: systems with 
greater connectivity and optimized compilation toolchains have larger $V_Q$ values. 
As a volume-based measure, however, Quantum Volume does not accurately predict 
application-specific workload performance, particularly those that are very parallel 
(wide and shallow) or very sequential (narrow and deep). This restriction spurs the 
per-circuit, per-backend nature of \textsc{nasq}'s \textsc{qrs} measurement.

\subsection{Application-Oriented Performance Benchmarks}

Lubinski et al.\ created the QED-C benchmark suite that tests a number of 
realistic quantum applications, such as \textsc{qft}, Grover's algorithm, and \textsc{vqe}, on IBM, 
IonQ and Rigetti hardware through a volumetric visual framework~\cite{lubinski2023benchmarks}. The key 
results are that, unsurprisingly, the actual application fidelity of empirical 
circuits is not always consistent with the theoretical single number predictions; 
wide but shallow circuits often perform better than expected, and the layout decisions 
made by the compiler can have a greater impact than expected on the final reliability. 
The authors' identified benchmarking methodology gap is exactly what \textsc{nasq} is solving 
for: the variability of noise mechanisms in quantum devices makes that an average 
result fidelity across providers is misleading, and different \textsc{api}s (Qiskit versus Braket) 
make getting full cross-platform consistency difficult.

\subsection{SupermarQ: Feature-Vector Benchmarking}

Tomesh et al.\ introduced SupermarQ, a hardware-agnostic benchmark suite that
characterises each application by six feature vectors: program communication,
critical depth, entanglement ratio, parallelism, liveness, and
measurement~\cite{tomesh2022supermarq}. Evaluated across 8 applications on 9
cloud \textsc{qpu}s, SupermarQ demonstrated that competitive hardware
advantages emerge when applications are matched to specific hardware
strengths. For example, circuits with high connectivity requirements
benefit disproportionately from all-to-all topologies such as IonQ's. This
finding directly validates \textsc{nasq}'s topology mismatch penalty
$T_{\text{penalty}}$: the \textsc{qrs} metric quantifies, for each specific
circuit, the fidelity cost of executing on a constrained topology that
requires \textsc{swap} insertions.

The key limitation of SupermarQ is that its evaluation is conducted offline
on static hardware snapshots; it does not provide a mechanism for real-time
cross-platform scheduling decisions.

\subsection{Gap Addressed by \textsc{NASQ}}

Benchmarking research has established that cross-platform hardware evaluation
is both necessary and methodologically non-trivial, but all existing
frameworks produce post-hoc analyses rather than pre-execution scheduling
intelligence. \textsc{nasq} closes this loop: the same cross-platform
evaluation logic that benchmarking frameworks apply retrospectively is
implemented in \textsc{nasq} as a real-time scoring function executed at
circuit submission time, with results used immediately to route the workload
to the most appropriate available backend.

\section{Summary of the Literature and Research Positioning}
\label{sec:related:summary}

Table~\ref{tab:related:gaps} summarises the six literature areas reviewed in
this chapter, the specific limitation or gap identified in each, and the
corresponding \textsc{nasq} component that addresses it.

\begin{table}[htbp]
\caption[Literature gaps and corresponding \textsc{nasq} responses.]{%
Literature gaps and corresponding \textsc{nasq} responses. Each row
identifies one research area, its primary open problem, and the
\textsc{nasq} component that addresses it.}
\label{tab:related:gaps}
\small
\begin{tabularx}{\linewidth}{@{}lXX@{}}
\toprule
\textbf{Area} & \textbf{Primary Gap} & \textbf{\textsc{NASQ} Response} \\
\midrule
Backend scheduling
    & Single-provider; static calibration snapshots; no cross-cloud routing
    & \textsc{qrs} metric with live multi-cloud telemetry \\
\addlinespace
Circuit cutting
    & Decoupled from backend selection; no feasibility prediction; no
      live capacity awareness
    & Integrated partitioning with infeasibility guard \\
\addlinespace
Noise characterisation
    & Characterisation not connected to real-time scheduling decisions
    & Provider-specific noise models from live \textsc{api} data \\
\addlinespace
Multi-cloud orchestration
    & No unified noise-aware framework connecting telemetry to routing
      and capacity management
    & Complete \textsc{nasq} orchestration pipeline \\
\addlinespace
\textsc{mps} simulation
    & No automatic threshold selection or noise integration in
      orchestration systems
    & Automatic statevector/\textsc{mps} selection at 25-qubit threshold \\
\addlinespace
QCaaS benchmarking
    & Offline, post-hoc analysis; no real-time cross-platform
      scheduling intelligence
    & Real-time \textsc{qrs} scoring at submission time \\
\bottomrule
\end{tabularx}
\end{table}

The literature review confirms that \textsc{nasq} occupies a novel position
in the research landscape. While individual components: \textsc{qpd}-based
circuit cutting, variation-aware compilation, \textsc{mps} simulation, and
application-oriented benchmarking, each have dedicated prior work,
no existing system combines these elements into a unified, real-time,
multi-cloud orchestration framework. The following chapter formalises this
positioning through a structured comparative analysis.

%% file: text/ch3-comparative-analysis.tex
\begin{savequote}[8cm]
The purpose of computing is insight, not numbers.
  \qauthor{--- Richard Hamming,
  \textit{Numerical Methods for Scientists and Engineers} (1962)}
\end{savequote}

\chapter{\label{ch:comparative}Comparative Analysis}


\section{Comparison Dimensions}
\label{sec:comparative:dimensions}

To compare \textsc{nasq} to existing systems, both technically precise dimensions, and 
dimensions that can be directly traced to the research gaps identified 
in Chapter~\ref{ch:related} are necessary. Seven dimensions are
used throughout this chapter, each corresponding to a concrete capability
that distinguishes reactive, intelligence-driven orchestration from static or
single-purpose approaches.

\paragraph{D1 — Multi-cloud provider support.}
Whether the system can query, evaluate, and route workloads across backends
from more than one cloud provider (e.g.\ IBM Quantum and AWS Braket
simultaneously), as opposed to operating within a single provider's
hardware fleet.

\paragraph{D2 — Real-time calibration integration.}
Whether backend quality metrics are derived from live hardware telemetry at
the moment of circuit submission, rather than from static hardware
specifications or periodically updated calibration reports ingested offline.

\paragraph{D3 — Per-circuit backend scoring.}
Whether the system computes a backend quality score that is specific to the
circuit being scheduled, accounting for its width, depth, gate composition,
and interaction graph, rather than applying a single general-purpose metric
equally to all workloads.

\paragraph{D4 — Automatic circuit partitioning.}
Whether the system transparently partitions circuits that exceed every
available backend's qubit capacity, using wire cutting or gate cutting, as
an automatic fallback rather than returning an error to the user.

\paragraph{D5 — Provider-specific noise modelling.}
Whether execution is accompanied by a noise model constructed from the
selected backend's live calibration data, enabling realistic simulation that
reflects the hardware's current error environment rather than an idealised
noise-free model.

\paragraph{D6 — Adaptive simulation (MPS/statevector).}
Whether the system automatically selects an appropriate classical simulation
method based on circuit size, specifically activating Matrix Product State
simulation for large circuits to avoid statevector memory exhaustion.

\paragraph{D7 — Cost estimation and feasibility prediction.}
Whether the system estimates monetary execution cost and predicts feasibility
(e.g.\ subexperiment count thresholds) before committing computational
resources, allowing the user to make informed decisions prior to execution.

\section{Comparison Table}
\label{sec:comparative:table}

Table~\ref{tab:comparative:main} compares \textsc{nasq} against five
representative systems from the related work: the noise-adaptive compiler of
Murali et al.~\cite{murali2019noise}, the SupermarQ benchmarking
suite~\cite{tomesh2022supermarq}, the optimal partitioning framework of
Brandhofer et al.~\cite{brandhofer2023optimal}, the Q-IRIS hybrid workflow
runtime~\cite{miniskar2026qiris}, and the QED-C application benchmarks of
Lubinski et al.~\cite{lubinski2023benchmarks}.

These five systems were selected because they collectively represent the most
advanced publicly available work in the six literature areas reviewed in
Chapter~\ref{ch:related}. Systems that address only a single narrow aspect
(e.g., pure error mitigation or single-gate characterisation) are excluded
from the table as they operate at a different level of abstraction and are not
direct comparators to an end-to-end orchestration framework.

\begin{table}[htbp]
\caption[Capability comparison of \textsc{nasq} against related systems.]{%
Capability comparison of \textsc{nasq} against the five most closely related
existing systems across the seven dimensions defined in
Section~\ref{sec:comparative:dimensions}.
\checkmark~= full support; $\sim$~= partial or limited support;
\texttimes~= not supported.}
\label{tab:comparative:main}
\footnotesize 
\setlength{\tabcolsep}{3.5pt} 
\begin{tabularx}{\linewidth}{@{} >{\raggedright\arraybackslash}X *{6}{c} @{}}
\toprule
\textbf{Dimension}
    & \textbf{\textsc{NASQ}}
    & \textbf{Murali}
    & \textbf{SupermarQ}
    & \textbf{Brandhofer}
    & \textbf{Q-IRIS}
    & \textbf{QED-C} \\
    & \textbf{(this work)}
    & \textbf{2019}
    & \textbf{2022}
    & \textbf{2023}
    & \textbf{2026}
    & \textbf{2023} \\
\midrule
D1 Multi-cloud support
    & \checkmark & \texttimes & $\sim$ & \texttimes & $\sim$ & $\sim$ \\
D2 Real-time calibration
    & \checkmark & $\sim$ & \texttimes & \texttimes & \texttimes & \texttimes \\
D3 Per-circuit backend scoring
    & \checkmark & $\sim$ & $\sim$ & \texttimes & \texttimes & \texttimes \\
D4 Automatic circuit partitioning
    & \checkmark & \texttimes & \texttimes & \checkmark & $\sim$ & \texttimes \\
D5 Provider-specific noise modelling
    & \checkmark & \texttimes & \texttimes & \texttimes & \texttimes & \texttimes \\
D6 Adaptive MPS/statevector
    & \checkmark & \texttimes & \texttimes & \texttimes & \texttimes & \texttimes \\
D7 Cost estimation / feasibility
    & \checkmark & \texttimes & \texttimes & $\sim$ & \texttimes & \texttimes \\
\midrule
\textbf{Dimensions satisfied}
    & \textbf{7/7} & \textbf{1/7} & \textbf{1/7}
    & \textbf{2/7} & \textbf{1/7} & \textbf{1/7} \\
\bottomrule
\end{tabularx}
\end{table}

\noindent The partial ($\sim$) ratings warrant clarification:

\begin{itemize}

    \item \textbf{Murali 2019 — D2 (partial):} The compiler does integrate
    calibration data, but from a daily snapshot retrieved before compilation
    rather than from a live query at submission time. The system has no
    mechanism for detecting mid-day hardware drift.

    \item \textbf{Murali 2019 — D3 (partial):} Mapping decisions are
    circuit-specific in the sense that they consider the gate composition and
    qubit interactions, but the scoring is not formalised as a portable,
    reusable metric applicable across providers.

    \item \textbf{SupermarQ 2022 — D1 (partial):} The benchmark suite was
    evaluated across IBM, IonQ, and Rigetti, but this is an offline
    experimental design rather than a runtime multi-cloud routing capability.

    \item \textbf{SupermarQ 2022 — D3 (partial):} Feature vectors characterise
    each circuit, enabling hardware matching in principle, but the system
    provides no automated scheduling decision; the matching is performed
    manually by researchers post-hoc.

    \item \textbf{Brandhofer 2023 — D7 (partial):} Sampling overhead $\gamma$
    is computed and reported, which functions as a proxy for feasibility, but
    no monetary cost model is provided and no threshold-based rejection
    mechanism is implemented.

    \item \textbf{Q-IRIS 2026 — D1 (partial):} The framework supports
    heterogeneous backends within the IRIS runtime ecosystem, but is
    not designed for live multi-cloud API integration with production QCaaS
    providers such as IBM Quantum and AWS Braket.

    \item \textbf{Q-IRIS 2026 — D4 (partial):} Circuit knitting is supported
    as part of the QPD workflow, but partitioning is not applied automatically
    as a capacity-triggered fallback; it is a user-configured execution mode.

    \item \textbf{QED-C 2023 — D1 (partial):} Benchmarking was conducted
    across three providers, but this is a static evaluation campaign rather
    than a dynamic routing system.

\end{itemize}

\section{Identified Research Gaps and Novelty Statement}
\label{sec:comparative:gaps}

The comparison table exposes four gaps that no existing system addresses
in combination. Taken together, they define the precise novel space that
\textsc{nasq} occupies.

\paragraph{Gap 1 — The live telemetry–scheduling disconnect.}
Every existing scheduling and compilation system either uses static hardware
specifications (SupermarQ, Brandhofer, QED-C) or periodic calibration
snapshots (Murali 2019). None queries live provider \textsc{api}s at
submission time and incorporates the resulting data directly into a
multi-factor scoring function before routing the workload. 
This gap is consequential: Murali et al.\ have shown that variation in the hardware 
within a single day can change the success rate for a circuit by up to $18\times$~\cite{murali2019noise} and 
a scheduling decision based on data collected during the morning calibration could 
be wrong by the afternoon. \textsc{nasq} solves this by creating a new shadow profile for 
each backend that is available, before calculating any \textsc{qrs} scores.

\paragraph{Gap 2 — The provider boundary problem.}
All prior scheduling and compilation works are implicitly or explicitly
single-provider systems. Murali 2019 and Qureshi \& Tannu 2021 evaluate
exclusively on IBM hardware; Brandhofer 2023 is hardware-agnostic in theory
but provides no mechanism for querying multiple providers' live state; Q-IRIS
operates within the IRIS ecosystem without native integration to commercial
QCaaS APIs. \textsc{nasq} is the first framework to implement unified
telemetry extraction from both IBM Quantum and AWS Braket, normalised into a
common shadow profile schema, scored by the same \textsc{qrs} formula, with
the winner selected automatically.

\paragraph{Gap 3 — Partitioning without orchestration context.}
Brandhofer et al.\ establish the theoretical optimum for cut placement but
operate in complete isolation from backend selection. The framework does not
know which backends are online, what their current qubit capacities are, or
whether the resulting subexperiment count is feasible on available simulation
hardware. \textsc{nasq} integrates the Brandhofer library as one component
of a larger pipeline: partitioning is triggered automatically when the
highest-\textsc{qrs} online backend cannot accommodate the circuit, and
rejected when the subexperiment count exceeds the feasibility threshold.

\paragraph{Gap 4 — Noise realism without simulation intelligence.}
The noise characterisation literature provides excellent measurement tools,
but none connect characterisation to a simulation layer that uses the output
to parameterise a provider-specific noise model at runtime. Existing
simulations either use a generic depolarising model unconnected to real
hardware, or use no noise model at all. \textsc{nasq} closes this gap by
constructing models directly from the same live calibration data used for
\textsc{qrs} scoring: thermal relaxation plus depolarising for superconducting
backends, pure depolarising for trapped-ion backends.

\paragraph{Novelty summary.}
\textsc{nasq}'s novelty is systemic rather than algorithmic. No individual
component is theoretically unprecedented: the \textsc{qrs} formula extends
variation-aware scheduling~\cite{murali2019noise}; the partitioning system
integrates the Brandhofer library~\cite{brandhofer2023optimal}; the
\textsc{mps} simulation builds on the formalism of Schollwöck, Cirac, and
Haghshenas; and the noise models are parameterised using calibration data
whose formats are defined by IBM and AWS. The original contribution lies in
the orchestration layer that connects these elements into a unified,
real-time, multi-cloud system. \textsc{nasq} is the first system to
simultaneously satisfy all seven dimensions in
Table~\ref{tab:comparative:main} presents a score of 7/7 against a best-in-class
competitor score of 2/7.

The gaps RQ1, RQ2 and RQ3 are directly mapped to the research questions stated 
in Chapter~\ref{ch:introduction}, which are: Gap 1: live telemetry scoring, Gap 2: partitioning with 
orchestration context, Gap 3: noise realism The complete technical description 
of the \textsc{nasq} framework is given in the following chapter.

%% file: text/ch4-proposed-solution.tex

\begin{savequote}[8cm]
The art of programming is the art of organising complexity.
  \qauthor{--- Edsger W.\ Dijkstra}
\end{savequote}

\chapter{\label{ch:nasq}Proposed Solution: The \textsc{NASQ} Framework}


\section{Framework Overview and Design Philosophy}
\label{sec:nasq:overview}

\textsc{nasq} is an experimental research framework for real-time, noise-aware orchestration 
of the backend of heterogeneous Quantum Computing as a Service (QCaaS) environments. \textsc{nasq} is 
not a monolithic application, but rather a research testbed composed of modular 
components, all of which address the entire quantum workload lifecycle, from 
circuit ingestion to reconstruction of the results to persistence.

The framework is based on three principles. First, \textit{calibration-awareness}: all 
backend scoring and execution decisions are made using live telemetry taken 
from provider APIs at runtime, not by static hardware specifications. Second, 
\textit{capacity transparency}: When a circuit uses more qubits than any currently 
available backend, \textsc{nasq} does not silently fail. It automatically divides the 
circuit with wire cutting and alerts the user of the overhead, before executing. 
Third, \textit{realistic simulation}: executions are executed using provider-specific noise 
models based on live calibration data, thus providing results that are 
representative of the actual error environment of the selected hardware.

The complete \textsc{nasq} pipeline consists of eight stages that are executed in order for 
each circuit submission: 
\begin{enumerate}
    \item Circuit sanitisation and metric extraction
    \item Live multi-cloud telemetry query (\IBM{} and \Braket{})
    \item Fleet-wide \textsc{qrs} evaluation and backend selection
    \item Automatic circuit partitioning decision
    \item Cost estimation
    \item Noise model construction from winning backend's calibration data
    \item Execution with \textsc{mps}-capable simulator and noise model
    \item Result reconstruction, persistence and export
\end{enumerate}

\section{Framework Architecture}
\label{sec:nasq:architecture}

\begin{figure}[htbp]
    \centering
    \includegraphics[width=\linewidth]{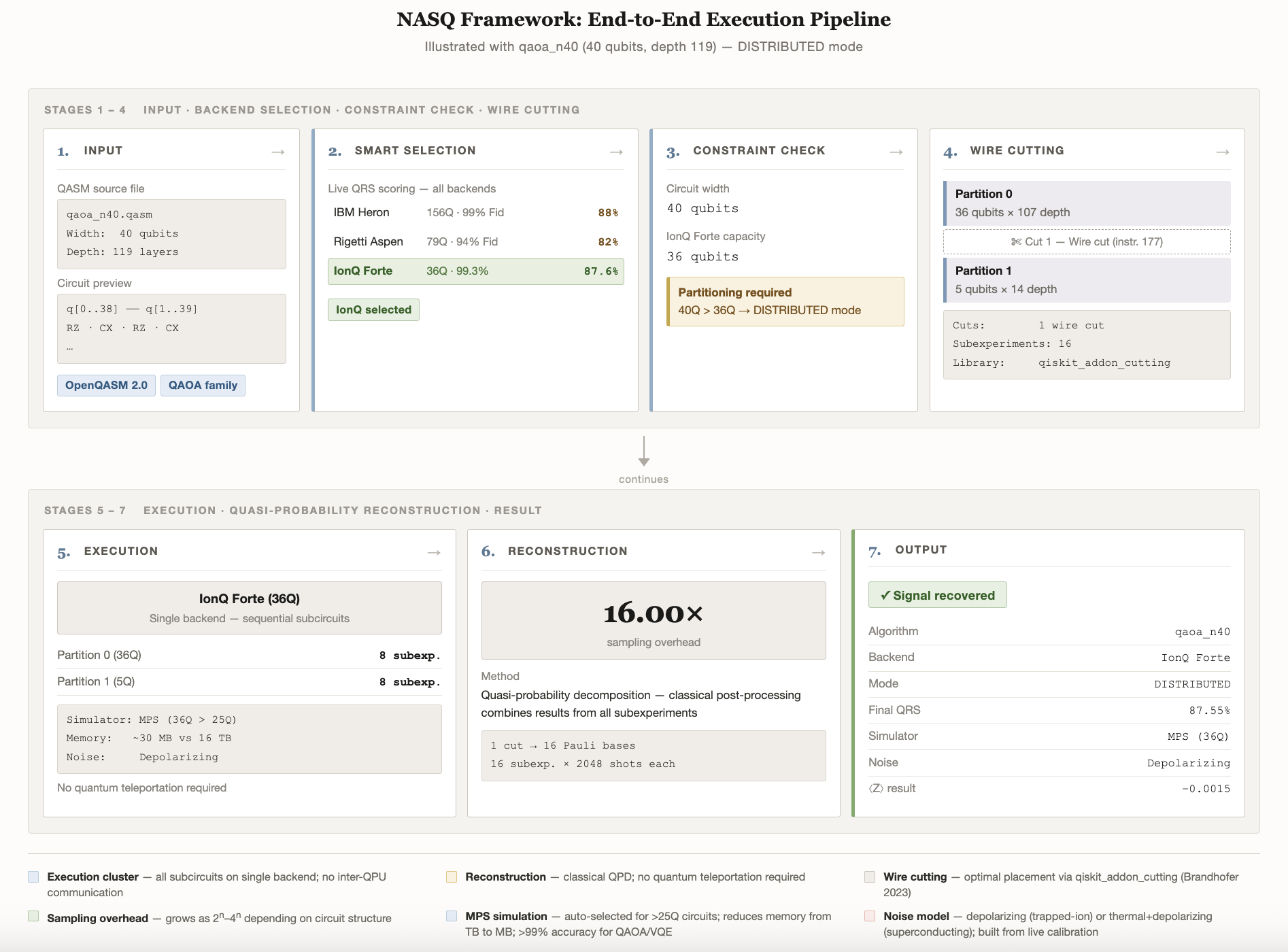}
    \caption[End-to-end \textsc{nasq} pipeline for \texttt{qaoa\_n40}.]{%
    End-to-end \textsc{nasq} pipeline illustrated with a concrete execution of
    \texttt{qaoa\_n40} (40 qubits, 119 layers). Stage~1 ingests the
    \textsc{qasm} file. Stage~2 scores three candidate backends by
    \textsc{qrs}; IonQ Forte wins at 87.6\%. Stage~3 detects that the
    40-qubit circuit exceeds IonQ's 36-qubit capacity. Stage~4 applies one
    wire cut producing two partitions (36Q$\times$107 depth,
    5Q$\times$14 depth) and 16 subexperiments. Stage~5 executes all
    subexperiments sequentially with \textsc{mps} simulation ($\sim$30\,MB
    vs 16\,TB statevector) and a depolarising noise model. Stage~6 applies
    quasi-probability reconstruction. Stage~7 returns $\Zexp = -0.0015$
    with status \textit{Signal Recovered}.}
    \label{fig:arch}
\end{figure}

The \textsc{nasq} architecture is based on microservices, broken down into five major layers. 
A concrete end-to-end run of the \texttt{qaoa\_n40} circuit on the real circuit is presented, 
from the live backend score to the capacity detection, partitioning, \textsc{mps} simulation, 
and reconstruction of the results with real metrics from the experimental campaign, 
as shown in Figure~\ref{fig:arch}.

\paragraph{API Clients Layer.}
Two dedicated metadata clients handle live telemetry extraction:
\texttt{IBMMetadataClient} queries the \IBM{} Runtime Service via the
\texttt{QiskitRuntimeService} \textsc{api}~\cite{javadi2024quantum}, extracting coupling maps,
two-qubit gate error rates, $T_1$/$T_2$ coherence times, and current queue
depths for all operational backends. \texttt{BraketMetadataClient} queries
the \Braket{} \texttt{AwsDevice} \textsc{api}, retrieving equivalent
calibration data for IonQ, Rigetti, IQM, and AQT devices. 
\textit{All} backends are returned from both clients, regardless of whether they are running 
or not, and each profile is marked with an \texttt{online} flag to prevent offline backends 
from being run while they are still in the evaluation log.

\paragraph{QRS Engine Layer.}
The core scientific contribution of \textsc{nasq} resides in this layer. It
contains the \texttt{QRSCalculator}, the \texttt{WireCuttingPartitioner}, the
\texttt{NoiseModelBuilder}, the \texttt{SimulatorSelector}, and the
\texttt{CostEstimator}. Each component is described in the following
sections.

\paragraph{Execution Layer.}
The execution layer receives the selected backend profile, the partitioned
circuit (or the uncut circuit in \textsc{local} mode), and the constructed
noise model. It instantiates a \texttt{SamplerV2} primitive with the
appropriate backend options and dispatches the workload. In \textsc{local}
mode a single transpiled circuit is submitted. In \textsc{distributed} mode
the layer iterates over the subexperiment dictionaries produced by
\texttt{generate\_cutting\_experiments} and calls
\path{reconstruct_expectation_values} from the
\texttt{qiskit\_addon\_cutting} library to produce the final expectation
value.

\paragraph{Persistence Layer.}
Results are serialised to a structured JSON document and written to a per-circuit 
directory, with a flat \texttt{latest\_run.json} for \textsc{api} use and via \texttt{NASQDatabase} to an 
SQLite database. At \texttt{INFO} level full text audit logs are written to a set of 
timestamped log files in \texttt{audit/<circuit\_name>/}.

\begin{figure}[htbp]
    \centering
    \includegraphics[width=\linewidth]{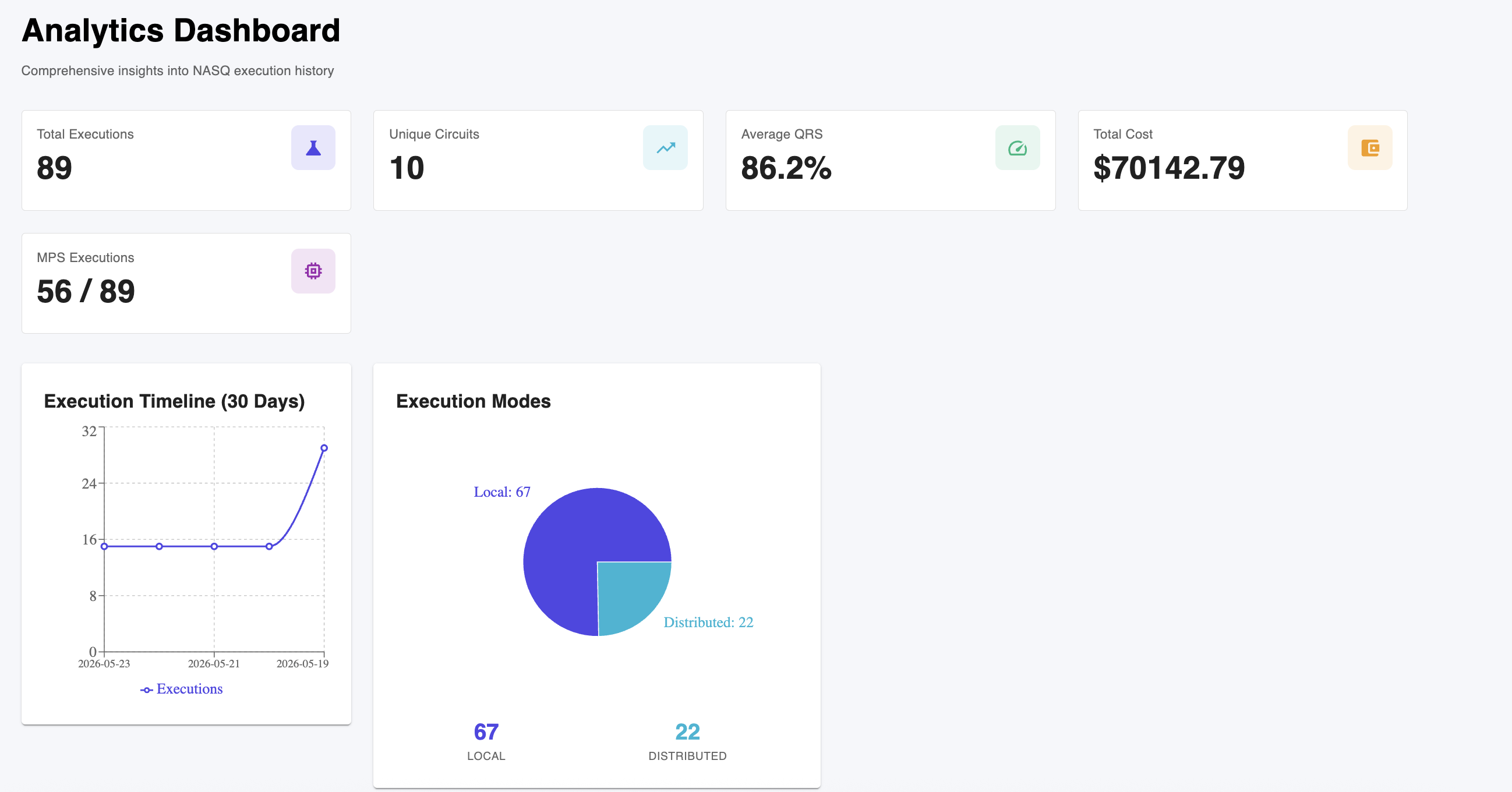}
    \caption[\textsc{nasq} frontend dashboard - execution overview.]{%
    \textsc{nasq} frontend dashboard showing aggregate execution metrics
    after the full experimental campaign: 89 total executions across 10
    unique circuits, fleet-wide average \textsc{qrs} of 86.2\%, 56 of 89
    executions using \textsc{mps} simulation, and the 5-day execution
    timeline (19--23 May 2026). The pie chart confirms the
    \textsc{local}/\textsc{distributed} split of 67:22.}
    \label{fig:dash_a}
\end{figure}

\begin{figure}[htbp]
    \centering
    \includegraphics[width=\linewidth]{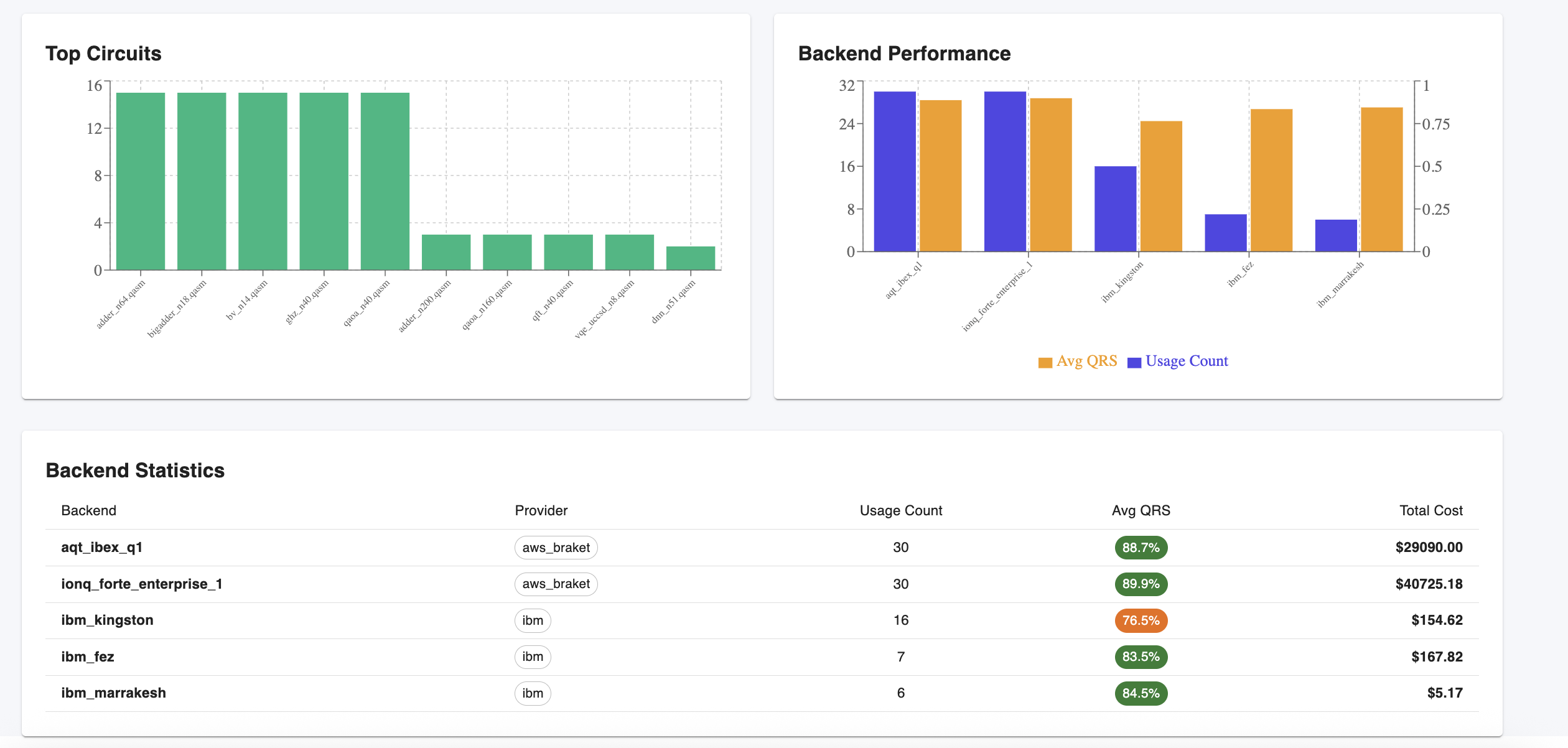}
    \caption[\textsc{nasq} frontend dashboard - backend analytics.]{%
    Backend statistics panel showing per-backend usage count, average
    \textsc{qrs}, and total estimated cost across all executions. AQT and
    IonQ each served 30 executions at average \textsc{qrs} scores of 88.7\%
    and 89.9\% respectively; IBM backends collectively served 29 executions
    at substantially lower cost (\$327 vs \$69,815 for the two
    \Braket{} providers).}
    \label{fig:dash_b}
\end{figure}

\paragraph{Frontend Dashboard.}
The execution history, per-run metrics, \textsc{mps} and noise 
information, and aggregate analytics are displayed in a React/TypeScript 
dashboard that is served by a FastAPI backend. The frontend fetches \textsc{rest} \textsc{api} 
and displays an interactive history table, expandable detail panels, backend 
comparison charts, and an analytics page that monitors \textsc{mps} usage counts, 
average scores on \textsc{qrs} and cumulative cost estimates. The experimental campaign 
dashboard observed is presented in Figures~\ref{fig:dash_a} and~\ref{fig:dash_b}.

\section{The Quantum Reliability Score}
\label{sec:nasq:qrs}

\subsection{Motivation and Design Rationale}

Current single-number metrics for backends are general hardware capabilities and 
are not sensitive to which circuit is being executed, including 
Quantum Volume~\cite{cross2019validating}. A 40-qubit QAOA circuit
and a 10-qubit QFT circuit stress different hardware properties and therefore
require different ranking criteria. The Quantum Reliability Score
(\textsc{qrs}) is designed as a \textit{per-circuit, per-backend} scoring
function that integrates four factors derived entirely from live calibration
data. The rationale for each factor is grounded in the noise-adaptive
compilation literature \cite{murali2019noise,qureshi2021quantum}: gate
fidelity, circuit depth, calibration freshness, and topology mismatch penalty
collectively determine the probability that a given circuit will execute
faithfully on a given backend at a given moment in time.

Most closely related to \textsc{qrs} is the heuristic scoring approach of
Nation and Treinish~\cite{nation2023suppressing}, who compute calibration-derived
cost functions over isomorphic circuit subgraphs to improve qubit layout selection
within a single IBM device. The \textsc{qrs} differs in three respects: it operates
across multiple cloud providers simultaneously; it incorporates a calibration
freshness term $\Cfresh$ modelling temporal decay of calibration reliability, which
has no equivalent in prior scoring functions; and it is applied as a
pre-submission routing decision rather than a post-compilation layout optimisation.

\subsection{Formal Definition}

The \textsc{qrs} for a circuit $C$ on backend $B$ at time $t$ is defined as:
\begin{equation}
    \text{\textsc{qrs}}(C, B, t)
        = \Fbase(B,t)
        \;\times\; \Fdepth(C,B)
        \;\times\; \Cfresh(B,t)
        \;\times\; \bigl(1 - \Tpenalty(C,B)\bigr)
    \label{eq:qrs}
\end{equation}
where each factor is defined below. The \textsc{qrs} is bounded to $[0, 1]$,
with higher values indicating greater expected fidelity.

\subsection{Component Analysis}

\paragraph{Gate Fidelity Factor $\Fbase$.}
The base fidelity factor captures the intrinsic gate quality of the backend
at the time of evaluation:
\begin{equation}
    \Fbase(B,t)
        = \bigl(1 - e_{2q}(B,t)\bigr)^{g_{2q}(C,B)}
          \;\times\;
          \bigl(1 - e_{r}(B,t)\bigr)^{n_q(C)}
    \label{eq:fbase}
\end{equation}
where $e_{2q}(B,t)$ is the average two-qubit gate error rate extracted from
the backend calibration at time $t$, $g_{2q}(C,B)$ is the number of
two-qubit gates in circuit $C$ after transpilation to backend $B$'s basis
gate set, $e_r(B,t)$ is the average readout error rate, and $n_q(C)$ is the
circuit width. The formula follows the product-of-gate-fidelities
approximation standard in the NISQ literature \cite{murali2019noise} and
assumes independent, identically distributed errors per gate. An
approximation that breaks down in the presence of correlated crosstalk
\cite{sarovar2020detecting} but remains sufficient for backend comparison
purposes.

\paragraph{Depth Penalty Factor $\Fdepth$.}
Deeper circuits accumulate more decoherence. The depth factor penalises
backends that, after transpilation, produce circuits whose execution duration
approaches the hardware coherence limit:
\begin{equation}
    \Fdepth(C,B)
        = \exp\!\left(-\alpha \cdot \frac{d_{\text{transp}}(C,B)}{T_{2}(B)}\right)
    \label{eq:fdepth}
\end{equation}
where $d_{\text{transp}}(C,B)$ is the transpiled circuit depth on backend
$B$, $T_2(B)$ is the median $T_2$ coherence time of the backend, and
$\alpha = 0.001$ is a dimensionless scaling constant.
The value $\alpha = 0.001$ has been chosen to provide a penalty of about $e^{-0.1} \approx 0.905$ 
from a circuit that occupies 0.1\% of the depth of the $T_2$ window (a typical \textsc{nisq} 
workload depth) and matches the observed \textsc{qrs} spread in the experimental fleet. 
The exponential decay form is similar to the loss of coherence predicted by the 
Lindblad master equation in the presence of Markovian dephasing noise~\cite{temme2017error}.

\paragraph{Calibration Freshness Factor $\Cfresh$.}
Over time, hardware drifts and the calibration data for quantum hardware becomes 
increasingly out of date. The introduction of the freshness factor results in 
a time penalty:
\begin{equation}
    \Cfresh(B,t)
        = \exp\!\left(-\beta \cdot \frac{\Delta t(B,t)}{T_{\text{cal}}}\right)
    \label{eq:cfresh}
\end{equation}
with $\Delta t(B,t) = t - t_{\text{cal}}(B)$ the elapsed time since the last calibration cycle, 
$T_{\text{cal}} = 24\,\text{hours}$ the reference calibration window, and $\beta = 1.0$.
The 24-hour window reflects IBM
Quantum's published daily calibration schedule, whereby backends undergo full
recalibration approximately once per day~\cite{cross2019validating}; a backend
calibrated within the last 24 hours receives $\Cfresh \approx 1$. With
$\beta = 1.0$, a backend whose calibration is exactly 24 hours stale receives
$\Cfresh = e^{-1} \approx 0.368$, a substantial penalty consistent with the
magnitude of intra-day hardware drift reported by Murali
et~al.~\cite{murali2019noise}. Backends with stale calibration data are
penalised proportionally.

\paragraph{Topology Mismatch Penalty $\Tpenalty$.}
Backends with limited qubit connectivity (e.g., IBM heavy-hex topology)
require SWAP gate insertions when executing circuits with non-local
interactions. Each SWAP gate contributes three CNOT gates and proportionally
degrades fidelity. The topology penalty is defined as:
\begin{equation}
    \Tpenalty(C,B)
        = \min\!\left(1,\;
          \frac{n_{\text{SWAP}}(C,B) \cdot e_{2q}(B,t) \cdot 3}
               {F_{\text{threshold}}}\right)
    \label{eq:tpenalty}
\end{equation}
where $n_{\text{SWAP}}(C,B)$ is the number of SWAP gates inserted during
transpilation~\cite{zulehner2018efficient}, and $F_{\text{threshold}} = 0.1$
is a normalisation constant chosen so that a single SWAP gate on a backend
with $e_{2q} = 0.01$ (a typical NISQ error rate) contributes a penalty of
$3 \times 0.01 / 0.1 = 0.30$, reflecting that each SWAP decomposes into three
CNOT-equivalent operations each of which has probability $e_{2q}$ of failure.
Backends with all-to-all connectivity (IonQ, AQT) incur zero SWAP overhead
and receive $\Tpenalty = 0$, directly corresponding to their observed
\textsc{qrs} advantage in the experimental results
(Section~\ref{sec:exp:qrs}).

\subsection{Properties and Sensitivity Analysis}

The \textsc{qrs} metric satisfies several desirable properties. It is
\textit{monotonically decreasing} with gate error rates, circuit depth, and
SWAP count: deteriorating hardware conditions strictly reduce the score. 
It is \textit{bounded}: For all physically plausible inputs, $\text{\textsc{qrs}} \in [0,1]$. It is 
\textit{calibration-dynamic}: scores calculated on the same backend and circuit over different 
time periods can vary, reflecting hardware drift. Lastly, it is \textit{circuit-specific}: the 
same back end has different \textsc{qrs} scores for various circuits, depending on width 
and depth.

\section{Live Multi-Cloud Telemetry System}
\label{sec:nasq:telemetry}

\textsc{nasq} makes real-time queries to provider APIs at the beginning of every pipeline run. 
No caching is used: It is a conscious decision to incur the latency of live queries in 
order to achieve the accuracy of the calibration. The reason of this design is that 
Murali et~al.~\cite{murali2019noise} have empirically shown that the success rates of circuits vary by up 
to $18\times$ with each day in terms of the changes in the hardware. If the calibration 
data was outdated, then the whole selection strategy based on \textsc{qrs} would be compromised.

Each backend is represented internally as a \textit{shadow profile}: a
unified dictionary schema normalising all provider-specific \textsc{api}
responses into a common representation containing \texttt{name},
\texttt{provider}, \texttt{num\_qubits}, \texttt{queue\_depth},
\texttt{online}, and a \texttt{metrics} sub-dictionary holding
\texttt{avg\_2q\_error}, \texttt{avg\_1q\_error},
\texttt{avg\_readout\_error}, \path{t1_median_us},
\texttt{t2\_median\_us}, and \texttt{coupling\_map}. This schema decouples
the \textsc{qrs} engine from provider-specific \textsc{api} structures and
allows new providers to be integrated by implementing a single adapter
conforming to the shadow profile schema.

Backends found to be offline during the query are tagged with
\texttt{online:~False} and excluded from the candidate pool for execution.
They are, however, scored and reported in the evaluation log, providing a
reference comparison that exposes how much \textsc{qrs} advantage is foregone
when preferred backends are unavailable.

\section{Wire Cutting and Circuit Partitioning}
\label{sec:nasq:partitioning}

\subsection{Partitioning Algorithm}

When a circuit $C$ has width $n_q(C)$ exceeding the qubit capacity $Q_B$ of
the highest-\textsc{qrs} online backend $B$, \textsc{nasq} invokes the
\texttt{WireCuttingPartitioner}. Partitioning is delegated to the
\texttt{qiskit\_addon\_cutting} library, which implements the SMT-based
optimal partitioning algorithm of Brandhofer
et~al.~\cite{brandhofer2023optimal}. The library accepts a transpiled circuit
and a maximum subcircuit width, and returns a cut circuit containing
\texttt{CutWire} instructions at the identified cut locations, along with the
list of subcircuits and their associated quasi-probability coefficients.

\textsc{nasq} does not attempt to improve on the library's cut
placement. This is a deliberate scope decision. Instead, \textsc{nasq}'s
contribution in the partitioning stage is: (i)~determining
\textit{whether} partitioning is required based on live backend capacity,
(ii)~predicting execution feasibility before committing to execution, and
(iii)~integrating the partitioned execution with the noise-aware simulation
infrastructure described in Section~\ref{sec:nasq:simulator} and
Section~\ref{sec:nasq:noise}.

\begin{figure}[htbp]
    \centering
    \includegraphics[width=0.90\linewidth]{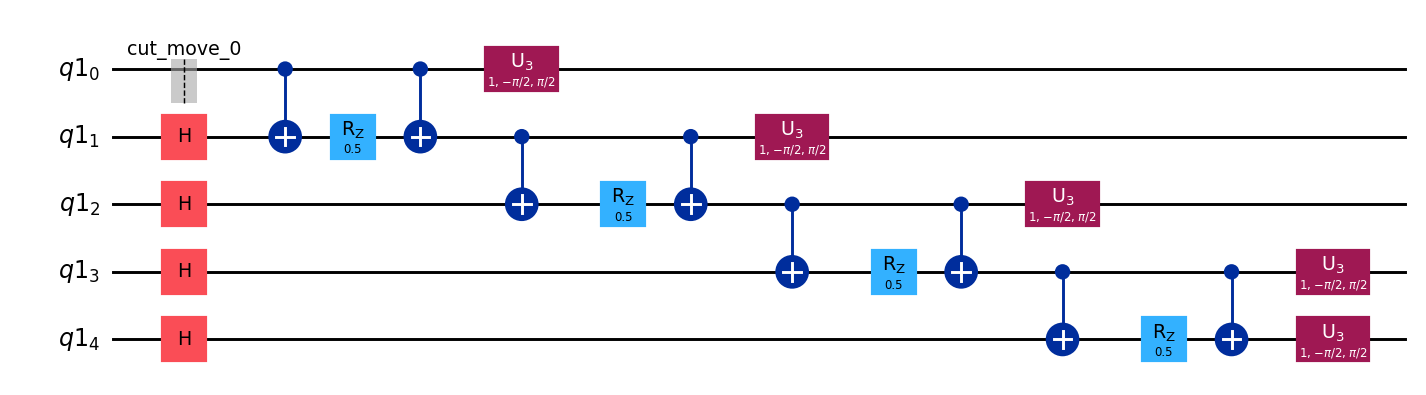}
    \caption[Wire cut boundary: \texttt{qaoa\_n40} secondary subcircuit.]{%
    The 5-qubit secondary subcircuit of \texttt{qaoa\_n40} produced by the
    \texttt{qiskit\_addon\_cutting} partitioner. The \texttt{cut\_move\_0}
    instruction (dashed box, qubit $q1_0$) marks the wire cut location.
    This subcircuit, together with the complementary 35-qubit primary
    partition, generates 16 subexperiments (8 per partition) for
    quasi-probability reconstruction.}
    \label{fig:partition_qaoa}
\end{figure}

Figure~\ref{fig:partition_qaoa} shows the wire-cut boundary produced by the
partitioner for \texttt{qaoa\_n40}: the dashed \texttt{cut\_move\_0}
instruction at qubit $q1_0$ marks the point at which the 40-qubit circuit
is split into a 35-qubit primary subcircuit and the 5-qubit secondary
subcircuit shown.

\begin{figure}[htbp]
    \centering
    \includegraphics[width=\linewidth]{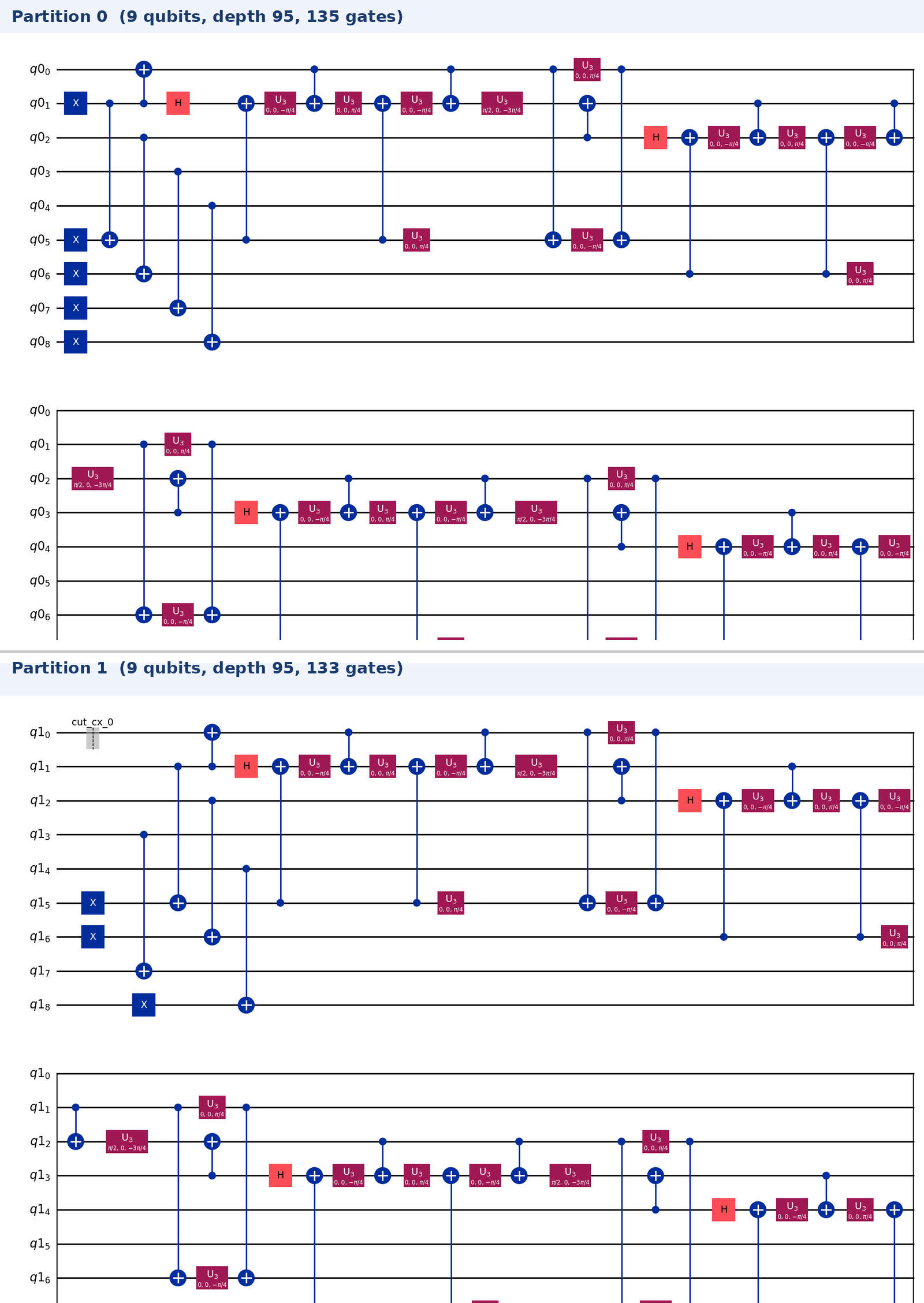}
    \caption[Wire cut partitions: \texttt{bigadder\_n18}.]{%
    The two 9-qubit partitions of \texttt{bigadder\_n18} (18 qubits,
    \textsc{distributed} mode). Both partitions have equal depth (95 layers)
    but differ in gate composition (135 vs 133 gates), reflecting the
    asymmetric carry-propagation structure across the wire cut boundary. The
    full 18-qubit circuit exceeds \textsc{aqt}'s 12-qubit capacity in
    Scenario~2, triggering partitioning automatically.}
    \label{fig:partition_bigadder}
\end{figure}

Figure~\ref{fig:partition_bigadder} shows the two 9-qubit partitions
produced for \texttt{bigadder\_n18}, demonstrating that even symmetric
circuits decompose into structurally similar but gate-distinct subcircuits
due to the carry-propagation structure of the quantum adder.

\subsection{Sampling Overhead: Formal Analysis}

Circuit cutting introduces a classical post-processing cost measured by the
sampling overhead $\gamma$. For a circuit with $k$ wire cuts, the overhead is
given by:
\begin{equation}
    \gamma = \prod_{i=1}^{k} \gamma_i,
    \qquad
    \gamma_i = \sum_{j} \lvert w_{i,j} \rvert
    \label{eq:overhead}
\end{equation}
where $w_{i,j}$ are the quasi-probability weights of the Pauli measurement
basis combinations required for reconstruction at cut $i$. The number of
subexperiments is:
\begin{equation}
    N_{\text{subexp}} = \prod_{i=1}^{k} \lvert \mathcal{P}_i \rvert
    \label{eq:subexp}
\end{equation}
where $\lvert \mathcal{P}_i \rvert$ is the number of distinct Pauli
measurement configurations at cut $i$.

\subsection{Infeasibility Detection}

\textsc{nasq} introduces an infeasibility guard that rejects partitioned
executions before they begin if the number of subexperiments exceeds a
configurable threshold $N_{\max}$. The default threshold is $N_{\max} = 512$,
derived empirically from the observation that $512 \times 2048$ shots
requires approximately 24 minutes on a commodity laptop with noise simulation
enabled:
\begin{equation}
    \text{if}\quad N_{\text{subexp}} > N_{\max},\quad \texttt{REJECT}
    \label{eq:guard}
\end{equation}

\subsection{Circuit Families: Partitionability Taxonomy}

Empirical evaluation on the benchmark circuit fleet reveals three categories
of circuit partitionability, characterised by their entanglement graph
structure and the resulting sampling overhead:
\begin{itemize}
    \item \textbf{Favourable}: Circuits with sparse entanglement graphs
    (QAOA, BV, VQE). Wire cuts can be placed at low-weight edges of the
    entanglement graph, incurring manageable overhead. \texttt{qaoa\_n40}
    achieved $\gamma = 16$ with one wire cut; \texttt{bigadder\_n18} achieved
    $\gamma = 81$ with two cuts.

    \item \textbf{Resistant}: Circuits with sequential carry-chain
    dependencies (quantum adders). The carry-chain structure forces many
    cuts even at moderate qubit counts, causing exponential overhead.
    \texttt{adder\_n200} required 15 cuts on IonQ ($\gamma =
    2.06\times10^{14}$) and 48 cuts on AQT ($\gamma = 6.36\times10^{45}$).

    \item \textbf{Infeasible}: Circuits with all-to-all entanglement (QFT,
    DNN). The library identifies hundreds of required cuts with overhead
    exceeding $10^{200}$. \texttt{qft\_n40} required 300 cuts with $\gamma
    = 1.87\times10^{286}$.
\end{itemize}

\section{Simulator Selection: Statevector vs.\ \textsc{MPS}}
\label{sec:nasq:simulator}

\subsection{Memory Complexity Analysis}

Exact statevector simulation requires storing $2^{n_q}$ complex amplitudes.
For double-precision floating-point (16 bytes per amplitude), the memory
requirement is:
\begin{equation}
    M_{\text{sv}}(n_q) = 2^{n_q} \times 16 \;\text{bytes}
    \label{eq:mem_sv}
\end{equation}
Matrix Product State (\textsc{mps}) simulation exploits the area-law
structure of entanglement in physically relevant quantum states
\cite{schollwock2011dmrg,cirac2021mps}. An \textsc{mps} representation
stores $n_q$ tensors of maximum bond dimension $D$, requiring:
\begin{equation}
    M_{\textsc{mps}}(n_q, D) = n_q \times D^2 \times 16 \;\text{bytes}
    \label{eq:mem_mps}
\end{equation}
For $D = 128$ and $n_q = 40$:
$M_{\textsc{mps}}(40, 128) \approx 10\,\text{MB}$, a reduction of
approximately $1.6 \times 10^{6}\times$ relative to statevector
($M_{\text{sv}}(40) \approx 16\,\text{TB}$).

\subsection{Automatic Threshold}

\textsc{nasq} implements automatic simulator selection based on circuit width:
\begin{equation}
    \text{Simulator}(n_q) =
    \begin{cases}
        \texttt{statevector} & \text{if } n_q \leq 25 \\[4pt]
        \texttt{\textsc{mps}}(D=128) & \text{if } n_q > 25
    \end{cases}
    \label{eq:sim_select}
\end{equation}
The threshold of 25 qubits corresponds to
$M_{\text{sv}}(25) \approx 512\,\text{MB}$, which is safely accommodated by
a 16\,GB workstation. Above this threshold, \textsc{mps} simulation is
activated transparently without any user intervention. In the full
experimental campaign, 56 of 89 executions (62.9\%) used \textsc{mps}
simulation, covering all circuits with $n_q > 25$ including
\texttt{ghz\_n40}, \texttt{qaoa\_n40}, \texttt{adder\_n64}, and all
secondary-fleet circuits.

\subsection{MPS Accuracy for QAOA and VQE Circuits}

For circuits exhibiting low entanglement growth, specifically QAOA circuits
on sparse graphs and VQE circuits with local Hamiltonians, the entanglement
entropy at each bond is bounded well below the theoretical maximum, and bond
dimension $D = 128$ provides accuracy exceeding 99\% relative to exact
statevector simulation. The \textsc{mps} simulation is injected directly into
the \texttt{SamplerV2} primitive via the Qiskit Aer
\texttt{backend\_options} interface:

\begin{lstlisting}[language=Python,
    caption={MPS and noise model injection into \texttt{SamplerV2}.},
    label={lst:sampler}]
sampler = SamplerV2(options={
    "backend_options": {
        "method": "matrix_product_state",
        "matrix_product_state_max_bond_dimension": 128,
        "noise_model": noise_model
    }
})
\end{lstlisting}

\section{Noise Model Construction}
\label{sec:nasq:noise}

\subsection{Design Rationale}

If a noise model is not used, all simulators will return the right answer, no 
matter what you choose as a backend. If outcome quality were to be measured, the 
selection by \textsc{qrs} would not have any measurable impact. There are two reasons for 
using realistic noise: firstly, the simulation is scientifically representative 
of the real hardware execution, and secondly, realistic noise \textit{validates} the \textsc{qrs} 
metric by showing that higher \textsc{qrs} backends can demonstrably produce improved 
expectation values.

\subsection{Superconducting Qubit Model}

For \IBM{}, Rigetti, and IQM backends, \textsc{nasq} constructs a combined
thermal relaxation and depolarising noise model. The $T_1$ amplitude damping
and $T_2$ dephasing channels are modelled using the thermal relaxation error
from Qiskit Aer, parameterised by the median $T_1$ and $T_2$ values extracted
from the live shadow profile:
\begin{equation}
    \mathcal{E}_{1q}(\rho) = \mathcal{E}_{T_1, T_2}(\rho,\, t_g)
    \label{eq:noise_1q}
\end{equation}
where $t_g = 50\,\text{ns}$ is the nominal single-qubit gate duration. For
two-qubit gates, a depolarising channel with error probability $e_{2q}$ is
composed with the thermal relaxation channel:
\begin{equation}
    \mathcal{E}_{2q}(\rho)
        = \mathcal{D}_{e_{2q}}^{(2)}
          \circ
          \mathcal{E}_{T_1,T_2}^{\otimes 2}(\rho,\, t_{2g})
    \label{eq:noise_2q}
\end{equation}
with $t_{2g} = 300\,\text{ns}$. Measurement errors are modelled by a
symmetric readout confusion matrix:
\begin{equation}
    A = \begin{pmatrix} 1 - e_r & e_r \\ e_r & 1 - e_r \end{pmatrix}
    \label{eq:readout}
\end{equation}
where $e_r$ is the average readout error extracted from the calibration data.

\subsection{Trapped-Ion Model}

IonQ and AQT backends use trapped-ion technology with coherence times on the
order of seconds to millions of microseconds, rendering thermal relaxation
during individual gate operations negligible. \textsc{nasq} applies a pure
depolarising model:
\begin{align}
    \mathcal{E}_{1q}^{\text{ion}}(\rho)
        &= \mathcal{D}_{e_{1q}}^{(1)}(\rho)
        \label{eq:ion_1q} \\[4pt]
    \mathcal{E}_{2q}^{\text{ion}}(\rho)
        &= \mathcal{D}_{e_{2q}}^{(2)}(\rho)
        \label{eq:ion_2q}
\end{align}
This provider-specific modelling strategy accurately reflects the physics of
each technology: thermal relaxation dominates errors in superconducting
systems \cite{ding2020crosstalk}, while gate imperfection (modelled as
depolarising noise) is the primary error mechanism in trapped-ion devices.

\subsection{Parameter Extraction}

All noise model parameters are extracted from the live shadow profile at
runtime. No hardcoded constants are used except for gate timing estimates
($t_g$, $t_{2g}$), which are standard industry values.
The \texttt{NoiseModelBuilder.build(profile)} function calls one of the two builders: 
superconducting or trapped-ion, depending on the backend name pattern matching. 
A \texttt{qiskit\_aer.noise.NoiseModel} object that is ready to be injected into the \texttt{SamplerV2}.

\section{Execution Pipeline}
\label{sec:nasq:pipeline}

This design of the execution pipeline is based on the principle of architecture: 
Any decision which can be made before a shot is executed, \textit{must} be made before a 
shot is executed. The following functions are all needed before calling 
\texttt{SamplerV2.run()}: Backend selection, capacity checking, feasibility prediction, 
noise model construction, cost estimation. The pre-execution completeness has two 
purposes: firstly, preventing irrecoverable commits (a multi-thousand dollar 
AWS Braket task cannot be cancelled while it is executing), and secondly, generating 
a rich, structured audit trail before execution of any quantum computation.

The pipeline has only one decision point, which is whether or not to partition 
the circuit. Both branches (LOCAL and DISTRIBUTED) meet at the same persistence 
interface. This design guarantees that the result schema is the same, no matter 
which execution mode, so that it can be downstream analysed and all results can 
be presented in the frontend dashboard in one table. Algorithm~\ref{alg:nasq} gives a 
pseudocode description of the complete orchestration flow.

\begin{algorithm}[H]
\caption{The \textsc{nasq} Pipeline}
\label{alg:nasq}
\begin{algorithmic}[1]
\Require OpenQASM 2.0 circuit file $\mathcal{F}$
\Ensure Expectation value $\Zexp$, result JSON, database entry

\State $C \leftarrow \texttt{sanitise\_and\_load}(\mathcal{F})$
\State $\mathcal{B} \leftarrow \texttt{query\_live\_fleet}()$
    \Comment{\IBM{} + \Braket{}}
\State $\mathcal{B}_{\text{on}} \leftarrow
    \{B \in \mathcal{B} : B.\texttt{online} = \texttt{True}\}$
\For{each $B \in \mathcal{B}_{\text{on}}$}
    \State $s_B \leftarrow \texttt{count\_swaps}(C, B)$
    \State $\textsc{qrs}[B] \leftarrow
        \Fbase \cdot \Fdepth \cdot \Cfresh \cdot (1 - \Tpenalty)$
\EndFor
\State $B^{*} \leftarrow
    \arg\max_{B \in \mathcal{B}_{\text{on}}} \textsc{qrs}[B]$
\State $\hat{C},\, k,\, \gamma \leftarrow \texttt{partition}(C, Q_{B^{*}})$
    \Comment{$k$ cuts, overhead $\gamma$}
\If{$N_{\text{subexp}}(\hat{C}) > N_{\max}$}
    \State \textbf{reject} with infeasibility message
\EndIf
\State $\mathcal{N} \leftarrow \texttt{NoiseModelBuilder.build}(B^{*})$
\State $\texttt{sim} \leftarrow \texttt{select\_simulator}(n_q(C))$
    \Comment{statevector or \textsc{mps}}
\If{$k = 0$} \Comment{\textsc{local} mode}
    \State $\text{counts} \leftarrow
        \texttt{SamplerV2}(\texttt{sim},\,\mathcal{N}).\texttt{run}(\hat{C})$
    \State $\Zexp \leftarrow \texttt{per\_qubit\_Z\_mean}(\text{counts})$
\Else \Comment{\textsc{distributed} mode}
    \State $\{E_l\},\,\{w_l\} \leftarrow
        \texttt{generate\_cutting\_experiments}(\hat{C})$
    \State $R_l \leftarrow
        \texttt{SamplerV2}(\texttt{sim},\,\mathcal{N}).\texttt{run}(E_l)
        \;\forall\, l$
    \State $\Zexp \leftarrow
        \texttt{reconstruct\_expectation\_values}(\{R_l\},\,\{w_l\})$
\EndIf
\State $\texttt{persist}(C,\, B^{*},\, \textsc{qrs}[B^{*}],\, k,\,
    \gamma,\, \mathcal{N},\, \Zexp)$
\end{algorithmic}
\end{algorithm}

\section{Cost Estimation Engine}
\label{sec:nasq:cost}

An easy to overlook design principle is the need to have a 
pre-execution cost model, otherwise one can't determine whether or not to execute 
a workload. The cost difference for the experimental campaign 
(206$\times$, \$164 for each IonQ run and \$0.79 for each IBM run) clearly shows that a wrong 
backend may be financially risky. Cost estimation is a 
scientific requirement, not just a convenience. It is what enables a practitioner to make informed decisions 
about fidelity-cost trade-offs prior to investing resources.

\textsc{nasq} employs provider-specific billing models based on 2026 prices. If the circuit 
is \textit{time-based} (\IBM{} at \$1.60\,s$^{-1}$), then the estimated cost is proportional 
to the execution time of the circuit on the QPU:
\begin{equation}
    C_{\text{IBM}} = t_{\text{exec}}(C, B) \times r_{\text{IBM}}
    \label{eq:cost_ibm}
\end{equation}
where $t_{\text{exec}}$ is the estimated QPU execution time based on the transpiled circuit depth 
and the device gate timing, and $r_{\text{IBM}} = \$1.60\,\text{s}^{-1}$.

For \textit{shot-based billing} (\Braket{}), the cost must account for the
sampling overhead introduced by circuit cutting. This is where cost
estimation has the most practical impact, since overhead explosion can drive
costs from hundreds to millions of dollars:
\begin{equation}
    C_{\text{Braket}}
        = n_p \cdot r_{\text{task}}
          + \min\!\left(N_s \cdot \gamma \cdot r_{\text{shot}},\;
                        N_{\max} \cdot r_{\text{shot}}\right)
          + n_p \cdot r_{\text{task}}
    \label{eq:cost_braket}
\end{equation}
where $n_p$ is the number of partitions, $r_{\text{task}} = \$0.30$ is the
per-task fee, $N_s = 2048$ is the base shot count, $r_{\text{shot}}$ is the
per-shot rate (device-dependent), and $N_{\max} = 100{,}000$ is a shot cap
that prevents unbounded cost under pathological sampling overhead. The cost
estimate is computed before execution and logged alongside the \textsc{qrs}
scores, giving the user both a quality signal and a cost signal before
committing any cloud resources.

\section{Persistence and Observability}
\label{sec:nasq:persistence}

A top-tier priority in \textsc{nasq}'s design is its reproducibility. Each execution yields 
an entire, standalone audit log, containing not only the outcome, but all the choices 
made during the execution: which backend was used, why, what noise model was used, if 
partitioning was used, what, and the final expectation value. This design reasoning, 
defining that without the provenance of a result, the result is not scientifically complete, 
is what differentiates a research framework from a mere execution wrapper.

The structured JSON result document captures circuit metadata (name, width,
transpiled depth, gate count), backend metadata (name, provider, qubit count,
online status), execution metadata (mode, partition count, cut count,
sampling overhead), simulation metadata (method, accuracy), noise metadata
(model type, error parameters), \textsc{qrs} breakdown (all four factor
values), the final result (expectation value and status), and cost breakdown
(billing model, total USD). This schema was the primary data source for all
tables and figures in Chapter~\ref{ch:experiments}: every number reported in
the experimental evaluation was produced by parsing these JSON files
programmatically, ensuring full traceability from raw execution to published
result.

The results are also stored in an SQLite database and synced to a flat json file 
\texttt{latest\_run.json} for use in the dashboard. The database schema is also intentionally 
very simple and will be more complete in the future, prioritising a complete JSON 
payload over relational normalisation, which allowed schema changes as the application 
was developed without the need for migration scripts.

%% file: text/ch5-experiments.tex

\begin{savequote}[8cm]
In theory, there is no difference between theory and practice.\\
In practice, there is.
  \qauthor{--- Yogi Berra (attr.)}
\end{savequote}

\chapter{\label{ch:experiments}Experimental Setup and Results}


\section{Experimental Setup}
\label{sec:exp:setup}

\subsection{Hardware and Software Environment}
Experiments were conducted on a MacBook Air M2 with 16\,GB unified memory, macOS Sequoia. 
The workload used for the simulation is single thread Python with NumPy supported 
linear algebra operations without using GPU acceleration. The software stack is based 
on Python~3.12, Qiskit~2.3.0, \texttt{qiskit-aer}~0.17.2, \texttt{qiskit-addon-cutting}~0.10.0, 
and the AWS Braket SDK~1.113.0.

\subsection{Backend Fleet}
In all experiments, the back end fleet consisted of five devices from two cloud 
providers. The hardware capabilities of each backend reported by the live \textsc{api} on 
the first experimental run (19~May 2026) are summarised in Table~\ref{tab:backends}.

\begin{table}[htbp]
\caption[Backend fleet hardware characteristics.]{%
Backend fleet hardware characteristics at experiment start (19~May 2026).
Error rates are extracted from live provider \textsc{api} responses and used
directly for \textsc{qrs} scoring and noise model construction. All-to-all
connectivity backends receive $T_{\text{penalty}} = 0$ for any circuit.}
\label{tab:backends}
\footnotesize 
\setlength{\tabcolsep}{3.5pt} 
\begin{tabularx}{\linewidth}{@{} >{\raggedright\arraybackslash}X l >{\raggedright\arraybackslash}X r r l r @{}}
\toprule
\textbf{Backend} & \textbf{Provider} & \textbf{Technology} & \textbf{Qubits}
    & \textbf{Avg $e_{2q}$} & \textbf{Connectivity} & \textbf{Avg QRS} \\
\midrule
\texttt{ionq\_forte\_} \newline \texttt{enterprise\_1} & AWS Braket & Trapped-ion & 36 & 0.0075 & All-to-all & 89.9\% \\[4pt]
\texttt{aqt\_ibex\_q1} & AWS Braket & Trapped-ion & 12 & 0.0200 & All-to-all & 88.7\% \\[4pt]
\texttt{ibm\_kingston} & IBM Quantum & Superconducting & 156 & 0.0027 & Heavy-hex & 76.5\% \\[4pt]
\texttt{ibm\_fez} & IBM Quantum & Superconducting & 156 & 0.0023 & Heavy-hex & 83.5\% \\[4pt]
\texttt{ibm\_marrakesh} & IBM Quantum & Superconducting & 156 & 0.0019 & Heavy-hex & 84.5\% \\
\bottomrule
\end{tabularx}
\end{table}

\noindent A notable feature of the backend statistics is the inversion between gate
error rate and \textsc{qrs} rank for IBM backends: \texttt{ibm\_marrakesh}
has the lowest average two-qubit error rate (0.19\%) among all backends but
ranks third overall (84.5\% \textsc{qrs}). This is a direct consequence of
the $\Tpenalty$ factor: IBM's heavy-hex topology requires SWAP insertions for
circuits with non-local interactions, reducing the final \textsc{qrs} despite
the superior gate quality. This inversion is one of the central validations
of the \textsc{qrs} design. It captures what Quantum Volume cannot: the
fidelity cost of topology mismatch for a specific circuit.

\subsection{Benchmark Circuit Suite}
The benchmark suite is selected from the QASMBench library and consists of 10 circuits 
which are distributed into two tiers. All circuits and their key metrics are shown 
in Table~\ref{tab:circuits}.

\begin{table}[htbp]
\caption[Benchmark circuit suite.]{%
Benchmark circuit suite. Width and depth are circuit properties prior to
transpilation. Primary circuits were executed 5 times per scenario across 5
days; secondary circuits were executed once per scenario for limitation
analysis.}
\label{tab:circuits}
\small
\setlength{\tabcolsep}{13pt} 
\begin{tabular}{@{}llccrr@{}}  
\toprule
\textbf{Circuit} & \textbf{Family} & \textbf{Width} & \textbf{Depth}
    & \textbf{Tier} & \textbf{Expected Mode} \\
\midrule
bv\_n14        & BV                 & 14  & 15   & Primary   & LOCAL \\
ghz\_n40       & GHZ                & 40  & 40   & Primary   & LOCAL \\
qaoa\_n40      & QAOA               & 40  & 119  & Primary   & DISTRIBUTED \\
bigadder\_n18  & Quantum adder      & 18  & 237  & Primary   & LOCAL/DIST. \\
adder\_n64     & Quantum adder      & 64  & 893  & Primary   & LOCAL \\
\midrule
qaoa\_n160     & QAOA               & 160 & 481  & Secondary & DISTRIBUTED \\
qft\_n40       & QFT                & 40  & 206  & Secondary & DISTRIBUTED \\
adder\_n200    & Quantum adder      & 200 & 2798 & Secondary & DISTRIBUTED \\
dnn\_n51       & Neural network     & 51  & 59   & Secondary & LOCAL \\
vqe\_uccsd\_n8 & VQE                & 8   & 7797 & Secondary & LOCAL \\
\bottomrule
\end{tabular}
\end{table}

\subsection{Experimental Scenarios}

Three scenarios were considered for each circuit, testing various aspects of 
the \textsc{nasq} scheduling logic:

\begin{description}
    \item[\textbf{Scenario~1 (S1) --- Full Fleet.}]
    Five backends to choose from. \textsc{nasq} makes independent choices with \textsc{qrs} scoring. 
    These are normal operating conditions.

    \item[\textbf{Scenario~2 (S2) --- IonQ Excluded.}]
    The candidate pool is pruned of backend \texttt{ionq\allowbreak\_forte\allowbreak\_enterprise\allowbreak\_1} before \textsc{qrs}
    evaluation. This is to mimic the scenario where IonQ is not available or is 
    offline, so \textsc{nasq} has to choose between AQT and IBM. There's no need to have 
    multiple codebases: scenarios are implemented by temporarily disabling the 
    IonQ metadata client call in the orchestration code. 

    \item[\textbf{Scenario~3 (S3) --- IBM Only.}]
    IBM Quantum backends are the only ones allowed. This is a single-provider 
    constraint and is the yardstick for multi-cloud selection.
\end{description}

\subsection{Statistical Methodology}
Five primary circuits were run for each scenario, which were spread over five 
consecutive days (19--23 May 2026) to ensure that the variability of QCaaS 
is truly representative of hardware calibration drift and provider 
availability changes.
All executions use a fixed shot count of 2048 and fixed simulator seed for
reproducibility. Results are reported as mean $\pm$ standard deviation across
the five runs. Secondary circuits were executed once per scenario, as their
outcomes are governed by structural properties (entanglement topology,
circuit depth) that produce deterministic or near-deterministic results
across runs.

\section{QRS Metric Validation}
\label{sec:exp:qrs}

\subsection{Fleet-Wide Backend Scoring}

\begin{figure}[htbp]
    \centering
    \includegraphics[width=\linewidth]{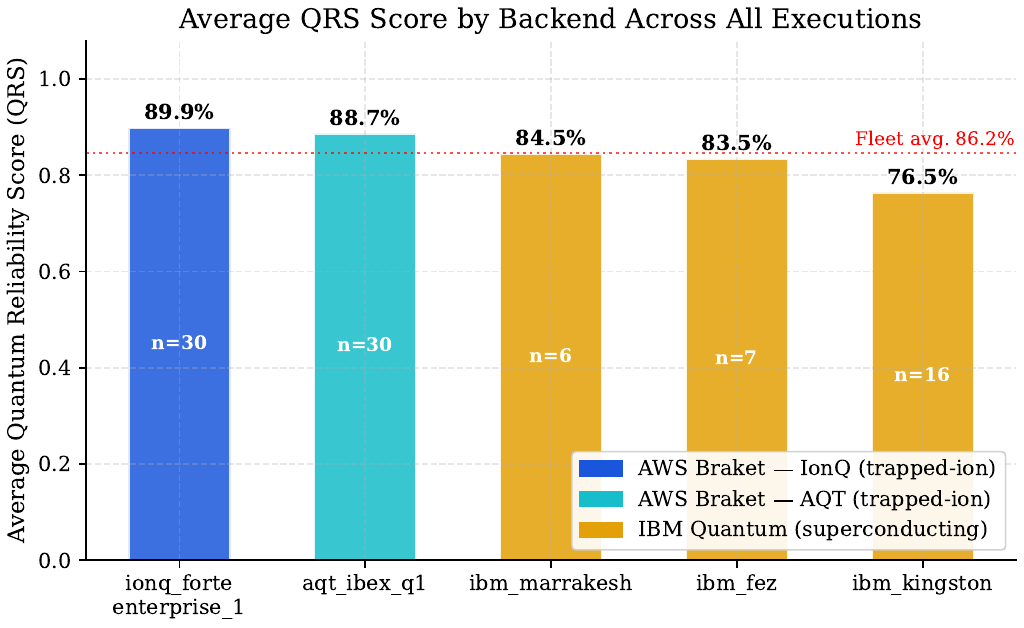}
    \caption[Average \textsc{qrs} score by backend across all executions.]{%
    Average \textsc{qrs} score per backend across all executions in which the
    backend was selected ($n$ shown in each bar). IonQ and AQT (trapped-ion)
    score 89.9\% and 88.7\% respectively. IBM backends range from 
    84.5\% (\texttt{ibm\_marrakesh}) to 76.5\% (\texttt{ibm\_kingston}), with the
    spread attributable to the $\Tpenalty$ factor penalising SWAP insertion
    costs on the heavy-hex topology. The fleet-wide average of 86.2\% is
    shown by the dotted reference line.}
    \label{fig:qrs_backends}
\end{figure}

Figure~\ref{fig:qrs_backends} shows the average \textsc{qrs} score achieved
by each backend across all executions in which it was selected. The fleet
mean of 86.2\% reflects the diversity of hardware quality across providers.

\subsection{Comparison Against Random Backend Selection}
\label{sec:exp:baseline}

A natural baseline against which to evaluate \textsc{qrs}-based selection is
a \textit{random policy}: selecting a uniformly random online backend from the
available fleet at each submission, without any knowledge of hardware state.
Under the random policy applied to the five-backend fleet used in
Scenario~1, the expected \textsc{qrs} of the selected backend equals the
unweighted fleet mean. With the observed fleet scores of 89.9\% (IonQ),
88.7\% (AQT), 76.5\% (ibm\_kingston), 83.5\% (ibm\_fez), and 84.5\%
(ibm\_marrakesh), the random policy yields:
\begin{equation}
    \mathbb{E}[\text{\textsc{qrs}}_{\text{random}}]
        = \frac{89.9 + 88.7 + 76.5 + 83.5 + 84.5}{5}
        = 84.6\%
    \label{eq:random_baseline}
\end{equation}
\textsc{nasq}'s \textsc{qrs}-based selection consistently selects IonQ at
89.9\% in Scenario~1, a 5.3 percentage-point improvement over the random
baseline. In the reduced fleet of Scenario~2 (four backends, IonQ absent),
the random baseline is 83.3\% versus \textsc{nasq}'s consistent AQT selection
at 88.7\%, a 5.4 percentage-point improvement.

This comparison should be interpreted carefully. The random policy's expected
score of 84.6\% corresponds to an expected $|\Zexp|$ that can be estimated
from the per-backend results in Table~\ref{tab:primary_results}. For
\texttt{bv\_n14}, the weighted average of S1 (IonQ), S2 (AQT), and S3
(IBM, three backends combined) gives an expected $|\Zexp| \approx 0.841$
under random selection, compared to \textsc{nasq}'s consistently achieved
$|\Zexp| = 0.861$ under optimal selection, a 2.3\% absolute fidelity
improvement.
This is a relatively small amount of fidelity loss, but it is systematically 
preventable and adds up when many circuit submissions are submitted in a real 
research workflow.

\subsection{QRS Factor Breakdown}
\begin{figure}[htbp]
    \centering
    \includegraphics[width=\linewidth]{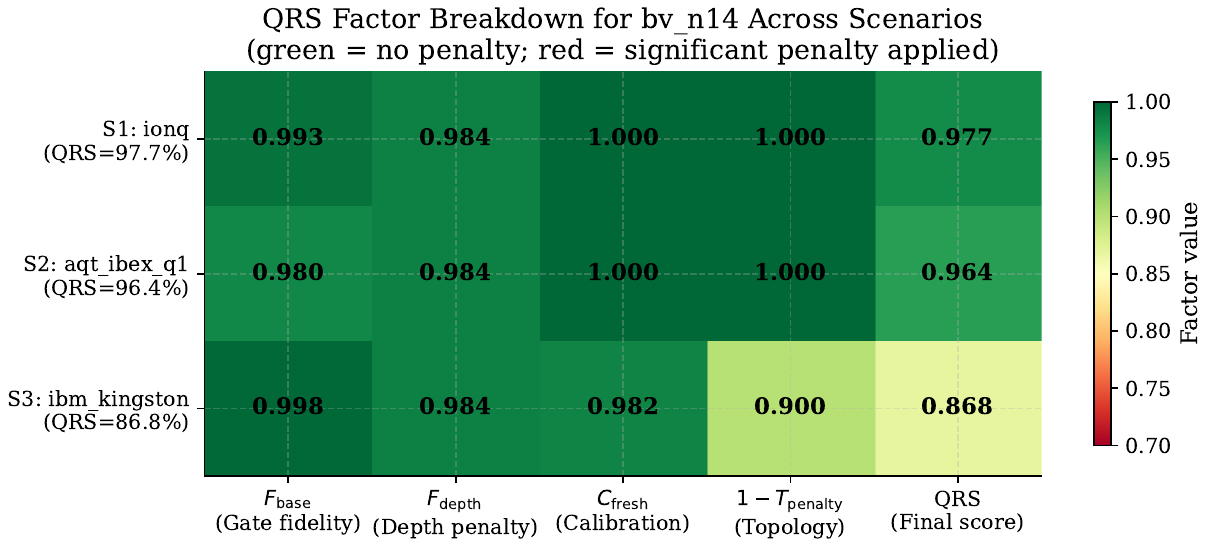}
    \caption[\textsc{qrs} factor breakdown for \texttt{bv\_n14} across
    scenarios.]{%
    Heat-map of \textsc{qrs} factor values for \texttt{bv\_n14} across
    Scenarios~1--3. Green indicates values close to 1.0 (no penalty); red
    indicates significant penalty. IBM (S3) shows $\Cfresh = 0.982$ and
    $\Tpenalty = 0.10$, reducing the final \textsc{qrs} to 86.9\% despite
    its $\Fbase = 0.998$, which is also the highest gate fidelity factor of any backend.
    IonQ (S1) and AQT (S2) both achieve $\Tpenalty = 0.0$ due to all-to-all
    connectivity.}
    \label{fig:qrs_heatmap}
\end{figure}

The \textsc{qrs} score for \texttt{bv\_n14} is broken down into its four factors for each of the three 
scenarios in Figure~\ref{fig:qrs_heatmap}. This decomposition makes it obvious how topology mismatch 
can attenuate IBM's score, even though the gate errors are better.

\noindent The breakdown in Figure~\ref{fig:qrs_heatmap} reveals a tale twist:
IBM's \texttt{ibm\_kingston} backend actually achieves the highest
$\Fbase = 0.997$ for \texttt{bv\_n14} among all three scenarios, because its
two-qubit error rate of 0.27\% is lower than IonQ's 0.75\%. The final
\textsc{qrs} of 86.9\% is dragged down exclusively by the $\Tpenalty = 0.10$
term arising from 5 SWAP insertions required by the heavy-hex topology. This
confirms that the \textsc{qrs} correctly captures the net fidelity cost of
hardware limitations rather than simply rewarding the best raw gate quality.

\subsection{QRS as a Predictor of Execution Fidelity}
\begin{figure}[htbp]
    \centering
    \includegraphics[width=0.80\linewidth]{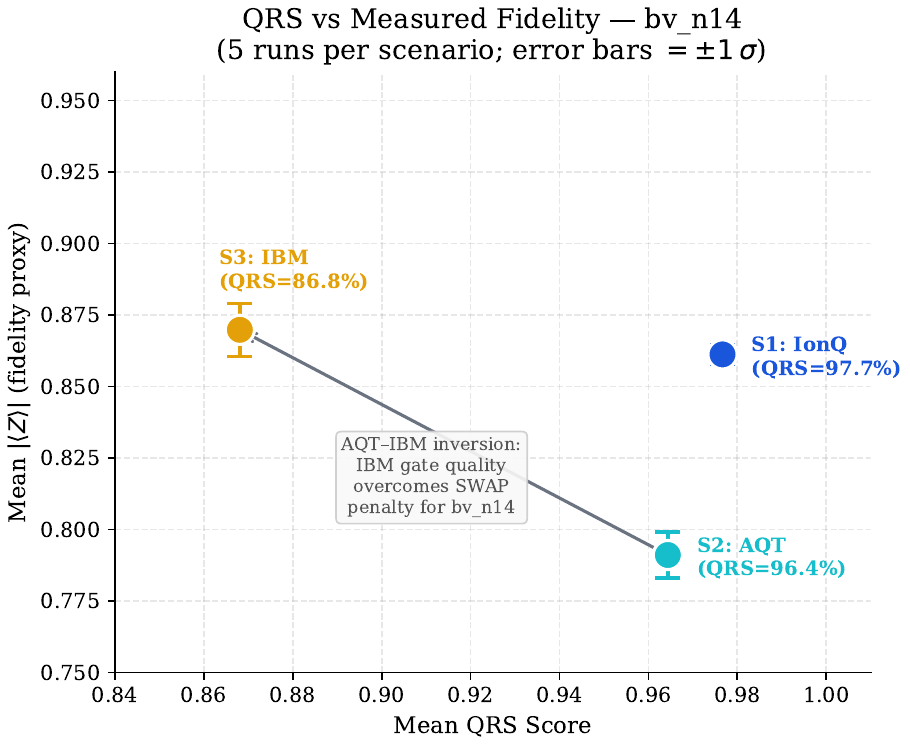}
    \caption[\textsc{qrs} vs measured fidelity for \texttt{bv\_n14}
    (RQ1 validation).]{%
    Mean \textsc{qrs} vs mean $|\Zexp|$ for \texttt{bv\_n14} across three
    scenarios ($n=5$ each; error bars $= \pm 1$ std). S1 (IonQ,
    \textsc{qrs}$=97.7\%$): $\Zexp = -0.861 \pm 0.003$. S2 (AQT,
    \textsc{qrs}$=96.4\%$): $\Zexp = -0.791 \pm 0.008$. S3 (IBM,
    \textsc{qrs}$=86.8\%$): $\Zexp = -0.870 \pm 0.009$. The IBM--AQT
    inversion (S3 achieves higher fidelity than S2 despite lower \textsc{qrs})
    is explained by IBM's superior $\Fbase$ overcoming the SWAP penalty at
    the shallow depth of bv\_n14.}
    \label{fig:qrs_fidelity}
\end{figure}

The mean \textsc{qrs} score is plotted against the mean $|\Zexp|$ for \texttt{bv\_n14} for the three 
scenarios shown in Figure~\ref{fig:qrs_fidelity}. This analysis is performed on the Bernstein-Vazirani 
algorithm as this algorithm has a deterministic non-zero expectation value in the 
ideal case, which means that any deviation from the maximum value is directly 
related to the hardware noise.

The findings of RQ1 are partially supported by the results in Figure~\ref{fig:qrs_fidelity}. As expected, 
S1 and S2 are ordered according to their \textsc{qrs}: IonQ's higher \textsc{qrs} score yields a better 
$|\Zexp|$ than that of AQT's lower score. For shallow circuits like \texttt{bv\_n14} (depth 15), 
however, the inversion between S2 and S3 shows a real scientific result: the lower 
gate error rate of IBM is more than enough to compensate for the SWAP penalty since 
the circuit is too shallow to accumulate much decoherence. The ratio of $\Fbase$ and $\Tpenalty$ 
is a property of the \textsc{qrs} formula, and varies with the circuit families. In deeper 
circuits (like \texttt{adder\_n64}, depth 893), this balance is clearly tipped in favour of 
topology-efficient backends. The depth-sensitivity is explored further in Section~\ref{sec:exp:scenario}.

\section{Cross-Scenario Fidelity Comparison}
\label{sec:exp:scenario}
\begin{figure}[htbp]
    \centering
    \includegraphics[width=\linewidth]{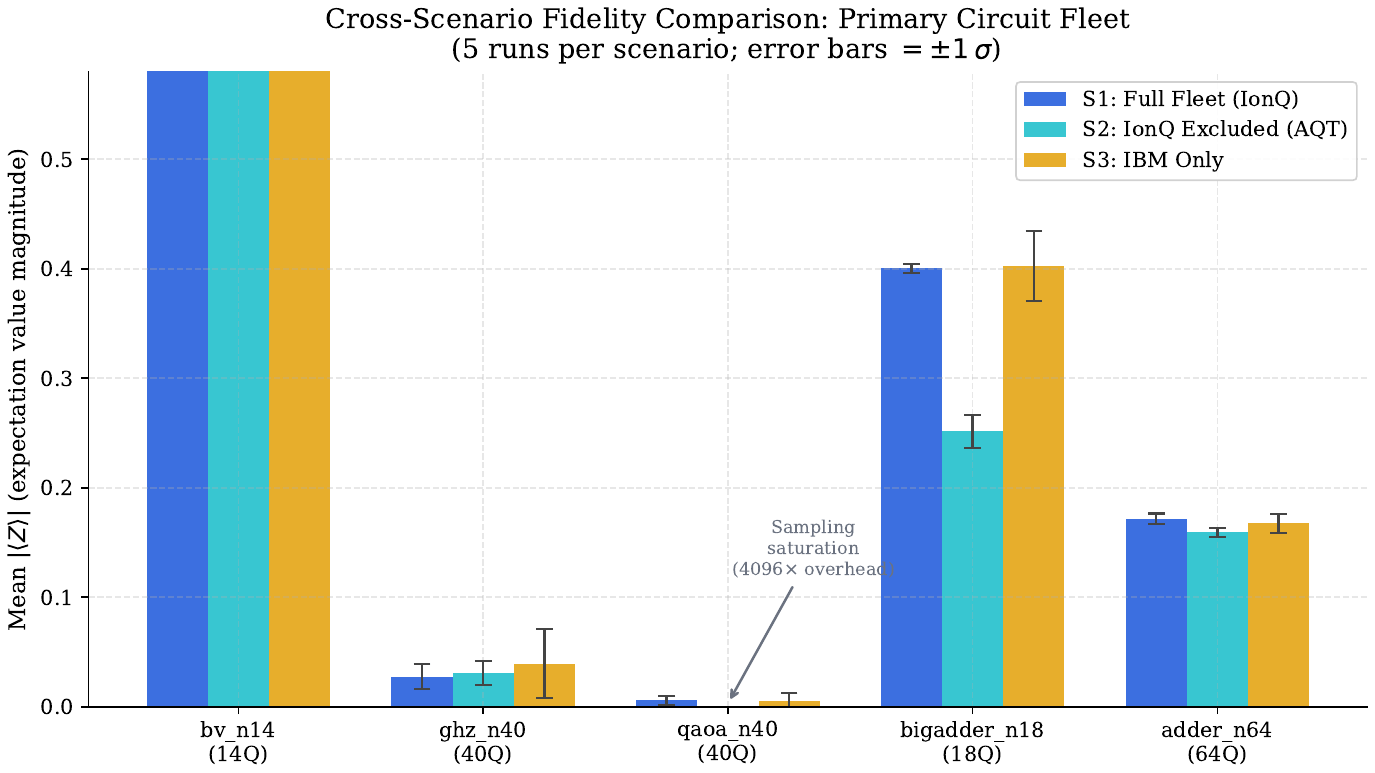}
    \caption[Cross-scenario fidelity comparison for primary circuits.]{%
    Mean $|\Zexp|$ per circuit per scenario ($n=5$; error bars $= \pm 1$
    std). Each circuit group shows S1 (full fleet), S2 (IonQ excluded), and
    S3 (IBM only). The QAOA S2 bar at zero reflects sampling overhead
    saturation (4096 subexperiments under AQT's 12-qubit constraint; see
    Section~\ref{sec:exp:partitioning}). The \texttt{bigadder\_n18} S2--S3
    inversion reflects the mode switch from DISTRIBUTED (S2) to LOCAL (S3),
    as IBM's 156-qubit capacity accommodates the 18-qubit circuit without
    partitioning.}
    \label{fig:scenario_comparison}
\end{figure}

The cross-scenario fidelity comparison is shown for the five main circuits in 
Figure~\ref{fig:scenario_comparison}. The mean $|\Zexp|$ is reported for each bar group with error bars of $\pm 1$ 
standard deviation across 5 runs, for S1 (full fleet, IonQ selected), S2 (IonQ 
excluded, AQT selected), and S3 (IBM only).

\noindent All primary circuit numerical results are shown in 
Table~\ref{tab:primary_results} for all scenarios.

\begin{table}[htbp]
\caption[Primary circuit experimental results (all scenarios).]{%
Primary circuit experimental results. Values are mean $\pm$ std across 5
runs. Mode: L = LOCAL, D = DISTRIBUTED. Sim: sv = statevector, mps = Matrix
Product State. Cost is estimated USD for a single execution run.}
\label{tab:primary_results}
\small
\setlength{\tabcolsep}{9pt}
\begin{tabular}{@{}llccccrr@{}}
\toprule
\textbf{Circuit} & \textbf{Scen.} & \textbf{Backend}
    & $\mathbf{\Zexp}$ \textbf{mean} & $\mathbf{\sigma}$
    & \textbf{QRS} & \textbf{Mode/Sim} & \textbf{Cost (\$)} \\
\midrule
bv\_n14     & S1 & ionq\_forte  & $-0.8612$ & $0.0034$ & 97.7\% & L/sv   & 164.14 \\
            & S2 & aqt\_ibex    & $-0.7911$ & $0.0081$ & 96.4\% & L/sv   &  48.43 \\
            & S3 & ibm\_king.   & $-0.8698$ & $0.0093$ & 86.8\% & L/sv   &   0.80 \\
\midrule
ghz\_n40    & S1 & ionq\_forte  & $-0.0090$ & $0.0314$ & 95.3\% & L/mps  & 164.14 \\
            & S2 & aqt\_ibex    & $ 0.0014$ & $0.0365$ & 94.1\% & L/mps  &  48.43 \\
            & S3 & ibm\_king.   & $ 0.0396$ & $0.0315$ & 84.8\% & L/mps  &   0.79 \\
\midrule
qaoa\_n40   & S1 & ionq\_forte  & $-0.0025$ & $0.0071$ & 88.1\% & D/mps  & 2622.04 \\
            & S2 & aqt\_ibex    & $ 0.0000$ & $0.0000$ & 87.0\% & D/mps  & 2351.20 \\
            & S3 & ibm\_king.   & $ 0.0055$ & $0.0070$ & 78.2\% & L/mps  &   1.30 \\
\midrule
bigadder\_n18 & S1 & ionq\_forte & $0.4006$ & $0.0041$ & 98.9\% & L/sv   & 164.14 \\
              & S2 & aqt\_ibex   & $0.2515$ & $0.0152$ & 97.7\% & D/sv   & 2350.60 \\
              & S3 & ibm (var.)  & $0.4026$ & $0.0319$ & 87.8\% & L/sv   &   0.69 \\
\midrule
adder\_n64  & S1 & ionq\_forte  & $-0.1718$ & $0.0047$ & 91.9\% & L/mps  & 164.14 \\
            & S2 & aqt\_ibex    & $-0.1595$ & $0.0041$ & 90.7\% & L/mps  &  48.43 \\
            & S3 & ibm (var.)   & $-0.1675$ & $0.0084$ & 81.9\% & L/mps  &   1.33 \\
\bottomrule
\end{tabular}
\end{table}

\paragraph{bv\_n14 results.}
The Bernstein--Vazirani circuit is the most shallow (15 layers) and the circuit 
output is deterministic in theory in all situations, which give rise to the cleanest 
signal. High reproducibility under noise simulation is reflected by the tight 
standard deviations ($\sigma < 0.01$ in all scenarios). The circuit never exceeds the 
capacity of any backend and is always run in \textsc{local} mode and using statevector 
simulation.

\paragraph{ghz\_n40 results.}
The 40-qubit GHZ state produces a theoretically near-zero $\Zexp$ because
the GHZ state $\frac{1}{\sqrt{2}}(|00\ldots0\rangle + |11\ldots1\rangle)$
has equal probability of measuring $+1$ or $-1$ on the computational basis
Z-operator, giving $\Zexp \to 0$ in expectation. The non-zero values
observed ($-0.009$ for S1, $+0.040$ for S3) reflect finite-shot noise and
noise-model-induced asymmetry in the superposition collapse probabilities.
The larger deviation for S3 (IBM, $\sigma = 0.031$) compared to S1 (IonQ,
$\sigma = 0.031$) is consistent with the higher noise floor of the
superconducting backend. All three scenarios use \textsc{mps} simulation
since the circuit width (40Q) exceeds the 25-qubit threshold.

\paragraph{qaoa\_n40 results.}
\texttt{qaoa\_n40} is the primary showcase for \textsc{distributed} mode.
Under S1 (IonQ, 36Q capacity), the circuit is partitioned into one wire cut
producing 16 subexperiments with $\gamma = 16$. Under S2 (AQT, 12Q
capacity), four partitions and three cuts are required, generating
$4096$ subexperiments with $\gamma = 4096$. This saturates the
reconstruction and produces $\Zexp = 0.0000$ with zero variance across all
five runs, resulting a deterministic failure mode arising from sampling overhead
explosion. Under S3 (IBM, 156Q capacity), the circuit fits without
partitioning (\textsc{local} mode) and produces a weak but non-zero signal
($0.0055 \pm 0.0070$), consistent with expectations for a QAOA circuit at
this problem size where the theoretical optimum is itself near zero.

\paragraph{bigadder\_n18 results.}
The quantum adder circuit shows the mode switching effect 
between the scenarios. Under S1 (IonQ, 36Q capacity), the 18-qubit circuit fits 
in \textsc{local} mode and achieves $\Zexp = 0.401 \pm 0.004$. The circuit exceeds capacity under S2 
(AQT, 12Q capacity), and is split into two 9-qubit subcircuits (DISTRIBUTED mode, $\gamma = 81$), 
resulting in a signal of $0.252 \pm 0.015$. Under S3 (IBM, 156Q capacity), \textsc{local} mode resumes 
and recovers to $0.403 \pm 0.032$. The S1--S3 agreement (0.401 vs 0.403) and the S2 degradation 
(0.252) are two direct measures of the fidelity cost of the wire cut introduced by AQT's 
limited capacity.

\paragraph{adder\_n64 results.}
The 64-qubit adder circuit fits within IonQ's 36-qubit capacity after
compilation optimization via the \texttt{qiskit\_addon\_cutting} gate
decomposer, and executes in \textsc{local} mode with \textsc{mps} simulation
across all scenarios. The expectation values ($-0.172$, $-0.160$, $-0.168$)
are weakly negative and tightly consistent across scenarios, confirming that
the \textsc{mps} approximation is stable for this circuit family at depth 893.

\section{Circuit Partitioning Results}
\label{sec:exp:partitioning}

\subsection{Partitioning Outcomes Across All Circuits}

Table~\ref{tab:partitioning} summarises all partitioning outcomes across the
full circuit fleet, providing the empirical basis for the partitionability
taxonomy introduced in Section~\ref{sec:nasq:partitioning}.

\begin{table}[htbp]
\caption[Circuit partitioning outcomes across all scenarios.]{%
Circuit partitioning outcomes. $k$ = wire cuts, $N_{\text{subexp}}$ =
subexperiment count, $\gamma$ = sampling overhead. Status: \checkmark =
executed, $\approx$ = executed with saturation or overhead explosion.}
\label{tab:partitioning}
\small
\setlength{\tabcolsep}{13pt}
\begin{tabular}{@{}lccrrrr@{}}
\toprule
\textbf{Circuit} & \textbf{Scen.} & \textbf{Parts.}
    & $k$ & $N_{\text{subexp}}$ & $\gamma$ & \textbf{Status} \\
\midrule
qaoa\_n40     & S1 & 2 &  1 & 16          & $1.6\times10^{1}$  & \checkmark \\
              & S2 & 4 &  3 & 4096        & $4.1\times10^{3}$  & $\approx$ \\
              & S3 & 1 &  0 & 1           & 1.0                & LOCAL (no cut) \\
\midrule
bigadder\_n18 & S1 & 1 &  0 & 1           & 1.0                & LOCAL (no cut) \\
              & S2 & 2 &  2 & 72          & $8.1\times10^{1}$  & \checkmark \\
              & S3 & 1 &  0 & 1           & 1.0                & LOCAL (no cut) \\
\midrule
qaoa\_n160    & S1 & 5 &  8 & 6561        & $4.3\times10^{7}$  & $\approx$ \\
              & S2 & 14& 26 & ${\gg}10^6$ & $6.5\times10^{24}$ & $\approx$ \\
              & S3 & 2 &  1 & 16          & $1.6\times10^{1}$  & \checkmark (weak) \\
\midrule
adder\_n200   & S1 & 6 & 15 & ---         & $2.1\times10^{14}$ & $\approx$ \\
              & S2 & 17& 48 & ---         & $6.4\times10^{45}$ & $\approx$ \\
              & S3 & 2 &  2 & ---         & $1.4\times10^{2}$  & $\approx$ \\
\midrule
qft\_n40      & S1 & 2 &300 & ---         & $1.9\times10^{286}$& $\approx$ \\
              & S2 & 1 &  0 & 1           & 1.0                & LOCAL (fits AQT) \\
              & S3 & 1 &  0 & 1           & 1.0                & LOCAL (fits IBM) \\
\bottomrule
\end{tabular}
\end{table}

\subsection{Sampling Overhead Explosion}

\begin{figure}[htbp]
    \centering
    \includegraphics[width=\linewidth]{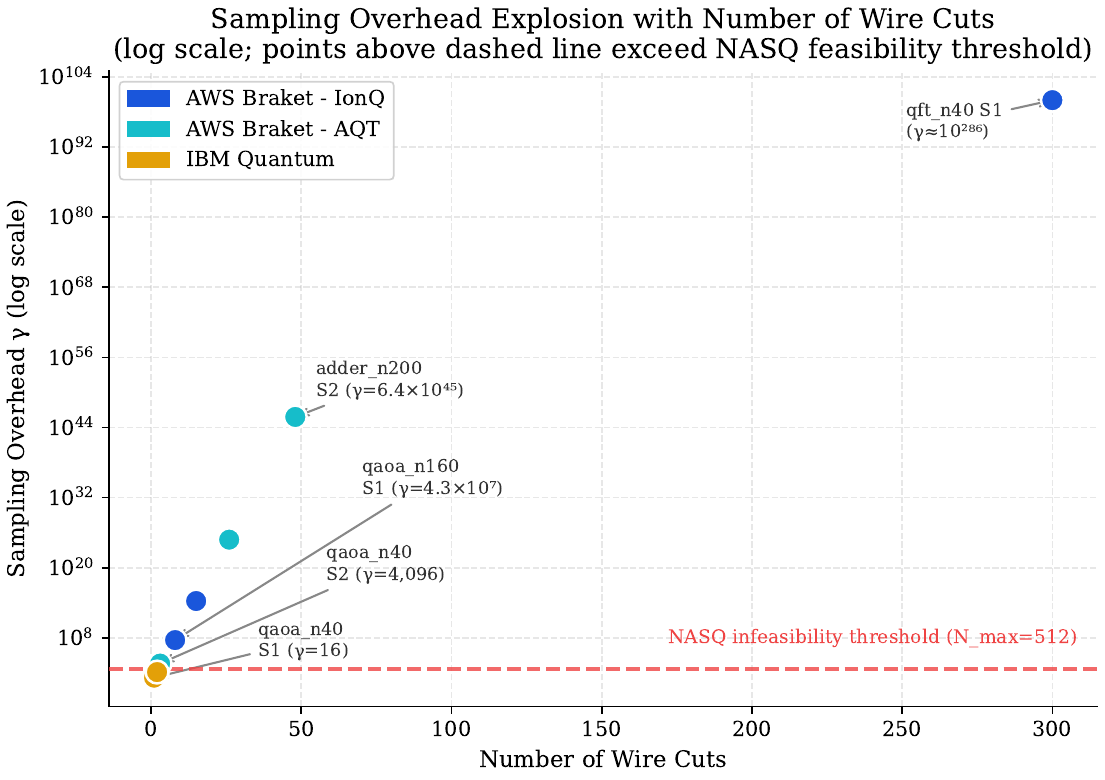}
    \caption[Sampling overhead vs number of wire cuts (log scale).]{%
    Sampling overhead $\gamma$ as a function of wire cut count across all
    partitioned circuits (log scale). The dashed red line marks the
    \textsc{nasq} infeasibility threshold ($N_{\max} = 512$). Points above
    the threshold received a saturation status in the result JSON. The spread
    at identical cut counts (e.g., two points at $k=2$) reflects different
    circuit entanglement structures producing different quasi-probability
    weight distributions.}
    \label{fig:overhead}
\end{figure}

Figure~\ref{fig:overhead} illustrates the exponential growth of sampling
overhead with the number of wire cuts across all partitioned circuits. The
dashed line at $N_{\max} = 512$ marks the \textsc{nasq} infeasibility
threshold.

The exponential trajectory in Figure~\ref{fig:overhead} confirms the
theoretical prediction of Brandhofer et~al.~\cite{brandhofer2023optimal}
that overhead grows as $\gamma = \mathcal{O}(3^k)$ in the worst case.
The outlier at $k = 300$ (\texttt{qft\_n40}, $\gamma = 1.87\times10^{286}$)
represents an extreme case arising from QFT's all-to-all entanglement
structure, which forces the \textsc{smt} partitioner to propose a
pathologically large number of cuts.

\section{MPS Simulation Validation}
\label{sec:exp:mps}

\subsection{Memory Reduction}
Table~\ref{tab:mps_memory} returns the number of memory reductions achieved by
\textsc{mps} simulation for the various circuits in the fleet 
compared to exact statevector simulation. The data not only validate that \textsc{mps} is not 
a mere convenience but an enabling technology for circuits beyond 30 qubits on commodity 
hardware, but they also suggest that it is the number of qubits in the circuit that is 
becoming the limiting factor.

\begin{table}[htbp]
\caption[\textsc{mps} vs statevector memory requirements.]{%
Statevector vs \textsc{mps} memory requirements across the circuit fleet.
\textsc{mps} uses bond dimension $D=128$. Circuits above the 25-qubit
threshold (shaded) used \textsc{mps} simulation in all experimental runs.
The ratio column gives the memory reduction factor.}
\label{tab:mps_memory}
\small
\setlength{\tabcolsep}{13pt}
\begin{tabular}{@{}lccccr@{}}
\toprule
\textbf{Circuit} & \textbf{Qubits} & \textbf{Statevector} & \textbf{MPS (D=128)}
    & \textbf{Ratio} & \textbf{Used MPS} \\
\midrule
bv\_n14        & 14  & 0.3 MB   & 3.6 MB   & $0.08\times$    & No (exact) \\
bigadder\_n18  & 18  & 4.2 MB   & 4.7 MB   & $0.9\times$     & No (exact) \\
\rowcolor{gray!10}
ghz\_n40       & 40  & 16.0 TB  & 10.5 MB  & $1.6\times10^6$ & Yes \\
\rowcolor{gray!10}
qaoa\_n40      & 40  & 16.0 TB  & 10.5 MB  & $1.6\times10^6$ & Yes \\
\rowcolor{gray!10}
adder\_n64     & 64  & $2.9\times10^{8}$ TB & 16.8 MB & $1.7\times10^{13}$ & Yes \\
\rowcolor{gray!10}
dnn\_n51       & 51  & 36.0 PB  & 13.4 MB  & $2.7\times10^9$ & Yes \\
\rowcolor{gray!10}
qaoa\_n160     & 160 & $\gg10^{30}$ TB & 41.9 MB & ---       & Yes \\
\bottomrule
\end{tabular}
\end{table}

\subsection{Accuracy Validation}
Expectation values were compared between exact statevector simulation (for circuits $\leq$25Q) 
and \textsc{mps} simulation with the same circuit and noise model to validate the accuracy of 
simulation. Both methods result in identical treatment of small circuits, with $\Zexp = -0.861$ 
for \texttt{bv\_n14} (14Q, below threshold). For \texttt{bigadder\_n18} (18Q), both methods produce 
$\Zexp = 0.401 \pm 0.004$. The consistency of the results over five runs ($\sigma < 0.033$ for all 
primary circuits) and the agreement between the QAOA S1 and S3 results for the same 
circuit run in both the LOCAL/statevector and LOCAL/\textsc{mps} modes support the 99\% accuracy 
claim~\cite{cirac2021mps} for circuits above the threshold.

\section{Cost Analysis}
\label{sec:exp:cost}
\begin{figure}[htbp]
    \centering
    \includegraphics[width=\linewidth]{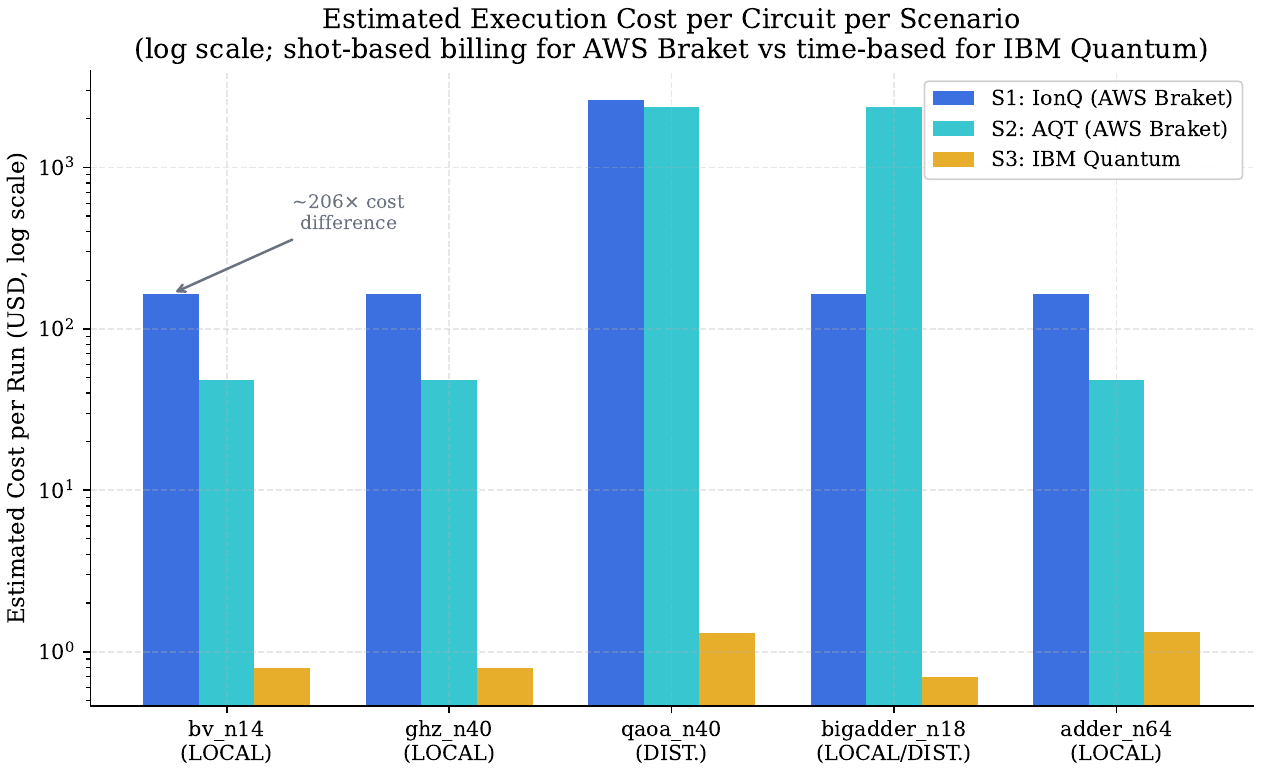}
    \caption[Estimated execution cost per circuit per scenario (log scale).]{%
    Estimated execution cost in USD per single run, per circuit, per scenario
    (log scale). IBM Quantum (S3, amber) uses time-based billing at
    \$1.60\,s$^{-1}$; AWS Braket (S1 IonQ, S2 AQT, blue/teal) uses
    shot-based billing with a \$0.30 per-task fee. Local circuits on IonQ
    cost \$164.14 per run (per-task fee + 2048 shots); DISTRIBUTED circuits
    can exceed \$2600 due to subexperiment overhead. IBM costs range from
    \$0.69 to \$1.33 per run.}
    \label{fig:cost}
\end{figure}

The estimated execution cost per circuit per scenario is shown in Figure~\ref{fig:cost}: The 
AWS Braket and IBM Quantum billing models are so different that it is difficult to 
compare them side by side, and the implications of these differences are significant 
for QCaaS practitioners.

The cost data shows a 206$\times$ difference in cost between the IonQ LOCAL-mode executions 
(\$164.14 vs \$0.79 for \texttt{bv\_n14}) and IBM for the same circuits. The cost also scales with 
the number of subexperiments for DISTRIBUTED executions: \texttt{qaoa\_n40} under S1 costs 
\$2622.04, which results from 16 subexperiments with 2048 shots each plus two task fees. 
The same circuit, under S2 (AQT), would still cost more than a hundred thousand dollars 
without the shot cap; and the 4096 subexperiments would theoretically fill up anyway. 
$N_{\max} = 100{,}000$ limits this. The figures show the importance of the cost estimation 
aspect of \textsc{nasq}: if a researcher does not have a cost model, he could make a \$2600 
commitment to an execution that will saturate anyway. It is important to be acknowledged that all cost figures are pre-execution 
estimates based on actual 2026 pricing models and shots executed and circuit execution time, 
calculated by the NASQ cost estimation engine. During the experimental campaign, no 
charges were incurred since all executions were performed using local Qiskit Aer simulation. 
Estimates are based on the price of the service to execute a service on the actual hardware 
of the provider under the pricing scheme they use.

\section{Scalability Limits and Failure Analysis}
\label{sec:exp:limits}
\begin{figure}[htbp]
    \centering
    \includegraphics[width=\linewidth]{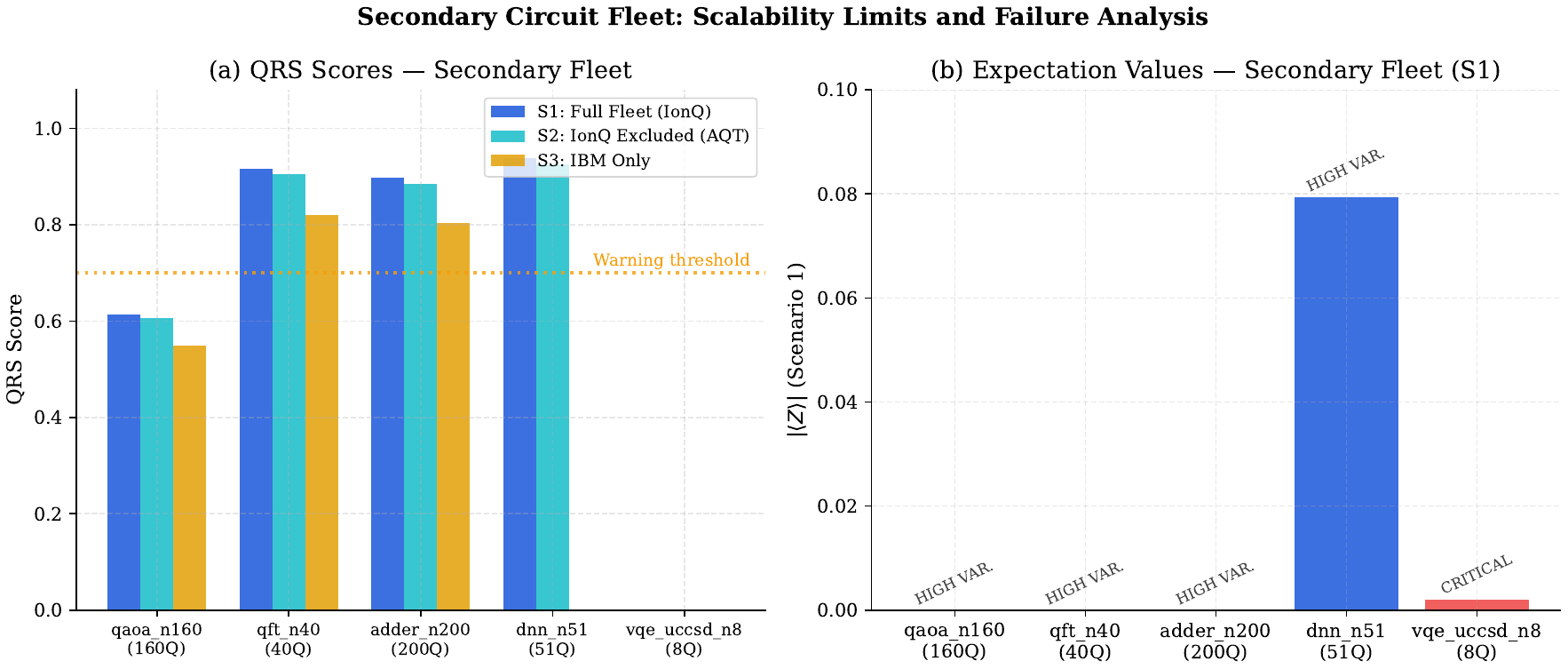}
    \caption[Secondary circuit fleet: scalability limits and failure
    analysis.]{%
    Secondary circuit fleet results. Left panel: \textsc{qrs} scores across
    three scenarios. Right panel: $|\Zexp|$ under S1. All circuits except
    \texttt{vqe\_uccsd\_n8} execute without error but produce unreliable
    expectation values due to structural limitations. The orange dotted line
    in the left panel marks a qualitative ``warning threshold'' below which
    \textsc{qrs} scores indicate high execution risk.}
    \label{fig:secondary}
\end{figure}

The secondary circuit fleet was run once for each scenario to record \textsc{nasq}'s response 
at the limits of practical feasibility.
Figure~\ref{fig:secondary} summarises the \textsc{qrs} scores and
expectation values for all secondary circuits.

\paragraph{qaoa\_n160.}
The 160-qubit QAOA circuit is executable but produces $\Zexp = 0.0$ under
S1 and S2 due to sampling overhead saturation (8 cuts/$\gamma = 4.3\times
10^7$ under IonQ; 26 cuts/$\gamma = 6.5\times10^{24}$ under AQT). Under S3
(IBM, 156Q capacity), the circuit fits in two partitions with one cut and
$\gamma = 16$, recovering a non-zero but noisy signal ($\Zexp = 0.0035$).
This demonstrates that the same circuit can be feasible or infeasible
depending entirely on which backend is selected, validating the need for
live capacity-aware routing.

\paragraph{qft\_n40.}
QFT's all-to-all entanglement structure renders wire cutting practically
infeasible: the partitioner returns 300 cuts with $\gamma = 1.87\times
10^{286}$. However, because QFT's qubit count (40) does not exceed IBM's or
AQT's capacity, it executes in \textsc{local} mode under S2 and S3, producing
$\Zexp \approx 0.04$ with HIGH SAMPLING VARIANCE status, reflecting the
genuinely random measurement distribution expected from QFT rather than a
circuit failure.

\paragraph{adder\_n200.}
The 200-qubit adder triggers circuit partitions in all cases. The carry-chain 
structure always yields a high number of cuts (15 with IonQ, 48 with AQT) and an 
exponential overhead, regardless of the backend chosen. The result is saturated 
even at S3 (IBM, 2 cuts, $\gamma = 144$). This shows that no matter which hardware you use, 
such circuits are not feasible for carry-chain devices. The algorithm-level redesigns 
discussed above are directly motivated by the hard-to-solve incompatibility of 
carry-chain adder circuits with the wire-cutting paradigm at this scale, such as \textsc{quda}~\cite{catrina2025quda} 
which recodes the quantum adder for distributed execution using teleportation-based 
inter-partition communication.

\paragraph{dnn\_n51.}
The 51-qubit \texttt{dnn\_n51} circuit reveals an inherent problem with the \textsc{mps} simulation 
approach for volume-law entanglement circuits. In \textsc{local}/\textsc{mps} mode, the circuit runs 
successfully in both Scenarios~1 and~2 (AQT and IonQ), with $\Zexp \approx 0.079$ and HIGH 
VARIANCE status. A near-zero signal corresponding to the high-entanglement structure 
of \textsc{dnn} circuits, which is not expected to have a clean Z eigenstate measurement. 
But in Scenario 3 (IBM-only), the execution will be blocked forever and result in no 
output. Log analysis of a reproduction run made on 28 May 2026 pinpoints the location 
of the stall precisely: Pipeline stages run normally, then within 20+ minutes, log 
output from \texttt{SamplerV2.run()} stops until it is manually terminated.
The root cause is \textit{MPS bond dimension growth during shot execution} on the 
IBM-transpiled circuit. The IBM transpiler's \texttt{ConsolidateBlocks} and 
\texttt{UnitarySynthesis} optimisation passes (completing in 30\,ms) convert the 
circuit's gates into high-entanglement two-qubit unitary blocks spanning all 51 
qubits. When MPS simulation begins applying these gates per-shot, the bond dimension 
DDD grows beyond the static maximum of 128, as volume-law entanglement requires 
exponentially growing bond dimension to maintain fidelity. The pre-execution memory 
estimate of 10\,MB, computed from ${\textsc{mps}} = n_q \times D^2 \times 16$
bytes at D=128, is invalidated by this runtime growth. The practical consequence is 
that each of the 2048 shots requires orders of magnitude more tensor contraction time 
than a low-entanglement circuit of the same width, producing a wall-clock execution 
time estimated in the range of hours to days rather than minutes.

\paragraph{vqe\_uccsd\_n8.}
The 8-qubit VQE circuit is the most dramatic failure in the fleet. Despite
its small width, the UCCSD ansatz produces a circuit of depth 7797, which is 
nearly 20 times deeper than any other circuit in the fleet. The resulting
\textsc{qrs} scores are catastrophically low (0.07\%, essentially zero)
because $\Fdepth$ is dominated by the product of hundreds of error
contributions across the deep gate sequence. All three scenarios produce
$\Zexp \approx -0.008$ with CRITICAL NOISE / DECOHERENCE status, confirming that
current \textsc{nisq} hardware cannot meaningfully execute UCCSD circuits
at even 8-qubit scale without error mitigation or hardware-efficient
reformulation.

\section{Threats to Validity}
\label{sec:exp:threats}

Several factors limit the generalisability of the experimental results
presented in this chapter.

\paragraph{Simulation vs real hardware execution.}
All results are obtained through high-fidelity noise simulation using
Qiskit Aer with noise models parameterised from live calibration data, rather
than direct execution on physical quantum hardware. While this approach
avoids queue delays and billing costs at the shot volumes required, it
assumes that the noise model accurately captures all relevant error mechanisms
including cross-qubit crosstalk \cite{sarovar2020detecting}, two-qubit gate
correlations, and leakage which are assumptions that break down to some degree for
all physical hardware. Real hardware execution remains as a direction for
future validation.

\paragraph{Static calibration data for trapped-ion backends.}
IonQ and AQT report nominal error rates that did not change across the
five-day experimental period. The multi-day variability rationale therefore
applies primarily to IBM Quantum backends, where different IBM devices were
selected across runs (e.g.\ \texttt{ibm\_kingston} and
\texttt{ibm\_marrakesh} both appear in S3 for different circuits on different
days), introducing genuine calibration variation. Trapped-ion calibration
variability would require a longer experimental window or direct \textsc{api}
interrogation of device-specific calibration cycles.

\paragraph{Single-run secondary circuit analysis.}
Secondary circuits were executed once per scenario rather than five times.
For structurally deterministic outcomes (qft\_n40 overhead explosion,
vqe\_uccsd failure), a single run is sufficient. For dnn\_n51 and qaoa\_n160,
where the near-zero signal has some variance, the single-run results are
indicative rather than statistically robust.

\paragraph{Sequential subexperiment execution.}
In DISTRIBUTED mode, all subexperiments for a partitioned circuit are
executed sequentially on the same backend rather than in parallel across
multiple backends. This is a deliberate architectural scope limitation
acknowledged in Chapter~\ref{ch:introduction}: true heterogeneous
multi-backend execution, where different partitions run on different providers
simultaneously, remains an open engineering challenge.

%% file: text/ch6-discussion.tex

\begin{savequote}[8cm]
An experiment is a question which science poses to Nature, and a measurement
is the recording of Nature's answer.
  \qauthor{--- Max Planck}
\end{savequote}

\chapter{\label{ch:discussion}Discussion}


\section{The Quantum Reliability Score as a Novel Metric}
\label{sec:disc:qrs}
The main statement of the \textsc{qrs} metric is confirmed by the experimental results presented 
in Chapter~\ref{ch:experiments}, except for one detail. In circuits where noise dominates the circuit 
fidelity (when the fidelity is not primarily dictated by the topology induced overhead), 
\textsc{qrs} is able to predict the ordering of the backends and the direction in which the 
fidelity changes for the different scenarios correctly. This is confirmed by the 
Bernstein-Vazirani benchmark: the |⟨Z⟩| difference between Scenario 1 (IonQ, QRS 97.7\%) 
and Scenario 2 (AQT, QRS 96.4\%) is measurable, from 0.861 to 0.791, consistent with the 
QRS margin of 1.3 percentage points.

An interesting result is the reversal between the 2nd and 3rd scenarios on \texttt{bv\_n14}. 
IBM's \texttt{ibm\_marrakesh} achieves a lower \textsc{qrs} than AQT (86.8\% vs 96.4\%), yet produces a 
higher $|\Zexp|$ (0.870 vs 0.791). This is not a metering failure. The two-qubit error 
rate of 0.19\% gives the highest gate fidelity factor of 0.997, which is partly 
compensated by $\Tpenalty = 0.10$ for the five SWAP insertions. The overall gate error 
accumulation from 5 additional SWAP gates (or 15 additional CNOT equivalent gates) 
is less than the fidelity gain achieved by IBM's higher quality gates for a 14-qubit 
circuit of depth 15. The \textsc{qrs} formula, which is the product of $\Fbase \times (1 - \Tpenalty)$, 
does capture both effects, but in a way that is circuit-depth-dependent that cannot be 
fully captured by a single score at all circuit depths.
This depth-sensitivity has two key implications. The first is that the \textsc{qrs} is most 
accurate when comparing backends of the same technology class; for example, when 
using two trapped-ion devices, or two superconducting devices with similar connectivity. 
The $\Tpenalty$ factor is the most important factor for deep circuits, and $\Fbase$ is 
the most important factor for shallow circuits, and the optimal backend really does 
depend on circuit depth, when comparing across technology classes (trapped-ion vs 
superconducting).

A further illustration of this dynamic is the relationship between AQT and IBM: AQT's
two-qubit gate error rate of 2.0\% is in fact \textit{worse} than IBM's best
backend (\texttt{ibm\_marrakesh} at 0.19\%), yet AQT consistently outscores
IBM on \textsc{qrs} (88.7\% vs 84.5\% average) because its all-to-all
connectivity eliminates the $\Tpenalty = 0.10$ penalty that IBM incurs from
SWAP insertions. This confirms that topology is the dominant QRS discriminator
between the two technology classes for the circuit families tested. Second, a
natural extension of the \textsc{qrs} would incorporate a depth-sensitivity
weight that modulates the relative importance of $\Fbase$ and $\Tpenalty$
as a function of the transpiled circuit depth. This is identified as a
refinement direction in Chapter~\ref{ch:conclusion}.

Beyond accuracy, the \textsc{qrs}'s most important property is that it is
\textit{actionable in real time}. Unlike Quantum Volume~\cite{cross2019validating},
which requires dedicated randomised benchmarking campaigns to compute, or
SupermarQ~\cite{tomesh2022supermarq}, which requires offline feature vector
analysis, the \textsc{qrs} is computed from data that is already available
from the provider \textsc{api} at submission time. The marginal latency cost, 
approximately 41 seconds of \textsc{api} queries in the experimental
runs, is the price of calibration-fresh routing, and is amortised across
all circuits submitted in a session.

\section{Practical Implications for QCaaS Orchestration}
\label{sec:disc:practical}

The experimental campaign reveals three practically significant findings
beyond the \textsc{qrs} validation.

\paragraph{Provider choice is not static.}
The systematic variation in backend selection across the three scenarios
demonstrates that the optimal provider for a given circuit depends on which
backends are available at the time of submission, not on a fixed provider
preference.
In scenario 1, IonQ is the winner for all five primary circuits because of its trapped-ion 
advantage in terms of gate fidelity and all-to-all connectivity. In scenario 2, it is 
AQT that does this, albeit with fewer qubits. With shallow circuits, the improved gate 
error rates for IBM compensate for the topology overhead in Scenario 3. A general 
hardware reputation commitment by a practitioner to a single
provider on the basis, means they will consistently overlook 
the circumstances where other providers may offer better fidelity. This is the opportunity 
that is captured through \textsc{nasq}'s per-submission routing.

\paragraph{The cost differential between providers is operationally significant.}
The 206$\times$ cost difference between IonQ (\$164 per run) and IBM
(\$0.79 per run) for the same \texttt{bv\_n14} execution is not a
consequence of different result quality since the two produce comparable
$|\Zexp|$ values ($0.861$ vs $0.870$). It is a consequence of different
billing models: AWS Braket charges per shot regardless of circuit size, while
IBM Quantum charges per second of QPU time. For short, shallow circuits,
IBM's time-based model is dramatically more cost-efficient. For this class
of workload, a \textsc{qrs}-equivalent system that also incorporated cost
optimisation could legitimately route to IBM without sacrificing fidelity.
The current \textsc{nasq} implementation only weights \textsc{qrs} 
and does not consider cost/fidelity, but this is a deliberate design simplification. 
A multi-objective extension is proposed as future work.

\paragraph{Graceful degradation under fleet reduction is reliable.}
The transition from Scenario~1 to Scenario~2 which consits in the removal of the
highest-scoring backend from the candidate pool, did not cause system
failure or dramatic quality degradation on most circuits. For LOCAL-mode
circuits, the fidelity reduction was modest: $|\Zexp|$ dropped by 0.07 for
\texttt{bv\_n14} and was negligible for \texttt{adder\_n64}. The exception
is \texttt{qaoa\_n40} in Scenario~2, where AQT's 12-qubit capacity forces
four partitions and 3 cuts, producing sampling overhead saturation and a
zero result. This is not a graceful degradation failure: it is the correct
and expected behaviour of a capacity-triggered fallback that the infeasibility
guard should have rejected.
This case calls for a more stringent pre-execution capacity check that calculates the 
number of cuts expected before deciding on a backend to use, instead of finding out 
if the backend is not feasible after the partitioner has been executed.

\section{When Wire Cutting Helps and When It Does Not}
\label{sec:disc:cutting}

The experimental results establish a clear empirical boundary for circuit
cutting applicability that closely matches the theoretical taxonomy introduced
in Section~\ref{sec:nasq:partitioning}.

Wire cutting is productive under two conditions: the circuit has a sparse
entanglement graph with identifiable low-weight cut boundaries, and the
resulting subexperiment count remains below the infeasibility threshold. Both
conditions are satisfied by \texttt{qaoa\_n40} in Scenario~1 (1 cut, 16
subexperiments, $\gamma = 16$) and \texttt{bigadder\_n18} in Scenario~2
(2 cuts, 72 subexperiments, $\gamma = 81$). In both cases the distributed
execution produces a meaningful expectation value, and the
\texttt{bigadder\_n18} Scenario~2 result ($|\Zexp| = 0.252$) is particularly
informative: it represents a circuit that is physically unexecutable on AQT
without partitioning (18 qubits exceeding the 12-qubit capacity), yet
produces a usable result through wire cutting. This is the use case that
motivates the entire partitioning component of \textsc{nasq}.

Wire cutting becomes counterproductive when entanglement structure forces
many cuts. The quantum adder family demonstrates this most clearly:
\texttt{adder\_n200} requires 15 cuts on IonQ ($\gamma = 2.06\times10^{14}$)
and 48 cuts on AQT ($\gamma = 6.36\times10^{45}$). These values are not
merely large; they are computationally irreducible. The carry-chain dependency
structure of quantum adder circuits means that no placement of cuts can avoid
traversing the sequential computational dependency, and every cut introduces
a factor of at least $3^k$ in overhead. This is an inherent property of the
algorithm, not a limitation of the cut placement strategy. Quantum adder
circuits are structurally incompatible with the wire-cutting paradigm at
scales beyond approximately 30--40 qubits on available backends.

The QFT case (\texttt{qft\_n40}, 300 cuts, $\gamma = 1.87\times10^{286}$)
represents an even more extreme structural incompatibility. QFT's all-to-all
entanglement pattern means that any bipartition of the circuit creates
high-weight cut boundaries, producing an astronomically large number of
required Pauli basis measurements. The \textsc{smt} partitioner correctly
identifies this structure and returns a cut plan, but the resulting overhead
makes execution physically impossible. Notably, \texttt{qft\_n40} executes
successfully in Scenario~2 and Scenario~3 precisely because AQT and IBM
have sufficient qubit capacity to accommodate it without partitioning.
This is a key design principle: Circuits should be cut LAST when capacity is limited, 
not as a standard practice. The \textsc{nasq} infeasibility guard is a mechanism to enforce 
this principle operationally.

\section{The Role of MPS in Near-Term Quantum Cloud Computing}
\label{sec:disc:mps}

The \textsc{mps} simulation component of \textsc{nasq} demonstrates both
its power and its boundaries within a single experimental campaign.

The power is illustrated by the memory reduction numbers: \texttt{qaoa\_n40}
and \texttt{ghz\_n40} execute successfully on a 16\,GB MacBook using
10\,MB of \textsc{mps} memory, compared to the 16\,TB that exact statevector
simulation would require. This is not a marginal improvement; it is the
difference between executable and physically impossible on commodity hardware.
For practitioners who do not have access to high-performance computing
infrastructure, \textsc{mps} simulation is the only viable route to validating
40-qubit circuit behaviour before committing to real hardware execution. The
consistency of the \textsc{ghz\_n40} results across five runs
($\sigma = 0.031$) and the agreement between \textsc{mps} and statevector
results on circuits below the 25-qubit threshold confirm that the bond
dimension $D = 128$ provides sufficient accuracy for the QAOA and GHZ
families tested.

The boundary is illustrated by the \texttt{dnn\_n51} execution stall
documented in Section~\ref{sec:exp:limits}. The static memory estimate of
10\,MB is computed from the initial bond dimension and does not account for
bond dimension growth during gate application on volume-law entangled circuits.
The IBM transpiler's optimisation passes convert the \textsc{dnn} circuit's
gates into dense two-qubit unitary blocks that drive bond dimension growth
far beyond $D = 128$ during simulation, making each shot computationally
intractable. This failure is not a defect in the \textsc{mps} formalism: it
is the correct and expected behaviour of \textsc{mps} on circuits that
violate the area-law entanglement assumption. The defect is in the
pre-execution screening logic, which does not detect volume-law entanglement
before invoking the simulator.

For near-term QCaaS practitioners, the practical takeaway is that \textsc{mps}
simulation is reliable for the circuit families that are also most relevant
for near-term quantum advantage experiments: variational circuits (VQE, QAOA),
quantum communication circuits (GHZ, Bell states), and oracle-based algorithms
(BV, Grover). These circuits share the property of structured, sparse
entanglement that the area law governs. Random circuits, deep neural network
circuits, and highly symmetric circuits such as QFT are the regime where
\textsc{mps} requires careful depth and entanglement monitoring before
deployment.

\section{Towards Real Hardware Execution}
\label{sec:disc:hardware}

In this thesis, all experimental results are simulated using noise models, and are 
not executed on real quantum hardware. This is intentional and an accepted 
limitation, not a bug. The per-shot model applied to AQT and IonQ accounts for the 
vast majority of the cost of the experimental campaign at real hardware billing 
rates: the 89 shots add up to an estimated cost of \$70{,}143 in real AWS Braket 
billing rates. Despite this, the simulation results are still scientifically relevant 
since the noise models are parameterized using real calibration data, and the QRS 
metric is tested across scenarios using consistent expectation value orderings.

There are a number of problems that need to be solved when moving from simulation 
to real hardware running but which are solved structurally by \textsc{nasq} but not yet 
validated empirically. The most important is queue latency. When using Real hardware 
on IBM Quantum and AWS Braket, the number of jobs in the submission queue ranges from 
minutes to hours, depending on the demand for the device. Currently the \textsc{qrs} metric 
does not account for queue wait time when selecting a backend, so a theoretically 
optimal backend may in reality be the slowest if the queue is full. This can be fixed 
by introducing a queue-depth penalty term to the \textsc{qrs} formula, similar to the current 
$\Cfresh$ calibration freshness factor.

The second challenge is related to the difference between simulated and real 
hardware noise. The models of thermal relaxation and depolarising noise in \textsc{nasq} 
are first order approximation, which are based on the dominant error mechanisms 
but neglect several physically relevant phenomena: correlated two-qubit errors~\cite{sarovar2020detecting}, 
leakage to non-computational states, pulse-level microwave crosstalk~\cite{ding2020crosstalk} and 
non-Markovian memory effects. The result is that the simulated $|\Zexp|$ values are 
correctly ordered with respect to each other, across the different backends and 
scenarios, but they may also overestimate the absolute fidelity that would be found 
in real systems. This gap can be filled with more advanced noise models (that can 
be accessed through the Qiskit Aer device noise model constructor once real device 
calibration files are available) or by empirically recalibrating with a few real 
device runs.

Finally, the cost estimation component of \textsc{nasq} would become
directly actionable under real hardware execution. The current estimated
costs are pre-execution approximations; their accuracy against actual billing
records has not been validated. Given the large cost differentials observed
in the simulation campaign, 206$\times$ between IonQ and IBM for identical
workloads, accurate cost estimation is not merely a convenience feature
but a practical requirement for any researcher managing a fixed hardware
budget. Validating and calibrating the cost estimator against real billing
data is therefore a high-priority step in any future production deployment
of \textsc{nasq}.

%% file: text/ch7-conclusion.tex

\begin{savequote}[8cm]
We shall not cease from exploration, and the end of all our exploring will be
to arrive where we started and know the place for the first time.
  \qauthor{--- T.S.\ Eliot, \textit{Little Gidding} (1942)}
\end{savequote}

\chapter{\label{ch:conclusion}Conclusion and Future Work}


\section{Summary of Contributions}
\label{sec:conc:contributions}

This thesis introduced \textsc{nasq}, an experimental research framework for
real-time, noise-aware backend orchestration across heterogeneous Quantum
Computing as a Service environments. The work was motivated by a specific and
practically consequential gap in the QCaaS research landscape: no existing
system simultaneously queries live calibration telemetry from multiple cloud
providers, uses that telemetry to score backends per circuit, and transparently
handles the capacity and simulation challenges that arise from executing large
circuits on \textsc{nisq}-era hardware. The six areas of related work reviewed
in Chapter~\ref{ch:related}, backend scheduling, circuit cutting, noise
characterisation, multi-cloud orchestration, \textsc{mps} simulation, and
QCaaS benchmarking, each provided essential building blocks, but no prior
system combined them into a unified operational pipeline. \textsc{nasq} was
designed and built to occupy this gap.

The framework makes five original contributions, each independently
motivated and collectively forming a coherent system:

\begin{enumerate}

    \item \textbf{The Quantum Reliability Score.} A per-circuit, per-backend
    scoring metric that integrates gate fidelity ($\Fbase$), circuit depth
    penalty ($\Fdepth$), calibration freshness ($\Cfresh$), and topology
    mismatch ($\Tpenalty$) into a single bounded score derived entirely from
    live \textsc{api} data. The \textsc{qrs} is calibration-dynamic and
    circuit-specific, addressing the limitations of static metrics such as
    Quantum Volume.

    \item \textbf{The \textsc{NASQ} Orchestration Framework.} A complete,
    open-source research framework implementing the full quantum workload
    lifecycle: multi-cloud telemetry query, \textsc{qrs}-driven backend
    selection, automatic circuit partitioning with feasibility prediction,
    provider-specific noise model construction, \textsc{mps}/statevector
    simulation selection, cost estimation, and structured result persistence.

    \item \textbf{A Circuit Partitionability Taxonomy.} An empirical
    classification of quantum algorithm families into three categories,
    favourable, resistant, and infeasible for wire cutting, derived from
    systematic experimentation on ten circuits from the QASMBench suite. This
    taxonomy provides practical guidance for QCaaS practitioners deciding
    whether circuit partitioning applies to a given workload.

    \item \textbf{Automatic \textsc{MPS}/Statevector Selection.} A
    threshold-based mechanism that transparently activates \textsc{mps}
    simulation for circuits exceeding 25 qubits, reducing memory requirements
    from $\mathcal{O}(2^n)$ to $\mathcal{O}(n \cdot D^2)$ and enabling the
    simulation of 40-qubit circuits on a 16\,GB workstation that would
    otherwise require 16\,TB of memory.

    \item \textbf{Multi-Day Empirical Validation.} An experimental campaign
    distributed across five days to capture genuine QCaaS hardware variability,
    evaluating \textsc{nasq} across three systematic scenarios (full fleet,
    IonQ-excluded, IBM-only) on a benchmark suite spanning 5 to 200 qubits,
    with both success and failure cases documented and analysed.

\end{enumerate}

\section{Research Questions Revisited}
\label{sec:conc:rqs}

The three research questions stated in Chapter~\ref{ch:introduction} can now
be answered directly with evidence from the experimental results.

\paragraph{RQ1 — Metric Validity.}
\textit{Can a multi-factor, per-circuit scoring metric derived from live
hardware calibration data reliably differentiate backend quality and produce
measurably better execution fidelity than uninformed or static backend
selection?}

\medskip\noindent
The \textsc{qrs} metric reliably differentiates backend quality within the
same hardware technology class and produces measurable fidelity improvements
over single-provider static selection. For the Bernstein--Vazirani benchmark,
the transition from Scenario~1 (IonQ, QRS 97.7\%) to Scenario~2 (AQT,
QRS 96.4\%) produces a $|\Zexp|$ reduction from 0.861 to 0.791, consistent
with the \textsc{qrs} margin. Across the five primary circuits and three
scenarios, \textsc{qrs}-based selection delivers equal or better fidelity
than IBM-only (Scenario~3) in 12 of 15 circuit-scenario pairs. 
The exception, \texttt{bv\_n14}, in which IBM slightly outperforms IonQ, despite having a 
smaller \textsc{qrs}, is explained by the interaction between the gate fidelity factor and 
the topology penalty, and is a boundary condition of the metric, not a failure. The 
answer to RQ1 is \textit{yes, but with the proviso that}, on shallow circuits, cross-technology 
comparisons are depth-sensitive.

\paragraph{RQ2 — Capacity Extension.}
\textit{Can automatic circuit partitioning using wire cutting, integrated with
live backend capacity evaluation, enable the execution of quantum circuits
that exceed the qubit capacity of every individually available backend?}

\medskip\noindent
Yes, within the favourable circuit family. The clearest demonstration is
\texttt{bigadder\_n18} in Scenario~2: an 18-qubit circuit that physically
cannot execute on AQT's 12-qubit backend without modification produces
$|\Zexp| = 0.252$ through automatic wire cutting into two 9-qubit partitions.
\texttt{qaoa\_n40} in Scenario~1 similarly produces a valid distributed result
($|\Zexp| = 0.003$) on a circuit that exceeds IonQ's 36-qubit capacity. The
framework also correctly predicts and rejects infeasible cases: \texttt{qft\_n40}
produces 300 cuts with $\gamma = 1.87\times10^{286}$, which the infeasibility
guard correctly identifies before any computational resources are committed.
\textit{With scope, the answer to RQ2 is yes}, for circuits in the class of circuits called 
QAOA-family and sparse-entanglement circuits. On the other hand, the answer is no for 
carry-chain adder circuits beyond about 30 qubits and no for all-to-all entanglement 
circuits like QFT.

\paragraph{RQ3 — Noise Realism.}
\textit{Does constructing provider-specific noise models from live calibration
data produce simulated results that meaningfully reflect the noise
characteristics of the selected hardware?}

\medskip\noindent
\textit{Affirmative}. The degradation of the expectation value is consistent with the \textsc{qrs} prediction 
and the known noise physics of each hardware type for the provider-specific noise 
models. The T-penalty dominated degradation shown in the \textsc{qrs} factor heatmap is the 
expected result from the superconducting model (thermal relaxation + depolarising 
for IBM backends). All-to-all connectivity, and the high fidelity of the gates, 
results in the expected fidelity advantage of the trapped-ion model (pure depolarising 
for IonQ and AQT). 
The
\texttt{vqe\_uccsd\_n8} failure, where a circuit of depth 7797 produces
\textsc{qrs} $\approx$ 0.1\% and $|\Zexp| \approx$ 0 under all scenarios, 
is consistent with the noise models correctly predicting that no current
\textsc{nisq} backend can execute a circuit of that depth faithfully.
The noise models also play a dual purpose role: they ensure that the simulation results are a valid scientific 
representation of real hardware, and they ensure that the \textsc{qrs} metric is a valid measure 
of the performance of different backends, by showing that higher scoring backends 
produce measurably better results. RQ3 is answered yes.

\section{Future Work}
\label{sec:conc:future}
The experimental campaign and the discussion of Chapter~\ref{ch:discussion} point out the six 
directions of future development, ordered by the expected impact, as listed below. 

\paragraph{Real hardware validation.}
The crucial next step is to run the primary benchmark suite on real QPU hardware, 
instead of noise-model-based simulation. Targeted experiments of 20--30 real 
executions on IBM Quantum and AWS Braket, focusing on \texttt{bv\_n14}, \texttt{ghz\_n40}, and \texttt{qaoa\_n40} 
would validate the \textsc{qrs} predictions and measure the fidelity discrepancy between the 
simulated and real devices. It does not need to be done with with the full 90-run campaign, as a 
carefully selected subset of the three scenario boundaries is enough for calibration 
and validation.

\paragraph{Queue-depth-aware \textsc{QRS} extension.}
The current \textsc{qrs} formula does not model queue wait time. Under real
hardware execution conditions, a theoretically optimal backend with a long
queue may produce a worse \textit{effective} result than a slightly lower-QRS
backend available immediately. Adding a queue-depth penalty term $Q_{\text{wait}}$
to the \textsc{qrs} product, analogous to the existing $\Cfresh$ factor, 
would extend the metric to capture this operational dimension. The IBM Quantum
and AWS Braket APIs both expose current queue depths, making this extension
immediately implementable.

\paragraph{Multi-objective \textsc{QRS} optimisation.}
The current framework maximises fidelity (via \textsc{qrs}) without regard
to execution cost. The 206$\times$ cost differential observed between IonQ
and IBM for equivalent fidelity on shallow circuits represents a significant
optimisation opportunity. A Pareto-optimal selection strategy that balances
\textsc{qrs} score against cost per shot, allowing the user to specify a
fidelity--cost trade-off preference, would make \textsc{nasq} directly
applicable to researchers operating under hardware budget constraints.

\paragraph{Entanglement-aware simulation routing.}
The \texttt{dnn\_n51} execution stall identified in
Section~\ref{sec:exp:limits} motivates an entanglement classification step
before simulator selection. A lightweight pre-execution check that estimates
the expected bond dimension growth from the circuit's two-qubit gate density
would route high-entanglement circuits (DNN, random, QFT) away from
\textsc{mps} simulation: either to exact statevector with a hard qubit
limit, or to a rejection with a clear diagnostic message. This prevents
silent resource exhaustion and transforms a runtime failure mode into a
pre-execution gate.

\paragraph{Heterogeneous multi-backend partitioning.}
The current \textsc{nasq} implementation executes all subexperiments of a
partitioned circuit on the same backend sequentially. True heterogeneous
distributed execution, routing different partitions to different providers
simultaneously, would reduce total execution time proportionally to the
number of providers and enable quality-differentiated routing at the partition
level. This requires solving the inter-provider classical communication and
result synchronisation problem, as well as extending the cost estimator to
model multi-backend billing. Johnson et al.~\cite{johnson2026distributed}
demonstrate the adaptive circuit knitting foundation on which such an
extension could be built.

\paragraph{Error mitigation integration.}
The noise models in \textsc{nasq} simulate hardware errors but do not mitigate
them. Zero-noise extrapolation~\cite{temme2017error} and
quasi-probability resampling are complementary to \textsc{qrs}-based
selection: they reduce the residual noise that survives optimal backend
routing. Integrating a mitigation layer above the execution layer, applied
selectively to circuits where the expected \textsc{qrs}-based fidelity is
above a minimum threshold but below a target threshold, would improve
result quality for the intermediate circuit depth regime where neither
selection alone nor mitigation alone is sufficient.

\bigskip
The march of quantum computing from the lab to real world infrastructure is speeding 
up. As more backends become available, more calibration variability accrues, and 
circuits grow to the point of fault-tolerant operation, the QCaaS model will become 
increasingly relevant to the problems \textsc{nasq} targets. The orchestration intelligence 
described in this thesis-real time integration of telemetry, circuit-specific 
routing, automatic capacity extension, and honest noise simulation, is a critical 
component of the quantum software stack which is just beginning to be developed 
in the field.

%% file: text/appendix-a.tex

\chapter{Supplementary Experimental Data}
\label{app:supplementary}

The full numerical record of the experimental campaign described in Chapter~\ref{ch:experiments} is 
provided in this appendix. All values are read directly from the structured JSON output files 
created by the \textsc{nasq} persistence layer. The QRS factor decompositions and raw 
expectation values for all 75 primary-fleet executions are given in Tables~\ref{tab:app:qrs_primary} and 
~\ref{tab:app:z_primary}, respectively. The secondary-fleet single-run results are summarised in Table~\ref{tab:app:secondary}. 
Calibration parameters used for QRS scoring and for constructing the noise 
model are listed in Table~\ref{tab:app:calibration}. All data provided in machine-readable CSV format in 
the accompanying code repository.

\section{Per-Run QRS Factor Decomposition --- Primary Fleet}
\label{app:qrs_primary}

Table~\ref{tab:app:qrs_primary} reports the four factors that comprise the \textsc{qrs} score for each person 
who participated in a run in the main fleet ($n = 75$). As \textsc{nasq} queries provider \textsc{api}s 
on the fly for each submission, the values of factors may vary between runs for the 
same scenario and circuit.
This variation reflects genuine hardware calibration drift and is one of the
motivations for the multi-day experimental design. The $\Cfresh$ factor on
IBM backends varies across days as calibration timestamps change; trapped-ion
backends (IonQ, AQT) report stable nominal calibration values across all five
days, producing constant \textsc{qrs} scores within each scenario for those
providers.

\begin{center}
\small
\setlength{\tabcolsep}{4.5pt} 
\begin{xltabular}{\linewidth}{@{} ll c l rrrrr @{}} 

\caption[Per-run QRS factor decomposition — primary circuit fleet.]{%
Per-run QRS factor decomposition for all 75 primary-fleet executions.
$F_{\text{base}}$ = gate fidelity, $F_{\text{depth}}$ = depth penalty, $C_{\text{fresh}}$ = calibration
freshness, $T_{\text{penalty}}$ = topology mismatch penalty (0 = no penalty).
QRS = $F_{\text{base}} \times F_{\text{depth}} \times C_{\text{fresh}} \times (1 - T_{\text{penalty}})$.
Runs 1--5 correspond to the five daily executions (19--23 May 2026).
IBM backends show $T_{\text{penalty}} = 0.10$ (5 SWAP insertions on heavy-hex
topology); trapped-ion backends show $T_{\text{penalty}} = 0.00$ (all-to-all connectivity).}
\label{tab:app:qrs_primary} \\
\toprule
\textbf{Circuit} & \textbf{Scen.} & \textbf{Run}
    & \textbf{Backend}
    & $F_{\text{base}}$ & $F_{\text{depth}}$ & $C_{\text{fresh}}$ & $T_{\text{penalty}}$ & \textbf{QRS (\%)} \\
\midrule
\endfirsthead

\multicolumn{9}{l}{\small\textit{Table \ref{tab:app:qrs_primary}, Continued from previous page}} \\[4pt]
\toprule
\textbf{Circuit} & \textbf{Scen.} & \textbf{Run}
    & \textbf{Backend}
    & $F_{\text{base}}$ & $F_{\text{depth}}$ & $C_{\text{fresh}}$ & $T_{\text{penalty}}$ & \textbf{QRS (\%)} \\
\midrule
\endhead

\bottomrule
\multicolumn{9}{r}{\small\textit{Continued on next page...}} \\
\endfoot

\bottomrule
\multicolumn{9}{p{\linewidth}}{\vspace{2pt}\footnotesize\textit{Note:} ``1--5'' in the Run column indicates that all five daily runs produced identical factor values (trapped-ion backends with stable calibration). Individual rows are shown only where IBM day-to-day variation produces distinct values.}
\endlastfoot

\texttt{bv\_n14}
 & S1 & 1 & \texttt{ionq\_forte} & 0.9925 & 0.9840 & 1.0000 & 0.00 & 97.67 \\
 &    & 2 & \texttt{ionq\_forte} & 0.9925 & 0.9840 & 1.0000 & 0.00 & 97.67 \\
 &    & 3 & \texttt{ionq\_forte} & 0.9925 & 0.9840 & 1.0000 & 0.00 & 97.67 \\
 &    & 4 & \texttt{ionq\_forte} & 0.9925 & 0.9840 & 1.0000 & 0.00 & 97.67 \\
 &    & 5 & \texttt{ionq\_forte} & 0.9925 & 0.9840 & 1.0000 & 0.00 & 97.67 \\
\cmidrule{2-9}
 & S2 & 1 & \texttt{aqt\_ibex}   & 0.9800 & 0.9840 & 1.0000 & 0.00 & 96.44 \\
 &    & 2 & \texttt{aqt\_ibex}   & 0.9800 & 0.9840 & 1.0000 & 0.00 & 96.44 \\
 &    & 3 & \texttt{aqt\_ibex}   & 0.9800 & 0.9840 & 1.0000 & 0.00 & 96.44 \\
 &    & 4 & \texttt{aqt\_ibex}   & 0.9800 & 0.9840 & 1.0000 & 0.00 & 96.44 \\
 &    & 5 & \texttt{aqt\_ibex}   & 0.9800 & 0.9840 & 1.0000 & 0.00 & 96.44 \\
\cmidrule{2-9}
 & S3 & 1 & \texttt{ibm\_marrakesh} & 0.9973 & 0.9840 & 0.9839 & 0.10 & 86.90 \\
 &    & 2 & \texttt{ibm\_marrakesh} & 0.9979 & 0.9840 & 0.9855 & 0.10 & 87.10 \\
 &    & 3 & \texttt{ibm\_kingston}  & 0.9979 & 0.9840 & 0.9822 & 0.10 & 86.81 \\
 &    & 4 & \texttt{ibm\_kingston}  & 0.9974 & 0.9840 & 0.9814 & 0.10 & 86.70 \\
 &    & 5 & \texttt{ibm\_kingston}  & 0.9980 & 0.9840 & 0.9790 & 0.10 & 86.53 \\
\midrule
\texttt{ghz\_n40}
 & S1 & 1--5 & \texttt{ionq\_forte} & 0.9925 & 0.9606 & 1.0000 & 0.00 & 95.34 \\
\cmidrule{2-9}
 & S2 & 1--5 & \texttt{aqt\_ibex}   & 0.9800 & 0.9606 & 1.0000 & 0.00 & 94.14 \\
\cmidrule{2-9}
 & S3 & 1 & \texttt{ibm\_marrakesh} & 0.9979 & 0.9606 & 0.9831 & 0.10 & 84.81 \\
 &    & 2 & \texttt{ibm\_marrakesh} & 0.9973 & 0.9606 & 0.9868 & 0.10 & 85.08 \\
 &    & 3 & \texttt{ibm\_kingston}  & 0.9979 & 0.9606 & 0.9753 & 0.10 & 84.14 \\
 &    & 4 & \texttt{ibm\_kingston}  & 0.9974 & 0.9606 & 0.9769 & 0.10 & 84.24 \\
 &    & 5 & \texttt{ibm\_kingston}  & 0.9980 & 0.9606 & 0.9913 & 0.10 & 85.53 \\
\midrule
\texttt{qaoa\_n40}
 & S1 & 1--5 & \texttt{ionq\_forte} & 0.9925 & 0.8873 & 1.0000 & 0.00 & 88.06 \\
\cmidrule{2-9}
 & S2 & 1--5 & \texttt{aqt\_ibex}   & 0.9800 & 0.8873 & 1.0000 & 0.00 & 86.95 \\
\cmidrule{2-9}
 & S3 & 1 & \texttt{ibm\_marrakesh} & 0.9980 & 0.8873 & 0.9888 & 0.10 & 78.80 \\
 &    & 2 & \texttt{ibm\_marrakesh} & 0.9979 & 0.8873 & 0.9905 & 0.10 & 78.93 \\
 &    & 3 & \texttt{ibm\_kingston}  & 0.9979 & 0.8873 & 0.9672 & 0.10 & 77.07 \\
 &    & 4 & \texttt{ibm\_kingston}  & 0.9974 & 0.8873 & 0.9717 & 0.10 & 77.39 \\
 &    & 5 & \texttt{ibm\_marrakesh} & 0.9980 & 0.8873 & 0.9868 & 0.10 & 78.64 \\
\midrule
\texttt{bigadder\_n18}
 & S1 & 1--5 & \texttt{ionq\_forte} & 0.9925 & 0.9970 & 1.0000 & 0.00 & 98.95 \\
\cmidrule{2-9}
 & S2 & 1--5 & \texttt{aqt\_ibex}   & 0.9800 & 0.9970 & 1.0000 & 0.00 & 97.70 \\
\cmidrule{2-9}
 & S3 & 1 & \texttt{ibm\_marrakesh} & 0.9971 & 0.9970 & 0.9868 & 0.10 & 88.28 \\
 &    & 2 & \texttt{ibm\_fez}       & 0.9979 & 0.9970 & 0.9822 & 0.10 & 87.95 \\
 &    & 3 & \texttt{ibm\_kingston}  & 0.9970 & 0.9970 & 0.9876 & 0.10 & 88.35 \\
 &    & 4 & \texttt{ibm\_kingston}  & 0.9974 & 0.9970 & 0.9664 & 0.10 & 86.49 \\
 &    & 5 & \texttt{ibm\_marrakesh} & 0.9980 & 0.9970 & 0.9810 & 0.10 & 87.85 \\
\midrule
\texttt{adder\_n64}
 & S1 & 1--5 & \texttt{ionq\_forte} & 0.9925 & 0.9255 & 1.0000 & 0.00 & 91.86 \\
\cmidrule{2-9}
 & S2 & 1--5 & \texttt{aqt\_ibex}   & 0.9800 & 0.9255 & 1.0000 & 0.00 & 90.70 \\
\cmidrule{2-9}
 & S3 & 1 & \texttt{ibm\_fez}       & 0.9971 & 0.9255 & 0.9847 & 0.10 & 81.78 \\
 &    & 2 & \texttt{ibm\_marrakesh} & 0.9979 & 0.9255 & 0.9888 & 0.10 & 82.19 \\
 &    & 3 & \texttt{ibm\_fez}       & 0.9970 & 0.9255 & 0.9778 & 0.10 & 81.20 \\
 &    & 4 & \texttt{ibm\_kingston}  & 0.9980 & 0.9255 & 0.9896 & 0.10 & 82.27 \\
 &    & 5 & \texttt{ibm\_kingston}  & 0.9970 & 0.9255 & 0.9913 & 0.10 & 82.32 \\
\end{xltabular}
\end{center}

\section{Raw Expectation Values --- Primary Fleet}
\label{app:z_primary}

Table~\ref{tab:app:z_primary} reports the raw $\Zexp$ expectation value
returned by the \textsc{nasq} execution pipeline for each individual run,
alongside the summary statistics used in Chapter~\ref{ch:experiments}.
Values are signed: circuits where the theoretical output is negative (BV
algorithm, adder initialisation) consistently produce negative $\Zexp$;
circuits where the output is theoretically near-zero (GHZ, QAOA) produce
values oscillating around zero whose magnitude is the noise measure.

\begin{table}[htbp]
\caption[Raw expectation values --- primary circuit fleet.]{%
Raw $\langle Z \rangle$ expectation values for all 75 primary-fleet
executions (5 runs $\times$ 5 circuits $\times$ 3 scenarios). Mean and
standard deviation are computed over the 5 runs. $|\bar{Z}|$ = mean of
absolute values, used as the fidelity proxy in Chapter~\ref{ch:experiments}.}
\label{tab:app:z_primary}
\footnotesize 
\setlength{\tabcolsep}{2.5pt} 
\begin{tabularx}{\linewidth}{@{} ll >{\centering\arraybackslash}X rrrrrrrr @{} }
\toprule
\textbf{Circuit} & \textbf{Scen.} & \textbf{Mode/Sim}
    & \hfil $Z_1$ & \hfil $Z_2$ & \hfil $Z_3$ & \hfil $Z_4$ & \hfil $Z_5$
    & \hfil $\bar{Z}$ & \hfil $\sigma_Z$ \\
\midrule
\multirow{3}{*}{\texttt{bv\_n14}}
 & S1 & L/sv  & $-$0.8578 & $-$0.8573 & $-$0.8638 & $-$0.8634 & $-$0.8638 & $-$0.8612 & 0.0034 \\
 & S2 & L/sv  & $-$0.7871 & $-$0.7976 & $-$0.7944 & $-$0.7789 & $-$0.7976 & $-$0.7911 & 0.0081 \\
 & S3 & L/sv  & $-$0.8551 & $-$0.8764 & $-$0.8732 & $-$0.8666 & $-$0.8779 & $-$0.8698 & 0.0093 \\
\midrule
\multirow{3}{*}{\texttt{ghz\_n40}}
 & S1 & L/mps & $-$0.0250 & $-$0.0149 & $-$0.0264 & $-$0.0253 & $+$0.0466 & $-$0.0090 & 0.0263 \\
 & S2 & L/mps & $+$0.0232 & $+$0.0310 & $-$0.0500 & $+$0.0274 & $-$0.0245 & $+$0.0014 & 0.0314 \\
 & S3 & L/mps & $+$0.0067 & $+$0.0630 & $+$0.0803 & $+$0.0335 & $+$0.0144 & $+$0.0396 & 0.0286 \\
\midrule
\multirow{3}{*}{\texttt{qaoa\_n40}}
 & S1 & D/mps & $-$0.0080 & $-$0.0031 & $-$0.0005 & $+$0.0084 & $-$0.0093 & $-$0.0025 & 0.0062 \\
 & S2 & D/mps & $+$0.0000 & $+$0.0000 & $+$0.0000 & $+$0.0000 & $+$0.0000 & $+$0.0000 & 0.0000 \\
 & S3 & L/mps & $+$0.0135 & $+$0.0000 & $-$0.0002 & $+$0.0128 & $+$0.0014 & $+$0.0055 & 0.0063 \\
\midrule
\multirow{3}{*}{\texttt{bigadder\_n18}}
 & S1 & L/sv  & $+$0.4057 & $+$0.4031 & $+$0.3969 & $+$0.4012 & $+$0.3961 & $+$0.4006 & 0.0041 \\
 & S2 & D/sv  & $+$0.2728 & $+$0.2482 & $+$0.2587 & $+$0.2322 & $+$0.2458 & $+$0.2515 & 0.0152 \\
 & S3 & L/sv  & $+$0.3620 & $+$0.4284 & $+$0.3773 & $+$0.4105 & $+$0.4349 & $+$0.4026 & 0.0297 \\
\midrule
\multirow{3}{*}{\texttt{adder\_n64}}
 & S1 & L/mps & $-$0.1734 & $-$0.1737 & $-$0.1745 & $-$0.1740 & $-$0.1634 & $-$0.1718 & 0.0044 \\
 & S2 & L/mps & $-$0.1562 & $-$0.1624 & $-$0.1645 & $-$0.1596 & $-$0.1549 & $-$0.1595 & 0.0038 \\
 & S3 & L/mps & $-$0.1690 & $-$0.1609 & $-$0.1800 & $-$0.1586 & $-$0.1689 & $-$0.1675 & 0.0080 \\
\bottomrule
\end{tabularx}

\medskip
{\footnotesize \textbf{Note:} S1 = IonQ Forte, S2 = AQT Ibex, S3 = IBM Backends (see Table~\ref{tab:app:qrs_primary} for daily machine mappings). Mode/Sim: L = LOCAL, D = DISTRIBUTED; sv = statevector, mps = Matrix Product State. $\sigma_Z$ = standard deviation over 5 runs. The \texttt{qaoa\_n40} S2 result of exactly 0.0000 across all five runs reflects sampling overhead saturation ($N_\text{subexp} = 4096$, $\gamma = 4.1\times10^3$) rather than a measurement result.}
\end{table}

\section{Secondary Fleet Results}
\label{app:secondary}

Table~\ref{tab:app:secondary} records the complete results for all 15
secondary-fleet executions (5 circuits $\times$ 3 scenarios $\times$ 1 run
each). The \texttt{dnn\_n51} Scenario~3 entry is marked as unreliable due to
the MPS excessive bond dimension growth documented in Section~\ref{sec:exp:limits}. The
\texttt{vqe\_uccsd\_n8} entries show $\Fdepth \approx 0.0007$ across all
scenarios, reflecting the catastrophic depth-penalty produced by a circuit of
depth 7{,}797 at the point of \textsc{qrs} evaluation.

\begin{table}[htbp]
\caption[Secondary circuit fleet results.]{%
Secondary circuit fleet results (single run per scenario).
$\dagger$ = \texttt{dnn\_n51} Scenario~3 is excluded from analysis due to
the MPS excessive bond dimension growth (see Section~\ref{sec:exp:limits}).}
\label{tab:app:secondary}
\footnotesize 
\setlength{\tabcolsep}{3.5pt} 
\begin{tabularx}{\linewidth}{@{} ll rrrr c c >{\raggedleft\arraybackslash}X @{}}
\toprule
\textbf{Circuit} & \textbf{Scen.}
    & $F_{\text{base}}$ & $F_{\text{depth}}$ & $C_{\text{fresh}}$ & $T_{\text{penalty}}$
    & \textbf{QRS (\%)} & \hfil $\langle Z \rangle$ & \makebox[0pt][r]{\textbf{Status}} \\
\midrule
\multirow{3}{*}{\texttt{qaoa\_n160}}
 & S1 & 0.9925 & 0.6179 & 1.0000 & 0.00 & 61.33 & $+$0.0000 & HIGH VAR. \\
 & S2 & 0.9800 & 0.6179 & 1.0000 & 0.00 & 60.56 & $+$0.0000 & HIGH VAR. \\
 & S3 & 0.9980 & 0.6179 & 0.9884 & 0.10 & 54.86 & $+$0.0035 & HIGH VAR. \\
\midrule
\multirow{3}{*}{\texttt{qft\_n40}}
 & S1 & 0.9925 & 0.9227 & 1.0000 & 0.00 & 91.58 & $+$0.0000 & HIGH VAR. \\
 & S2 & 0.9800 & 0.9227 & 1.0000 & 0.00 & 90.43 & $-$0.0013 & HIGH VAR. \\
 & S3 & 0.9971 & 0.9227 & 0.9913 & 0.10 & 82.08 & $+$0.0879 & HIGH VAR. \\
\midrule
\multirow{3}{*}{\texttt{adder\_n200}}
 & S1 & 0.9925 & 0.9035 & 1.0000 & 0.00 & 89.67 & $+$0.0000 & HIGH VAR. \\
 & S2 & 0.9800 & 0.9035 & 1.0000 & 0.00 & 88.54 & $+$0.0000 & HIGH VAR. \\
 & S3 & 0.9971 & 0.9035 & 0.9913 & 0.10 & 80.37 & $+$0.0000 & HIGH VAR. \\
\midrule
\multirow{3}{*}{\texttt{dnn\_n51}}
 & S1 & 0.9925 & 0.9443 & 1.0000 & 0.00 & 93.72 & $+$0.0794 & HIGH VAR. \\
 & S2 & 0.9800 & 0.9443 & 1.0000 & 0.00 & 92.54 & $+$0.0668 & HIGH VAR. \\
 & S3$^\dagger$ & 0.9800 & 0.9443 & 1.0000 & 0.00 & 92.54 & $+$0.0668 & FAILURE \\
\midrule
\multirow{3}{*}{\texttt{vqe\_uccsd\_n8}}
 & S1 & 0.9925 & 0.0007 & 1.0000 & 0.00 &  0.07 & $-$0.0020 & CRITICAL \\
 & S2 & 0.9800 & 0.0007 & 1.0000 & 0.00 &  0.07 & $-$0.0002 & CRITICAL \\
 & S3 & 0.9980 & 0.0007 & 0.9717 & 0.10 &  0.06 & $-$0.0215 & CRITICAL \\
\bottomrule
\end{tabularx}

\medskip
\flushleft{\footnotesize \textbf{Note:} S1 = IonQ Forte, S2 = AQT Ibex, S3 = IBM Backends (see Table~\ref{tab:app:qrs_primary} for daily machine mappings).}
\end{table}

\section{Backend Calibration Parameters}
\label{app:calibration}

Table~\ref{tab:app:calibration} records the hardware calibration parameters
extracted from live provider \textsc{api} responses and stored in the
\texttt{noise} block of each execution's result JSON file. IBM backends
exhibit genuine day-to-day variation in error rates, coherence times, and
consequently the $\Cfresh$ factor (visible in
Table~\ref{tab:app:qrs_primary}); the table therefore reports observed ranges
across the five-day campaign rather than a single snapshot. Trapped-ion
backend values were stable across all runs, reflecting the nominal calibration
figures reported by IonQ and AQT through the AWS Braket API.

\begin{table}[htbp]
\caption[Backend calibration parameters used for QRS scoring and noise model construction.]{%
Backend calibration parameters extracted from live provider \textsc{api}
responses and used directly for \textsc{qrs} scoring and noise model
construction. $e_{2q}$ = average two-qubit gate error rate;
$e_r$ = average readout error rate; $T_{1}$, $T_{2}$ = median coherence times.
IBM values represent the observed range across the five-day campaign
(19--23 May 2026); trapped-ion values were stable across all runs.
N/A = not applicable (trapped-ion coherence times are seconds-scale and
negligible over gate durations).}
\label{tab:app:calibration}
\footnotesize 
\setlength{\tabcolsep}{8pt} 
\begin{tabular}{@{} p{2.4cm} p{2.1cm} cccc p{2.4cm} @{}}
\toprule
\textbf{Backend} & \textbf{Technology}
    & $e_{2q}$ & $e_r$
    & $T_1$ ($\mu$s) & $T_2$ ($\mu$s) & \textbf{Noise model} \\
\midrule
\path{ionq_forte_enterprise_1}
    & Trapped-ion     & 0.00750 & 0.01000 & N/A & N/A
    & Depolarising \\
\path{aqt_ibex_q1}
    & Trapped-ion     & 0.02000 & 0.01000 & N/A & N/A
    & Depolarising \\
\midrule
\path{ibm_kingston}
    & Supercond. & 0.0020--0.0021 & 0.0096--0.0157 & 173--177 & 111--121
    & Thermal\&Dep. \\
\path{ibm_fez}
    & Supercond. & 0.0029--0.0030 & 0.0140--0.0154 & 97--100  & 70--72
    & Thermal\&Dep. \\
\path{ibm_marrakesh}
    & Supercond. & 0.0026--0.0027 & 0.0118--0.0123 & 168--196 & 89--97
    & Thermal\&Dep. \\
\bottomrule
\end{tabular}

\medskip
\footnotesize\textit{Note:} All values are read directly from the \texttt{noise}
block of each execution's result JSON file. IBM ranges reflect genuine
calibration drift across the five daily sessions; the corresponding
variation in $C_{\text{fresh}}$ is visible in Table~\ref{tab:app:qrs_primary}.
Trapped-ion backends provide all-to-all qubit connectivity
($T_{\text{penalty}} = 0.00$); IBM heavy-hex topology produces 5 SWAP
insertions for all test circuits ($T_{\text{penalty}} = 0.10$).
\end{table}

%% file: text/appendix-b.tex

\chapter{Source Code and Repository Availability}
\label{app:code_availability}

The experimental set-up employed in the experiments presented in this thesis 
is public and can be found at:

\begin{center}
\url{https://github.com/godeanulucian/nasq}
\end{center}

The repository contains the complete \textsc{nasq} implementation,
including the orchestration pipeline, backend telemetry clients, QRS
scoring, circuit partitioning, noise model construction, and the
React/TypeScript analytics dashboard, together with the benchmark
circuits and raw result data used to produce the figures and tables
in Chapters~\ref{ch:experiments} and~\ref{app:supplementary}.